\documentclass{aa} 
\usepackage{graphicx}
\usepackage{txfonts}

\usepackage[dvipsnames]{xcolor}

\usepackage{enumitem,kantlipsum}
\renewcommand{\theenumi}{\roman{enumi}}
\usepackage{float}
\usepackage{natbib}
\usepackage[colorlinks=true,linkcolor=blue,allcolors=blue]{hyperref}
\DeclareUnicodeCharacter{2212}{-}
\usepackage[normalem]{ulem}
\usepackage{booktabs}
\usepackage{multirow} 
\usepackage{graphicx} 
\usepackage{arydshln} 
\usepackage{stfloats}

\newcommand{\MSun}{\ensuremath{M_{\odot}}\xspace}

\newcommand{\Teff}{\ensuremath{T_{\mathrm{e\!f\!f}}}\xspace}
\newcommand{\logg}{\ensuremath{\log (g)}\xspace}
\newcommand{\met}{\ensuremath{\mathrm{[M/H]}}\xspace}
\newcommand{\co}{\ensuremath{\mathrm{C/O}}\xspace}
\newcommand{\fsed}{\ensuremath{f_{\mathrm{sed}}}\xspace}

\newcommand{\formosa}{\texttt{ForMoSA}\xspace}
\newcommand{\exor}{\texttt{Exo-REM}\xspace}

\usepackage[dvipsnames]{xcolor}

\begin{document} 


\title{Exoplanet atmospheric characterization with ELT/MICADO\\ through simulated long-slit spectroscopy of AF Lep b}

\author{P. Palma-Bifani \inst{\ref{inst:LIRA}} \email{paulina.palma.bifani@gmail.com} \and 
P. Requeijo \inst{\ref{inst:LIRA}} \email{Pablo.REQUEIJO@obspm.fr} \and
P. Baudoz \inst{\ref{inst:LIRA}} \email{Pierre.Baudoz@obspm.fr} \and
G. Chauvin \inst{\ref{inst:MPIA}, \ref{inst:OCA}} \email{chauvin@mpia.de} \and
E. Huby \inst{\ref{inst:LIRA}} \email{Elsa.Huby@obspm.fr} \and
A. Radcliffe \inst{\ref{inst:LIRA}} \email{Alice.Radcliffe@obspm.fr} \and
A. Denis \inst{\ref{inst:LAM}} \email{allan.denis@lam.fr} \and
B. Charnay \inst{\ref{inst:LIRA}} \email{Benjamin.Charnay@obspm.fr} \and \\
M. Ravet \inst{\ref{inst:MPIA}, \ref{inst:OCA}, \ref{inst:IPAG}} \email{matthieu.ravet@univ-grenoble-alpes.fr} \and 
Y. Clenet \inst{\ref{inst:LIRA}} \email{Yann.Clenet@obspm.fr} \and
M. Bonnefoy \inst{\ref{inst:IPAG}} \email{mickael.bonnefoy@univ-grenoble-alpes.fr}
} 

\institute{
LIRA, Observatoire de Paris, Univ. PSL, Sorbonne Univ., Univ. de Paris, CNRS, 5 place Jules Janssen, 92195 Meudon, France \label{inst:LIRA}
\and 
Max-Planck-Institut für Astronomie, Königstuhl 17, 69117 Heidelberg, Germany\label{inst:MPIA}
\and
Laboratoire Lagrange, Univ. Côte d'Azur, CNRS, Observatoire de la Côte d'Azur, 06304 Nice, France \label{inst:OCA}
\and 
Aix Marseille Univ., CNRS, CNES, LAM, Marseille, France \label{inst:LAM}
\and
Univ. Grenoble Alpes, CNRS, IPAG, F-38000 Grenoble, France \label{inst:IPAG}
}

\titlerunning{ELT/MICADO LSS simulations}
\authorrunning{P. Palma-Bifani et al.}
\date{Acceptance date: November 13, 2026}


\abstract
{
MICADO will be the first Extremely Large Telescope (ELT) instrument to enable direct near-infrared observations of exoplanets.
MICADO's Long-Slit Spectrograph (LSS) will deliver high-spectral-resolution observations (R$_{\lambda}$ $\sim 20\,000$) in the IzY, J, and HK bands. 
Here, we present MICADO LSS HK band simulations to evaluate the instrument's performance and inform future observational strategies.
In practice, we simulate a realistic point-spread function (PSF) using the Python tool \texttt{MISTHIC}, including atmospheric turbulence over 30 minutes. We extract the PSF components for both the stellar speckle field and the planet as observed through the slit. We then convolve these components with stellar and planetary spectral models, apply a contrast factor, calibrate them to photon counts, and add noise. 
Together, we produce MICADO LSS simulations of an AF Lep b-like exoplanet contaminated by speckles from an AF Lep A-like star.
We assess MICADO's performance in retrieving planetary properties as a function of angular separation and contrast using \texttt{ForMoSA}, a forward-modeling tool for spectral analysis. 
We present a detailed analysis of observing AF Lep b at its 2030 separation, and we also scale its contrast and separation by various factors to quantify the performance limits of our method.
Including stellar speckles degrades the solution for AF Lep b, yet the input parameters are still recovered with $<1\%$ accuracy.
The posterior widths broaden $\sim$linearly with contrast (a $10\times$ fainter planet yields $10\times$ broader posteriors).
MICADO matches the combined performance of VLT/SPHERE and VLT/GRAVITY for planets 100 times fainter, and at a fraction of the observing time: a 9-hour GRAVITY program reduces to 30 minutes with MICADO.
Building on these results, we propose provisional first-light science programs that exploit MICADO's capabilities to observe fainter, older, and more distant worlds.
}

\maketitle
\nolinenumbers

\section{Introduction}\label{S.intro}

\begin{figure*}[t]
    \centering
    \includegraphics[width=\linewidth]{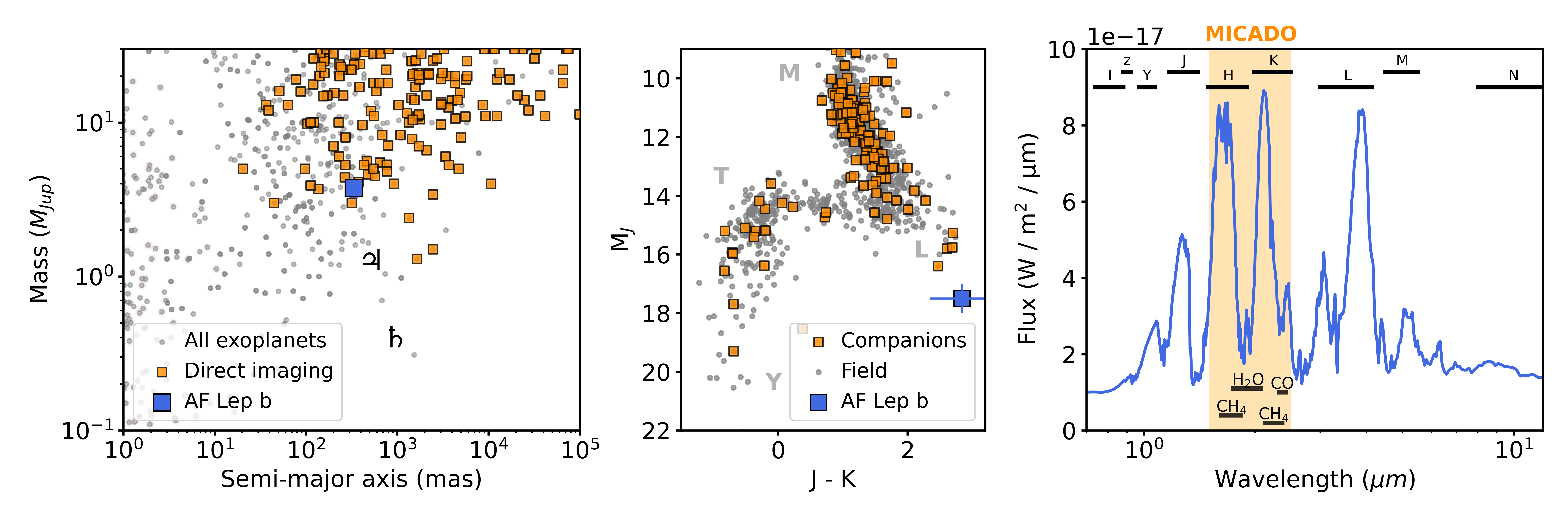}
    \caption{
    \textbf{Left panel}: Distribution of a selection of the currently known exoplanets as a function of semi-major axis and mass (\citeauthor{exoplanet_eu_catalog}). Directly imaged companions are highlighted as orange squares, with AF Lep b in blue.
    \textbf{Middle panel}: Color-magnitude diagram showing the overlap between field brown dwarfs (gray) and directly imaged companions (orange), extracted from \citet{Best2025}. 
    \textbf{Right panel}: Synthetic spectrum corresponding to the AF Lep b-like atmosphere used in this work, extracted from the \exor \texttt{k26} models \citep{Radcliffe2026}. 
    The band classification is marked, and the orange region indicates the HK band of MICADO LSS. 
    }
    \label{fig:scene}
\end{figure*}

The known exoplanet population now exceeds 6000 confirmed worlds \citep[\citeauthor{exoplanet_eu_catalog};][]{Schneider2011, Christiansen2025}. When we map this population by mass and semi-major axis (Figure \ref{fig:scene}, left panel), directly imaged targets (orange squares) cluster in the upper-right quadrant. This distribution reflects the sensitivity limits of current instrumentation and large-scale surveys \citep[e.g.,][]{Nielsen2019, Vigan2021}, which restrict direct detections to massive, young companions at wide orbital separations \citep[for reviews of direct imaging, see e.g.][]{Bowler2016, Currie2023, Follette2023}.
Young gas giant exoplanets share many physical and atmospheric characteristics with isolated field brown dwarfs. 
Both populations follow a distinct color-magnitude sequence (Figure \ref{fig:scene}, middle panel) driven by their cooling tracks. As these objects cool, their atmospheric chemistry, cloud properties, and compositions change fundamentally \citep{Marley2015}, producing the characteristic spectral sequence from hot M- and L-dwarfs to cold T- and Y-dwarfs. 
Atmospheric modeling of these gas giant exoplanets and brown dwarfs has provided vital insights into their chemical diversity, enabling us to constrain fundamental parameters such as effective temperature, surface gravity, metallicity, \co ratio, and cloud opacity.

From the ground, high-contrast imaging + high-dispersion spectroscopy \citep[HCI+HDS;][]{Snellen2015} has emerged as a premier method for characterizing faint companions, now enabled by dedicated instruments such as VLT/CRIRES \citep{Dorn2023}, VLT/HiRISE \citep{Vigan2024}, Keck/KPIC \citep{Delorme2021}, and Subaru/REACH \citep{Kotani2020}. 
By resolving individual molecular lines, HCI+HDS spectroscopy enables unambiguous detection of specific molecules and isotopologues while effectively separating the planetary signal from telluric and host-star speckle contamination. Furthermore, by exploiting Doppler shifts and rotational line broadening, this technique provides crucial constraints on atmospheric properties, three-dimensional orbital dynamics, and planetary spin \citep[e.g.,][]{Landman2024, Morris2024, Xuan2024, Zhang2024, Denis2025, Kasagi2025, Denis2026}. However, such surveys are observationally expensive, as they typically require many hours of integration time on 8-meter-class telescopes like the VLT.
These limitations motivate the development of larger telescopes that resolve smaller angular separations and collect more photons, enabling the characterization of fainter companions.

The 39-meter Extremely Large Telescope (ELT) is our next discovery machine, extending our observational capabilities into an entirely new regime of light-gathering power and angular resolution. The ELT is currently in an advanced stage of construction, with the main structure and dome nearly complete and first light planned for the end of the decade (\citeauthor{ESO_ELT_facts} and \citealt{Cirasuolo2024}). A suite of instruments is under development, including MICADO, MORFEO, METIS, HARMONI, ANDES, and ultimately PCS, all of which are driven by exoplanet science. 
In this work, we simulate observations for the Multi-AO Imaging Camera for Deep Observations \citep[MICADO;][]{Davies2021}, the first instrument to operate at the ELT. Specifically, we simulate its Long-Slit Spectrograph (LSS) mode, which will deliver HCI+HDS observations at a spectral resolution of $R_{\lambda} \sim 20000$ in either the IzY, J, or HK bands through a 20 mas $\times$ 15\arcsec slit. 
Because ELT time will be highly competitive, its efficiency will rely on meticulously selected targets and optimized observing strategies. To prepare, we must quantify expected limitations and noise sources, determine the precise gain in accuracy relative to existing facilities, and establish how we will process and model the data in advance.

This work aims to prepare for MICADO LSS observations and is structured as follows: 
Section \ref{sec:obs_simu} describes how we construct the data for our MICADO LSS simulations. 
Section \ref{sec:formosa} details our data modeling strategy. 
Section \ref{sec:analysis} presents our results, including posterior distributions and comparisons for varying contrast and semi-major axis. 
In Section \ref{sec:discu}, we discuss the implications and future directions of our work together with ideas for general observing (GO) proposal calls. 
To conclude, we present our main findings in Section~\ref{sec:concl}.

\section{Data construction}\label{sec:obs_simu}

To construct our simulated data, we first describe the astrophysical scene, then generate realistic ELT point-spread function (PSF) cubes using \texttt{MISTHIC} \citep{Huby2024}. After adapting these PSF cubes to the geometry of the long-slit spectrograph (LSS) in the HK bands, we convolve them with high-resolution spectral models. Finally, we integrate the relevant instrumental components, apply realistic noise sources, and present the resulting MICADO LSS datasets.

\subsection{AF Lep b-like scene selection}\label{ss.science_case}

For the MICADO LSS mode, targets with well-constrained orbits are particularly advantageous, as their predictable ephemerides allow the precise slit placement this mode requires. Table \ref{tab:astrometry_targets} highlights a selection of these prime targets, using ephemerides from the \textit{Where\,is\,the\,Planet} database \citep{Wang2021_whereistheplanet}. 
We calculate the photometric contrast values ($F_p/F_*$) as $10^{-0.4 \Delta K}$, using approximate $\Delta K$ magnitudes from the references listed in Table \ref{tab:astrometry_targets}.

Among these candidates, AF Lep b (highlighted in blue in Figure \ref{fig:scene}) is a particularly interesting target for chemical and cloud coverage characterization, as it is very red and sits critically at the L-T transition (Figure \ref{fig:scene}, middle panel). 
Furthermore, its spectral features are most prominent in the HK bands (Figure \ref{fig:scene}, right panel).
In addition, AF Lep serves as an ideal scaled-up laboratory for understanding our own Solar System at an earlier age. AF Lep b, discovered in 2023 \citep{Franson2023, Mesa2023, deRosa2023}, is a $\sim$3~M$_{\mathrm{Jup}}$ planet on a nearly circular orbit with a semi-major axis of $\sim$9 AU \citep{Balmer2025, Denis2025}, embedded within a debris disk reminiscent of the Kuiper Belt \citep{Pearce2022}. 
Furthermore, \citet{Zhang2023} and \citet{PalmaBifani2024} found that AF Lep b is significantly more metal-enriched than its host star. This enrichment causes the planet to deviate from stellar and substellar trends \citep{Thorngren2016}, suggesting it formed through core accretion \citep{Pollack1996}. 
More recently, JWST/NIRSpec observations revealed CO$_2$ and H$_2$S in AF Lep b's atmosphere, measuring a strong sulfur enrichment ($\mathrm{S/H} = 4.7 \pm 0.7\times$ solar) that reinforces this core-accretion scenario \citep{Xuan2026}.
Hereafter, we adopt AF Lep b as a benchmark target, which, in 2030, will be at a projected separation of 217 mas from its host and will have a planet-to-star contrast of $1.5 \times 10^{-4}$ (see Table \ref{tab:astrometry_targets}).

\subsection{Instrumental setup and observing strategy}\label{ss.d_const}

\begin{figure*}
    \centering
    \includegraphics[width=\linewidth]{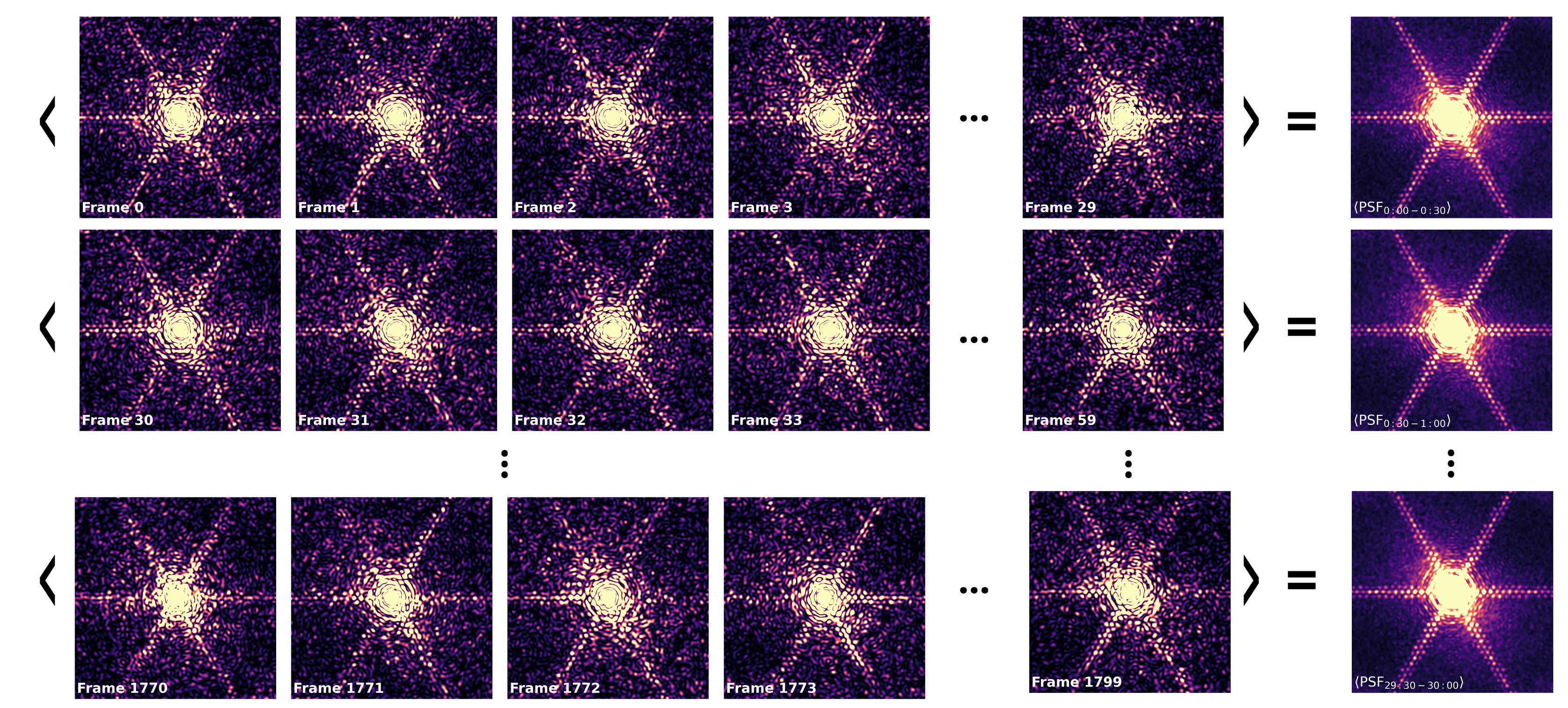}
    \caption{
    View of the PSF temporal sampling at $\lambda=1.5 \mu$m. The first five columns show individual phase screens sampled at 1 Hz, with the speckle field varying. The rightmost column shows the normalized 30-second integrated exposure (comprising the average of 30 individual screens). Note the significant stabilization of the speckle field following the 30-second integration.
    }
    \label{fig:psf_turbulence}
\end{figure*}

While MICADO will be coupled with the MORFEO module for Multi-Conjugate Adaptive Optics (MCAO) using Laser Guide Stars, our simulations utilize the Single-Conjugate Adaptive Optics (SCAO) mode. This mode relies on the host star as a Natural Guide Star (NGS) and will generally be the preferred configuration for high-contrast imaging of faint exoplanetary companions.
In this configuration, visible light is directed to the Wavefront Sensor (WFS), which measures atmospheric turbulence and applies real-time corrections via the ELT's M4 deformable mirror. Performance studies by \citet{Vidal2019} indicate that for a magnitude 10 star, the Strehl ratio can reach 68.8\% in the K band, comfortably exceeding the 60\% baseline requirement specified for MICADO.
The phase screens used to simulate SCAO performance in this work are based on \citet{Clenet2026} and assume median seeing conditions ($0.7^{\prime\prime}$) for bright targets ($R < 10$).

A critical consideration for MICADO LSS observations is the absence of an Atmospheric Dispersion Corrector (ADC). Because the MICADO slits are located on the mask and aperture wheel, which is positioned upstream of the ADC, this correction is unavailable for spectroscopy (see \citeauthor{MICADO_ESO}). Consequently, the LSS PSFs exhibit strong chromatic behavior (see \citealt{Skemer2009}). As shown in the top panel of Figure \ref{fig:psf_zenith50}, the PSF integrated over the full wavelength range reveals a clear vertical asymmetry. A vertical cross-section through the PSF core (bottom panel) illustrates how the centroid position shifts with wavelength. This spatial shift ($\Delta\theta$) follows:
\begin{equation}
    \Delta\theta \propto \tan(z) (\mu(\lambda) - 1)
\end{equation}
where $z$ is the zenith angle and $\mu(\lambda)$ is the refractive index of air \citep{Filippenko1982}. 
At a zenith angle of $50^{\circ}$, this chromatic shift significantly elongates the time-integrated PSF ($>$50 mas). Given the narrow width of the long slit (20 mas), this shift can lead to substantial flux loss and spectral distortion. To mitigate this, observations must be conducted with the slit aligned with the parallactic angle, so atmospheric dispersion occurs along the slit length rather than across its width.

Because the ELT is an alt-azimuth telescope, both the pupil and the field rotate relative to the detector during an observation. Observers can choose to track either the field or the pupil \citep[as discussed in][]{Palma-Bifani2023}.
In standard field-tracking mode, the optical de-rotator continuously compensates for the varying parallactic angle to keep the field of view fixed on the detector. This keeps the star and the planetary companion stationary within the slit. However, because the pupil rotates, the diffraction spikes and stellar speckles will rotate across the slit over time. In addition, because the slit must stay aligned with the parallactic angle, the de-rotator must be adjusted continuously.
Alternatively, in pupil-tracking mode, the pupil remains fixed relative to the detector, which stabilizes the instrumental PSF and quasi-static speckle pattern. Because the sky field is now rotating, the SCAO field selector must actively follow the planet's trajectory to keep it centered inside the slit.
While pupil tracking is optimal for quasi-static speckle stability in high-contrast imaging, its full implementation in LSS mode remains debated. For numerical simplicity, our simulations assume pupil tracking will be available, though the choice between these two tracking strategies remains unknown until commissioning and does not impact our fundamental results.

\subsection{PSF generation with \texttt{MISTHIC}}\label{ss.psf_sims}

To construct our simulated data, we generated realistic PSFs with \texttt{MISTHIC} \citep{Huby2024}. \texttt{MISTHIC} is a Python-based tool developed at LIRA (Paris Observatory) to model MICADO's end-to-end performance, accounting for telescope diffraction, atmospheric turbulence, and instrument-specific aberrations. Appendix \ref{sec.a.misthic}, and specifically Tables \ref{tab:misthic_config_ncpa} and \ref{tab:misthic_config}, summarize the parameters used in this work.

As discussed, aligning the slit with the parallactic angle ensures that atmospheric dispersion occurs purely along the spatial axis of the slit. To isolate the impact of speckle noise and instrumental aberrations from the wavelength-dependent PSF centroid shift caused by atmospheric refraction, we assume this dispersion can be fully corrected during post-processing. Therefore, we set a zenith angle of $0^{\circ}$ in \texttt{MISTHIC} for the remainder of this work. This effectively removes the chromatic centroid shift shown in Figure \ref{fig:psf_zenith50}, allowing us to focus on other critical effects, most notably atmospheric turbulence.

To simulate atmospheric turbulence and quasi-static aberrations, we added a temporal component by generating a sequence of PSFs from atmospheric phase screens sampled at 1 Hz over 30 minutes. This approach enables us to accurately model the speckle-noise statistics essential for high-contrast spectroscopy (Figure \ref{fig:psf_turbulence}). 
In our pipeline, we integrate 30 individual phase screens, simulated under median seeing conditions ($0.7^{\prime\prime}$), to produce a single 30-second exposure (Figure \ref{fig:psf_turbulence}, right column), and we repeat this 60 times to have a sequence of 30 minutes. We observe that the speckle field stabilizes significantly over the 30-second integrations compared to the instantaneous 1 Hz frames. 
However, the integration time remains tunable and can be adapted to target brightness to optimize the final signal-to-noise ratio.

To maintain numerical accuracy during the PSF image sampling in Fourier space, \texttt{MISTHIC} initially samples the wavefront on a grid defined in units of $\lambda/D$. This implies that while the diffraction pattern is numerically identical across the grid, its physical size scales with wavelength. We then resample these frames onto a fixed physical detector grid with a constant pixel scale. As a result, the PSF and its associated speckle pattern appear "zoomed in" at longer wavelengths compared to shorter ones. 
Because the speckle pattern evolves smoothly with wavelength, we generate the initial simulations at a moderate spectral resolution of 60 discrete wavelengths across the HK bands. We then interpolate to the final target spectral resolution of $ R_{\lambda} \sim 20\,000$ when injecting the stellar and planetary spectra, significantly reducing computational overhead without sacrificing physical accuracy.

\subsection{Slit exposures}

\begin{figure}
    \centering
    \includegraphics[width=\linewidth]{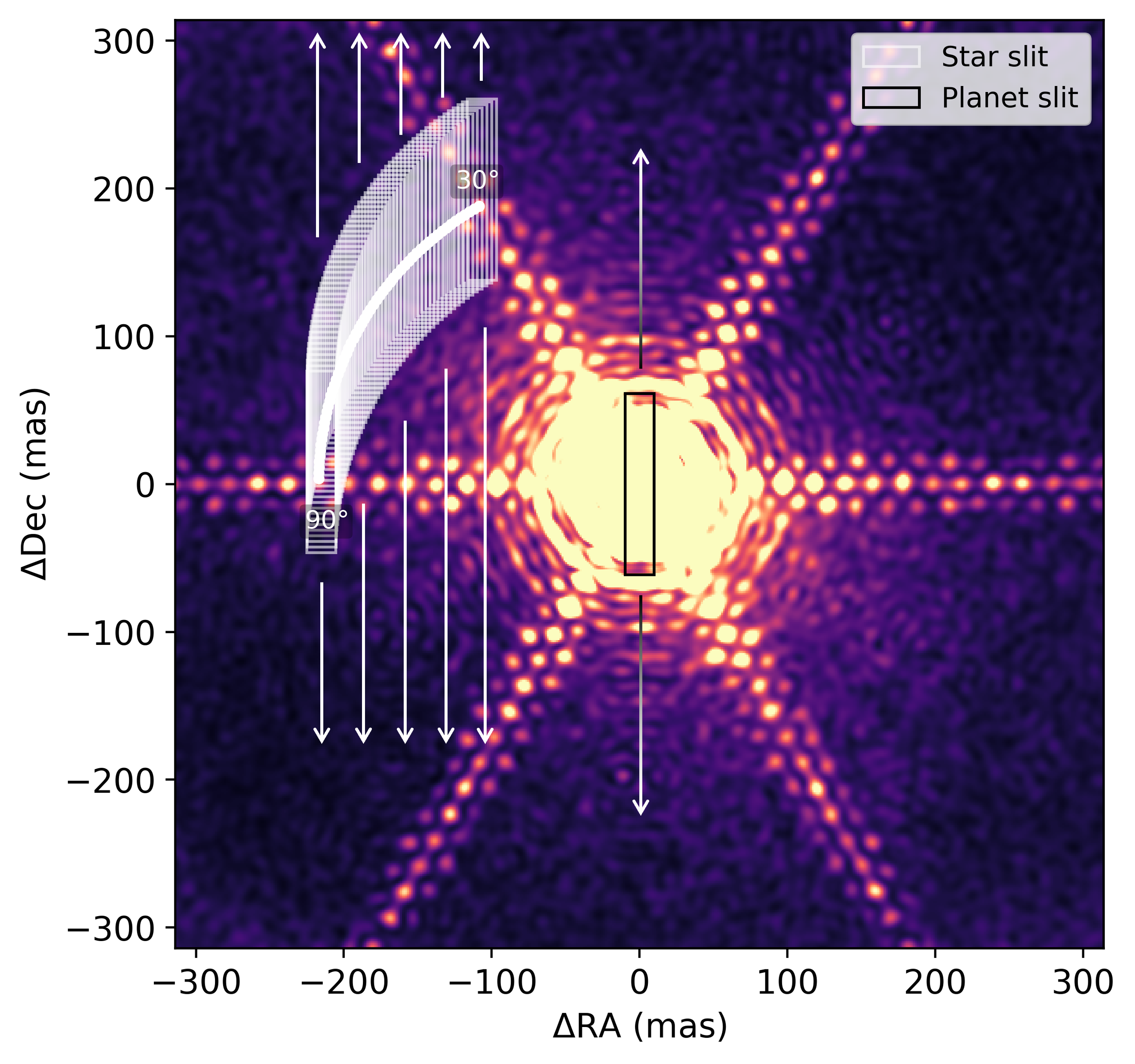}
    \caption{
    Integrated 30-second PSF at 1.5 $\mu$m illustrating the slit geometry. The white rectangles highlight the regions used to characterize the stellar speckle contribution. The white points forming an arc indicate the companion position (AF Lep b at 217 mas), as the sequence tracks the planet's motion due to Earth's rotation. The initial position is at 30$^{\circ}$, while the final position is at 90$^{\circ}$, with 60 anticlockwise exposures. 
    The black rectangle indicates the planetary slit PSF position. 
    Note that while the MICADO long slit is 15" long, here we simulate a sub-region.
    }
    \label{fig:psf_slit_img}
    \includegraphics[width=\linewidth]{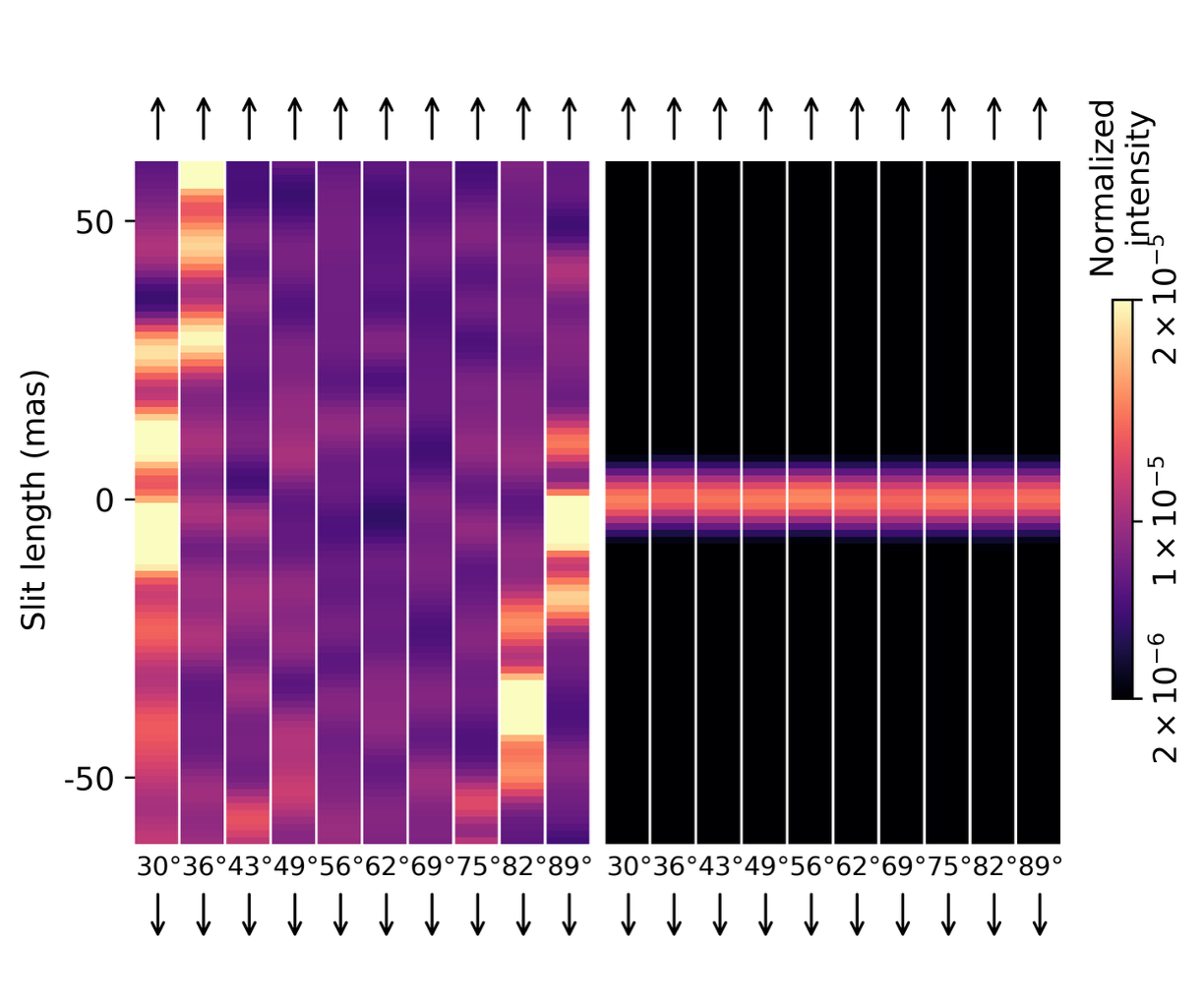}
    \caption{
    \textbf{Left}: The stellar LSS PSF speckle contribution. As the field rotates and the pupil is fixed, the diffraction features vary across the slit. 
    \textbf{Right}: The planetary LSS PSF contribution, which remains fixed and centered within the slit.
    The flux is integrated over the 20 mas slit width during each exposure (horizontal axis). 
    The planet contribution is scaled by a factor of 1.5$\times$10$^{−4}$ for visualization. 
    }
    \label{fig:psf_slit}
\end{figure}

Our scene consists of the exoplanet centered on the slit and the stellar speckles contaminating the observations.
Because the angular separation between the host star and companion is much smaller than the isoplanatic angle, we assume that both sources share an identical PSF at any given instant.
In practice, from MICADO SCAO off-axis performance simulations under median seeing conditions (for a bright guide star of mag 10.25; Y. Cl\'enet, priv.\ comm.), fitting the Strehl ratio (SR) roll-off as $\mathrm{SR}(\theta) = \mathrm{SR}_0 \exp[-(\theta/\theta_0)^{5/3}]$ yields effective isoplanatic angles of $\theta_0 \approx 19\arcsec$ in the K band, $\approx 13$--$14\arcsec$ in the H band (consistent with $\lambda^{6/5}$ scaling), and $\approx 9$--$10\arcsec$ in the J band. At AF Lep b's separation of $217 \mathrm{mas}$, the resulting anisoplanatic phase variance $\sigma^2 = (\theta/\theta_0)^{5/3}$ is $\lesssim 10^{-3}\,\mathrm{rad}^2$, corresponding to a relative Strehl loss of only $\approx 0.1\%$ in the H band and $\approx 0.06\%$ in the K band. 
Even at our widest simulated separation of $300\,\mathrm{mas}$, the relative Strehl loss remains $< 0.2\%$ in the HK bands (and $\lesssim 1.3\%$ at $1\arcsec$).
Geometrically, a turbulent layer at $10\,\mathrm{km}$ altitude offsets the star and planet beams by only $\theta h \approx 1\,\mathrm{cm}$ (less than $0.03\%$ of the $39\,\mathrm{m}$ pupil), so both beams cross essentially the same turbulence. Differential PSF effects only become relevant at separations of several arcseconds.

We therefore utilize the same simulated 4D PSF (spatial width, spatial length, time, and wavelength) cubes shown in Figure \ref{fig:psf_turbulence} to generate both components.
Each baseline PSF frame is initially normalized such that the integrated flux per image and wavelength bin equals unity for the ideal, diffraction-limited case (i.e., without turbulence) when sampled in native $\lambda/D$ units. We preserve the fractional-pixel flux values during subsequent resampling and cube adaptation. Consequently, each pixel value in the final cube represents a percentage of the total flux at that wavelength.

To simulate real observations, we numerically implement a pupil-tracking strategy in which the slit is centered on the known exoplanet position (indicated by the white rectangles in Figure \ref{fig:psf_slit_img}). In pupil-tracking mode, the quasi-static stellar speckle field of the AO guide star (here the host star) remains fixed relative to the detector. However, due to Earth's rotation, the planet moves over time. To keep the companion within the narrow slit while simultaneously maintaining alignment with the parallactic angle, we must effectively "scan" an arc-shaped section of the field. Consequently, from the slit's reference frame, the companion remains fixed at its center, while the stellar speckle pattern appears to rotate and evolve temporally. 
Because we actively track the companion, we extract its PSF slit contribution from the stationary central region defined by the black rectangle in Figure \ref{fig:psf_slit_img}.

Figure \ref{fig:psf_slit} illustrates the extracted slit PSF data at 1.5 $\mu$m across different exposure times (or equivalent angular positions). This demonstrates the evolving stellar speckles (left) compared to the stationary planetary signal (right), which has been scaled by a factor of $1.5 \times 10^{-4}$ for visualization purposes within the normalized intensity color scale. The planetary signal centroid in the right panel of Figure \ref{fig:psf_slit} shifts slightly between individual slit extractions due to the injected atmospheric turbulence. The slit positioning might be worse in real on-sky operations, leading to bigger centroid shifts.

For computational efficiency, we restrict our slit length to a sub-region centered on the target, extending $\pm$60 mas, since the remaining slit length is unnecessary for our modeling strategy. 
Here, our temporal sampling strategy was designed to cover the area between two spiders; however, in reality, the shifts depend on the zenith angle and proximity to the meridian passage.
These slit angular-time-series extractions are saved in a highly efficient format (\texttt{.hdf5}).

\begin{figure}[h]
    \centering
    \includegraphics[width=\linewidth]{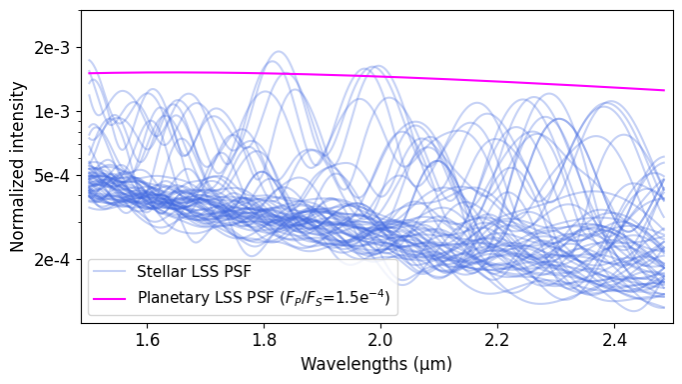}
    \caption{LSS PSF behavior for the planetary (pink) and stellar speckles (blue) components at the planetary position. The level of the signal of the planetary component was multiplied by 1.5$\times 10^{-4}$ to highlight the contrast level.
    }
    \label{fig:psf_modu}
\end{figure}

To achieve the target MICADO LSS resolving power of $R_{\lambda} \sim 20\,000$, these intermediate data cubes must be up-sampled from their native, low-resolution spectral grid (60 wavelength bins). 
For this, we first simulate a 1D spectroscopic extraction at the expected source position by integrating the flux across the slit width and a 10-pixel aperture, equivalent to $\sim$1 $\lambda$/D, along the slit length ($\sim$ $\pm$5 mas). This spatial aperture integration transforms the wavelength-dependent modulation of both the stellar speckles and the planetary PSF into individual 1D spectra (see Figure \ref{fig:psf_modu}). 
Second, we interpolate these low-resolution modulations onto the final high-resolution wavelength grid. In Figure \ref{fig:psf_modu}, the resulting wavelength-dependent speckle modulations show low-frequency variations, indicating that the initial 60-bin sampling is sufficient to capture the speckles' smooth chromatic evolution. 
By integrating over the aperture before spectral up-sampling, we significantly reduce computational cost without compromising the physical fidelity of the speckle field.

\subsection{Planetary and stellar spectral models}

To represent the astrophysical scene accurately, we inject high-resolution synthetic spectra for both the planetary companion and the host star. 
For the host star, we adopted a BT-Dusty synthetic spectrum \citep{Allard2012}. 
We configure the model using values close to the baseline parameters of AF Lep A: a young ($\sim$24 Myr) F8V star at 26.8 pc with a mass of 1.2 $\MSun$.
Specifically, we select BT-Dusty parameters of $\Teff = 6000$ K, $\logg = 4.5$, and solar metallicity (\met = 0.0).

For the planetary signal, we employ a customized, HK band version of the \exor \texttt{k26} synthetic atmospheric models \citep{Radcliffe2026}. To represent an AF Lep b-like atmosphere \citep{Balmer2025}, we extract a model with an effective temperature $\Teff = 750$\,K, a surface gravity $\logg = 3.5$, a metallicity $\met = 0.5$\,dex (rounded from 0.4997\,dex), a $\co$ ratio of 0.55, and a cloud sedimentation efficiency parameter $\fsed = 1.5$. A radial velocity (RV) shift of $10.5\text{ km s}^{-1}$ \citep{Denis2025} is applied to the spectrum before its injection into the simulated observations. This introduces a Doppler displacement relative to the stellar model, allowing us to evaluate the accuracy with which this kinematic parameter can be recovered.
While these parameter values do not perfectly match the latest derived properties of AF Lep b, they provide a realistic baseline to characterize the capabilities of MICADO LSS comprehensively.

\begin{figure}[h]
    \centering
    \includegraphics[width=\linewidth]{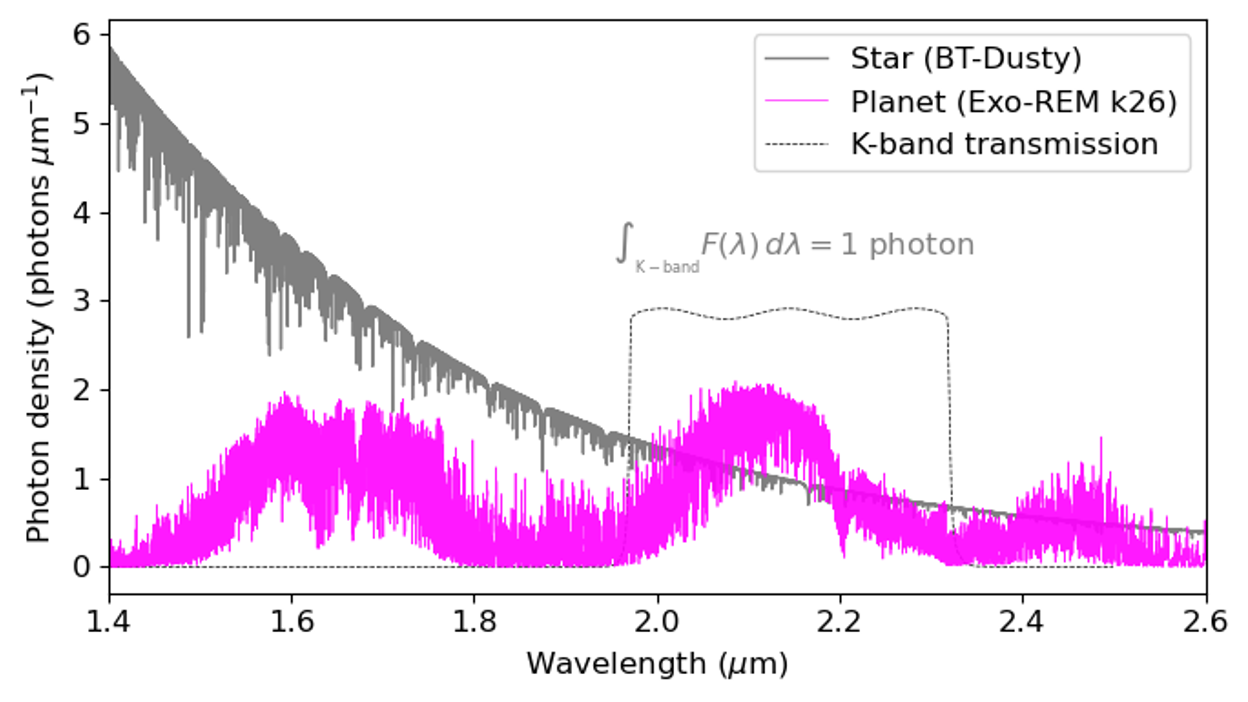}
    \caption{
    Stellar (gray) and planetary (pink) models in units of photon density for AF Lep A- and b-like objects, respectively. The spectra are normalized so that the integrated photon count over the K band filter equals exactly 1.
    }
    \label{fig:spec_components}
\end{figure}

We first calibrate both the input \exor \texttt{k26} and BT-Dusty spectra to physical flux units (W m$^{-2}$ $\mu$m$^{-1}$) and downsample them to a resolving power of $R_{\lambda} = 20000$ to match the MICADO LSS specifications. 
The spectra are then normalized such that the integrated K band flux equals exactly one photon (see Figure \ref{fig:spec_components}). By adapting the spectra to the normalized photon density, we decouple the intrinsic spectral shape from the photons observed by MICADO. This step allows us to accurately scale the templates to realistic photon yields for any target magnitude and exposure time (e.g., our 30-second MICADO LSS integrations).
For AF Lep A, the apparent K-band magnitude is 4.926 \citep{vizier}. Taking into account the ELT's effective M1 collecting area ($\sim 994 \mathrm{m}^2$), the instrument's K band throughput using \texttt{MISTHIC}, and an integration time of 30 seconds per exposure, we calculate a total collection of $\sim 2.07 \times 10^{11}$ K band photons.

To calibrate the stellar spectrum into photon counts, we multiply the normalized stellar model by the total photon yield. The planetary spectrum is scaled in the same way, and then multiplied by the additional scaling factor represented by the planet-to-star flux contrast ratio, $c_p = 1.5 \times 10^{-4}$ (see Table \ref{tab:astrometry_targets}). This strategy is not intended to reproduce AF Lep b's exact apparent magnitude; rather, it provides a flexible scaling framework that lets us test various contrast scenarios while accurately reflecting MICADO's photon-collecting power.

\subsection{Component integration}

The final simulated spectroscopic 30-second integration sequence, $N(\lambda)$, is generated by multiplying these photon-density-calibrated spectra (Figure \ref{fig:spec_components}) by the simulated slit transmission profiles (Figure \ref{fig:psf_modu}). The integration of the components can be expressed as:
\begin{equation}
    N(\lambda) = \mathrm{LSS\_PSF}_{S}(\lambda) \ F_{S}(\lambda) + c_p \ \mathrm{LSS\_PSF}_{P}(\lambda) \ F_{P}(\lambda) 
\end{equation}
where $\mathrm{LSS\_PSF}_{S}(\lambda)$ and $\mathrm{LSS\_PSF}_{P}(\lambda)$ represent the wavelength-dependent transmission (in percent) of the stellar speckles and the planetary PSF through the slit aperture, respectively. $F_{S}(\lambda)$ and $F_{P}(\lambda)$ are the high-resolution spectral models scaled to the stellar photon count. 
This equation yields the idealized, noiseless photon distribution for our LSS simulation. The resulting sequence of 60 simulated AF Lep b-like observations is presented in Figure \ref{fig:aflep_ext_spec} of Appendix \ref{sec.a.lss_obs}. 
However, to construct a realistic dataset, we must inject appropriate noise sources into this idealized signal, as detailed in the following section.

\subsection{Noise budget and injection}\label{sec.noise}

To evaluate MICADO's fundamental detection limits and better reflect real observations, we inject realistic noise into our simulated spectra ($N(\lambda)$) to create final noised simulations ($D(\lambda)$). The noise injection follows a two-step process: first, we add stochastic photon and readout noise at the detector level; second, we apply a post-processing correction for chromatic slit losses.

\subsubsection{Photon and readout}

\textbf{Photon noise.}
In the high-contrast regime addressed by our simulations, the error budget is dominated by photon noise originating from the combined flux at the planet's location, which includes the stellar PSF halo, the quasi-static stellar speckle field, and the planetary signal itself. 
For each exposure, after defining the ideal photon counts $N(\lambda)$ (encompassing both stellar and planetary flux) for a given wavelength bin, we inject stochastic fluctuations by treating these ideal counts as the expectation value of a Poisson distribution. 
The noisy photon count is drawn from this Poisson distribution, where the inherent theoretical uncertainty (standard deviation) is given by $\sigma_{\mathrm{phot}} = \sqrt{N(\lambda)}$.

In practice, we account for this effect across time, as we simulate a sequence of 60 individual exposures, each representing a distinct phase screen realization of atmospheric turbulence and optical aberrations (Section \ref{ss.psf_sims}). We evaluate the impact of this spatiotemporal speckle variability on parameter retrieval by running our retrieval framework on individual exposures and concatenated datasets, as we discuss in Section \ref{sec:analysis}.

\vspace{0.2cm}
\noindent \textbf{Readout noise.}
Next, we account for the electronic readout noise (RON) associated with the MICADO HAWAII-4RG detectors. Because we simulate a 1D spectroscopic extraction, the total readout noise contribution depends on the spatial size of the extraction aperture. The effective standard deviation of the readout noise over this aperture is $\sigma_{\mathrm{RON}} = \text{RON} \cdot \sqrt{N_{\mathrm{pix}}}$,
where $N_{\mathrm{pix}}$ is the total number of detector pixels used for the extraction aperture, and RON is the readout noise per pixel (assumed to be 15$e^{-}$ per read). We inject this noise by sampling from a Gaussian distribution centered at zero with a standard deviation of $\sigma_{\mathrm{RON}}$, and then add it to the Poisson-sampled photon flux.

\vspace{0.2cm}
\noindent \textbf{Total uncertainty.}
The final simulated observed flux ($N(\lambda)$) is the sum of these two stochastic processes. The corresponding theoretical uncertainty ($\sigma_{\mathrm{tot}}$) assigned to each wavelength bin is calculated as the quadrature sum of the photon and readout noise components, given by: $\sigma_{\mathrm{tot}} = \sqrt{N(\lambda) + N_{\mathrm{pix}} \cdot \text{RON}^2}$.
For our simulations, while RON is formally included in the pipeline for completeness, its contribution to the total error budget is extremely small. The total variance remains heavily dominated by the Poisson noise of the stellar PSF halo and speckles.

\subsubsection{Slit transmission correction}

Once $N(\lambda)$ and its associated uncertainties have been generated, we must correct for chromatic slit losses \citep[e.g.,][]{Crossfield2012}. In Figure \ref{fig:psf_modu}, the pink line traces the quasi-stationary planetary PSF slit extraction. Ideally, this component would remain perfectly flat, indicating uniform photon throughput across all wavelengths.
In reality, and reflected in our simulations, the transmission is modulated by two competing effects. 
First, the diffraction-limited PSF size scales with wavelength ($\propto \lambda/D$), causing more flux to spill outside the fixed slit width and extraction aperture at longer wavelengths. 
Conversely, the Adaptive Optics (AO) Strehl ratio improves at longer wavelengths, yielding a more tightly concentrated PSF core that helps counteract this flux loss. The interplay of these two effects produces the characteristic planetary transmission curve profile.
To compensate for this wavelength-dependent slit throughput, we normalize the final noisy spectrum by the mean of all 60 planetary LSS PSF transmission functions, scaled by their maximum value.

\subsubsection{Excluded effects}

To maintain computational efficiency and focus strictly on the fundamental contrast limits imposed by stellar speckle contamination, we omit several secondary environmental and instrumental effects from our simulations. 
For example, while multiplying simulated data by a telluric absorption spectrum is standard practice for ground-based observations, modeling telluric correction is beyond this work's scope. We therefore assume perfect telluric transmission.

Similarly, we do not include thermal background emission from the telescope or sky. 
To verify this assumption, we calculated the thermal background emission, which reaches a maximum of 12000 photons/s/$\mathrm{\mu}$m over a $\lambda$/D aperture. 
At the MICADO LSS spectral resolution ($R_{\lambda} = 20\,000$), a resolution element at 2 $\mathrm{\mu}$m corresponds to a bin width of $\Delta\lambda = 0.1$ nm, yielding an expected flux of $\sim$$1.2\text{ photons/s/bin}$. 
For a 30 s exposure, this translates to roughly $36\text{ photons/bin}$ ($\sigma_{\text{therm}} = 6\text{ e}^{-}$). 
Consequently, the thermal background noise is negligible compared to the photon noise of the bright stellar halo. 
While this background noise approaches the readout noise level at the longest wavelengths, its inclusion or omission has no impact on our retrieval results or conclusions. However, for instruments observing at longer wavelengths (e.g., METIS), this thermal background emission needs to be explicitly accounted for.

Furthermore, we do not model detector-level artifacts such as crosstalk (inter-pixel charge leakage), dark current, and persistence. We also omit the modeling of the physical gaps across MICADO's nine-detector focal plane array (see Instrument Design section in \citeauthor{MICADO_ESO}), as these can be mitigated in practice via small spectral dithers. 
Simulating these detector-level systematics is covered by the \texttt{ScopeSIM} package \citep{ScopeSIM} and is thus beyond the scope of this work.
Finally, we do not account for high-frequency optical fringes. Because these fringes can introduce structured noise that severely degrades high-contrast performance, characterizing and mitigating them is critical preparatory work as we approach the ELT's first light. 
However, as our primary objective is to evaluate the fundamental astrophysical limits of substellar companion detection, all these effects have been excluded.

\subsection{Simulated AF Lep b-like observations}

Our simulated MICADO observations are generated as integer photon counts ($N(\lambda)$), reflecting the nature of the detector. However, before post-processing these simulations, the integer arrays must be converted back into physical flux density units ($D(\lambda)$). This conversion is performed using the relation:
\begin{equation}
    D({\lambda}) = \frac{N({\lambda}) \cdot hc}{\lambda \cdot t}
\end{equation}
where $D({\lambda})$ is in units of W m$^{-2}$ $\mu$m$^{-1}$, $hc/\lambda$ is the photon energy, and $t$ is the exposure time (30 seconds).

Table \ref{tab:exposures_scenarios} presents all simulations for this work. 
Our baseline AF Lep b-like case is highlighted by the $\bigstar$ symbol. 
To thoroughly test the instrument's performance, we scale our baseline setup into a broader parameter grid, summarized in Table \ref{tab:exposures_scenarios}. We varied the planet-to-star contrast by scaling the AF Lep b baseline contrast ($c_p$) by factors of 10, 0.1, and 0.01. Furthermore, we simulated planetary injections at multiple angular separations: 50, 100, 150, 217 (the 2030 separation of AF Lep b), and 300 mas. 
This results in a comprehensive suite of distinct simulation scenarios, each containing a full 60-exposure temporal sequence. 
We also generated corresponding baseline control simulations. 
These include "no-star" (planet-only) extractions to isolate how atmospheric turbulence affects the planetary signal without stellar contamination, a "star-only" extraction to quantify the stellar speckle limitation, and a perfect noiseless \exor \texttt{k26} model scaled to the same flux level.

To benchmark MICADO's expected capabilities against current state-of-the-art facilities, we constructed a SPHERE+GRAVITY-like simulated dataset using the AF Lep b observations published by \citet{Balmer2025} as a reference for wavelength coverage and data uncertainties. Starting from a simulated MICADO exposure at a given turbulence state, we degraded its spectral resolution to match the resolving power of SPHERE and GRAVITY, and sampled it onto the exact wavelength grids of the respective instruments. The original SPHERE and GRAVITY reported spectral uncertainties were preserved but rescaled to match the synthetic flux. 
This approach ensures an "apples-to-apples" comparison, as the following modeling analysis is performed on observations generated from the same underlying planetary spectrum model.

\begin{table}[t]
    \centering
    \caption{Grid of simulation setups. The AF Lep b-like case is marked with a star ($\bigstar$) or a square ($\square$) when no host star is included.}
    \label{tab:exposures_scenarios}
    \setlength{\tabcolsep}{4pt} 
    \begin{tabular}{l c c c c c c}
        \toprule
        & \multicolumn{5}{c}{\textbf{Separation (mas)}} & \textbf{Control} \\
        \cmidrule(lr){2-6}
        \textbf{Contrast ($c_p$)} & \textbf{50} & \textbf{100} & \textbf{150} & \textbf{217} & \textbf{300} & \textbf{No-Star} \\
        \midrule
        $1.5 \times 10^{-3}$ ($10\times$)   &  &  &  & $\times$ &  & $\diamond$ \\
        $1.5 \times 10^{-4}$ ($1\times$)    & $\times$ & $\times$ & $\times$ & $\bigstar$$^{a, c}$ & $\times$ & $\square$ \\
        $1.5 \times 10^{-5}$ ($0.1\times$)  & $\times$ & $\times$ & $\times$ & $\times$ & $\times$ & $\diamond$ \\
        $1.5 \times 10^{-6}$ ($0.01\times$) & $\times$$^b$ & $\times$ & $\times$ & $\times$ & $\times$ & $\diamond$ \\
        \midrule
        \multicolumn{7}{l}{\textbf{Extra control cases}} \\
        \multicolumn{7}{l}{$^a$ "Perfect" \exor \texttt{k26} model (no effect included)}\\
        \multicolumn{7}{l}{$^b$ Star-only simulation set (no planet signal)} \\
        \multicolumn{7}{l}{$^c$ SPHERE+GRAVITY-like model (no stellar signal)}\\
        \bottomrule
    \end{tabular}
\end{table}

\section{Forward modeling with ForMoSA}\label{sec:formosa}

To evaluate MICADO LSS capabilities, we use \formosa \citep[Forward Modeling tool for Spectral Analysis;][]{formosa2026}, an open-source Bayesian Python package widely used to characterize directly imaged planetary atmospheres.
In its standard mode, \formosa characterizes exoplanetary atmospheres by comparing observations directly to precomputed grids of self-consistent atmospheric models. 
The code interpolates the model grid, which is parameterized by fundamental atmospheric dimensions (e.g., \Teff, $\logg$, \met, \co, and $\fsed$ for \exor \texttt{k26}), applies physical transformations (such as radial velocity shifts), and scales the overall flux. 
This flux scaling is determined either by an analytical factor ($c_k$) or by directly fitting for the planetary radius ($R_p$) and distance ($d$), in which case $c_k = (R_p / d)^2$. 
To find the best value for each parameter, the fit is performed using a nested sampling algorithm, where the model is compared to the observations using likelihood metrics, such as a standard $\chi^2$ or covariance-based likelihoods.

However, direct imaging observations at high contrast and high resolution (HCI+HDS) face severe stellar contamination (speckles) and may lack absolute flux calibration. In these cases, the absolute continuum is distorted and cannot be modeled directly, but the numerous spectral lines still encode the atmospheric information. 
For this, \formosa features an HCI+HDS mode, originally developed to model VLT HiRISE observations \citep{Denis2025}. 
Here, instead of matching absolute flux, \formosa's HCI+HDS mode decomposes the observed signal $D(\lambda)$ into two linear components: a planetary signal term and a stellar speckle contamination term.

\formosa follows \citet{Landman2024} description, where the model ${d(\lambda)}$ is a combination of the stellar ($d_s(\lambda)$) and planetary ($d_p(\lambda)$) signals as: 
\begin{align}\label{eq:hchr}
    {d(\lambda)} &= d_s(\lambda) + d_p(\lambda) \nonumber \\
    &= c_s\frac{\mathcal{L}\left[D(\lambda)\right]}{\mathcal{L}\left[f_s\right]} f_s + c_p \left(M_{p} T - \frac{f_s \mathcal{L}\left[T M_{p}\right]}{\mathcal{L}\left[f_s\right]}\right).
\end{align}
Here, $c_s$ and $c_p$ are the linear scaling coefficients for the stellar and planetary intensities, respectively. The operator $\mathcal{L}$ represents a low-pass filter (in practice, a Savitzky-Golay filter, \citealp{savitzky1964smoothing}) that isolates the behavior of the slowly varying continua. Furthermore, $f_s$ is the observed stellar spectrum, $M_{p}$ is the planetary model (a grid point) convolved to the observational resolution, and $T$ is the instrumental transmission function. 
The first term in Equation \ref{eq:hchr} represents the stellar speckle modulated by the low-pass speckle ratio $\mathcal{L}[D]/\mathcal{L}[f_s]$. The second term represents the planetary signal, where subtracting the planet model continuum ($f_s \mathcal{L}[T M_{p}] / \mathcal{L}[f_s]$) prevents the companion's low-frequency continuum from leaking into the speckle estimation, effectively isolating the high-frequency spectral lines of the exoplanet.

This mathematical decomposition is performed at every iteration of the nested sampling. 
While the non-linear parameters (\Teff, $\logg$, \met, \co, $\fsed$, and RV) are proposed by the sampler to determine the shape of the planetary model $M_{p}$, the linear components are simultaneously structured into a design matrix $A$ (also known as a regressor matrix). 
Here, the rows of $A$ correspond to the $N_\lambda$ spectral wavelength channels, and the two columns represent the distinct model components: the continuum-subtracted planetary model and the stellar speckle model. 
Once the design matrix $A$ is constructed, a weighted linear least-squares optimization is used to solve the linear equation $D = A c$ for the coefficient vector $c$, yielding the optimal companion and stellar scaling factors ($c_p$ and $c_s$) for that specific set of non-linear parameters. 
The residuals between the observed data $D$ and this optimally scaled reconstructed model are then used to calculate the log-likelihood, represented by a standard $\chi^2$ metric in this work. 
Because this framework fits the spectral lines while analytically absorbing the distorted continuum into the linear coefficients, it successfully extracts precise planetary parameters even under extreme stellar contamination.

\begin{table}[t]
    \centering
    \caption{Priors adopted for the atmospheric inversions. G denotes a Gaussian prior, and U denotes a uniform prior.}
    \label{tab:priors}
    \setlength{\tabcolsep}{3pt} 
    \small 
    \begin{tabular}{lcccccc}
        \toprule
         & $\Teff$ (K) & $\logg$ & $\met$ & \co & $\fsed$ & RV (km/s) \\
        \midrule
        Prior & G & U & U & U & U & U \\
        Range & $750\pm100$ & $[3, 4.5]$ & $[-0.5, 1]$ & $[0.35, 0.7]$ & $[0.3, 9]$ & $[0, 20]$ \\
        \bottomrule
    \end{tabular}
\end{table}

In this work, we use the default \formosa inversion framework for scenarios without stellar speckles (the final column in Table \ref{tab:exposures_scenarios}), as well as for control cases $a$ and $c$ (representing the "perfect" \exor \texttt{k26} model where no atmospheric or instrumental effect was included and the SPHERE+GRAVITY-like configuration that does not include any stellar contamination, respectively). 
For all other cases, we utilize \formosa's HCI+HDS configuration. 
Across all fits, we used the same atmospheric grid: a customized version of the \exor \texttt{k26} models published by \citet{Radcliffe2026}, which build on earlier \exor models \citep{Baudino2015, Baudino2017, mod_Charnay2018, Blain2021}. 
We kept the parameter space and associated prior distributions identical for both configurations, as detailed in Table \ref{tab:priors}.

\section{Results}\label{sec:analysis}

We present the atmospheric parameters retrieved from our simulated MICADO LSS datasets using the inversion framework presented in Section \ref{sec:formosa}. We structure our results into three main parts. 
Firstly, Section \ref{ssec:nostar} establishes a baseline by analyzing scenarios free of stellar speckle contamination using \formosa's default operating mode. 
Next, Section \ref{ssec:yesstar} evaluates realistic, high-contrast observations of an AF Lep b-like target contaminated by stellar speckles, using \formosa's HCI+HDS mode. 
Finally, Section \ref{ssec:yesstar_all} expands this analysis using the HCI+HDS mode across all remaining scenarios listed in Table \ref{tab:exposures_scenarios}.

To focus on key trends, the main text features abbreviated corner plots that highlight the primary $\Teff$ versus \met correlation. 
We still fitted all atmospheric parameters listed in Table \ref{tab:priors} simultaneously during the retrieval process. 
Complete corner plots showing the full multi-dimensional posterior distributions, along with additional control runs (including the fit to the perfect \exor \texttt{k26} model and planet-free speckle extractions), are provided in Appendix \ref{sec.a.formosa}.

\subsection{Results without stellar contamination}\label{ssec:nostar}

\subsubsection{Analysis of exposure sequence at $c_p = 1.5 \times 10^{-4}$}

\begin{figure}[h]
\centering
    \includegraphics[width=\linewidth]{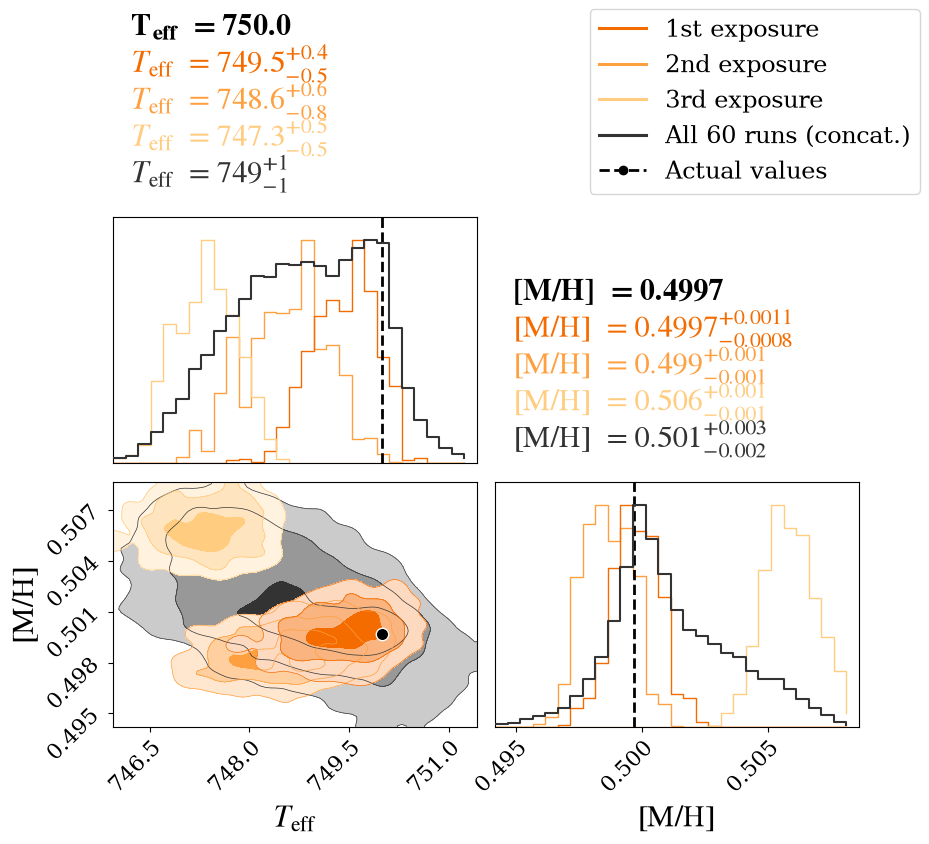}
    \caption{Posterior distributions for the exposures at contrast of $1.5 \times 10^{-4}$ without stellar speckles ($\square$ in Table \ref{tab:exposures_scenarios}). Orange tones show the posteriors for three individual exposures in the sequence, while the gray contours represent the concatenated posterior across the 60 exposures. 
    The black vertical dashed lines show the true injected values.}
    \label{fig:scorner_aflep_nostar}
\end{figure}

\begin{figure}[h]
\centering
    \includegraphics[width=\linewidth]{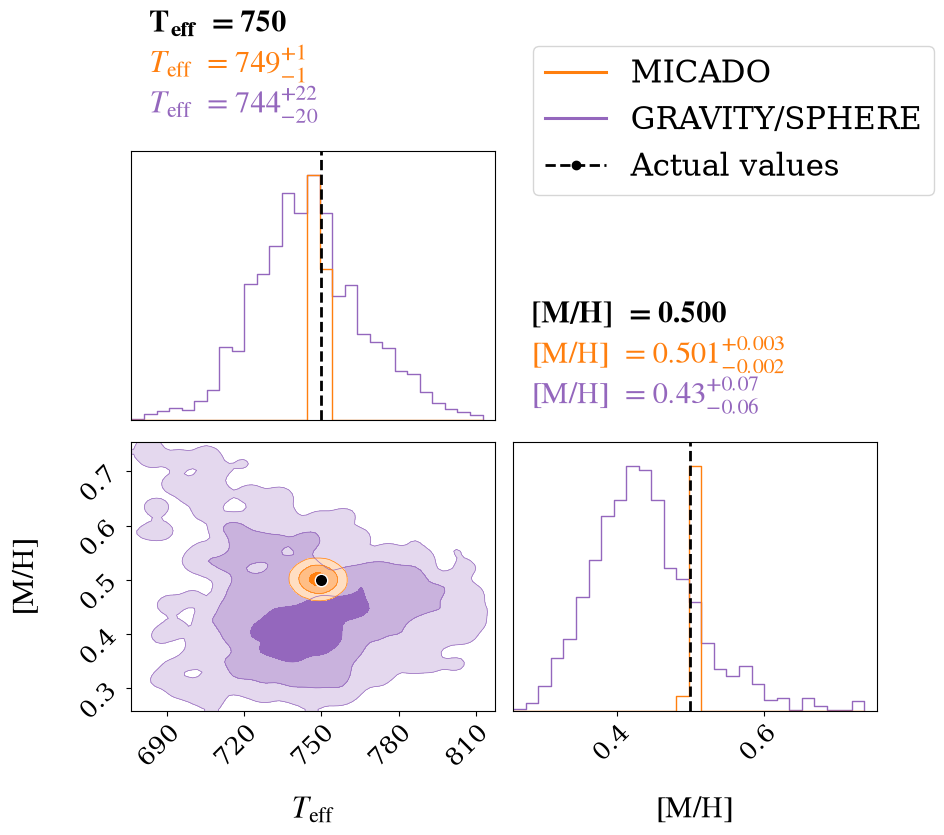}
    \caption{Posterior distributions comparing the concatenated baseline MICADO results in orange (same as gray in Figure \ref{fig:scorner_aflep_nostar}) with the SPHERE+GRAVITY-like posteriors in purple ($\square$ vs $^{c}$ in Table \ref{tab:exposures_scenarios}).}
    \label{fig:scorner_micado_spheregravity}
\end{figure}

\begin{figure}[h]
\centering
    \includegraphics[width=\linewidth]{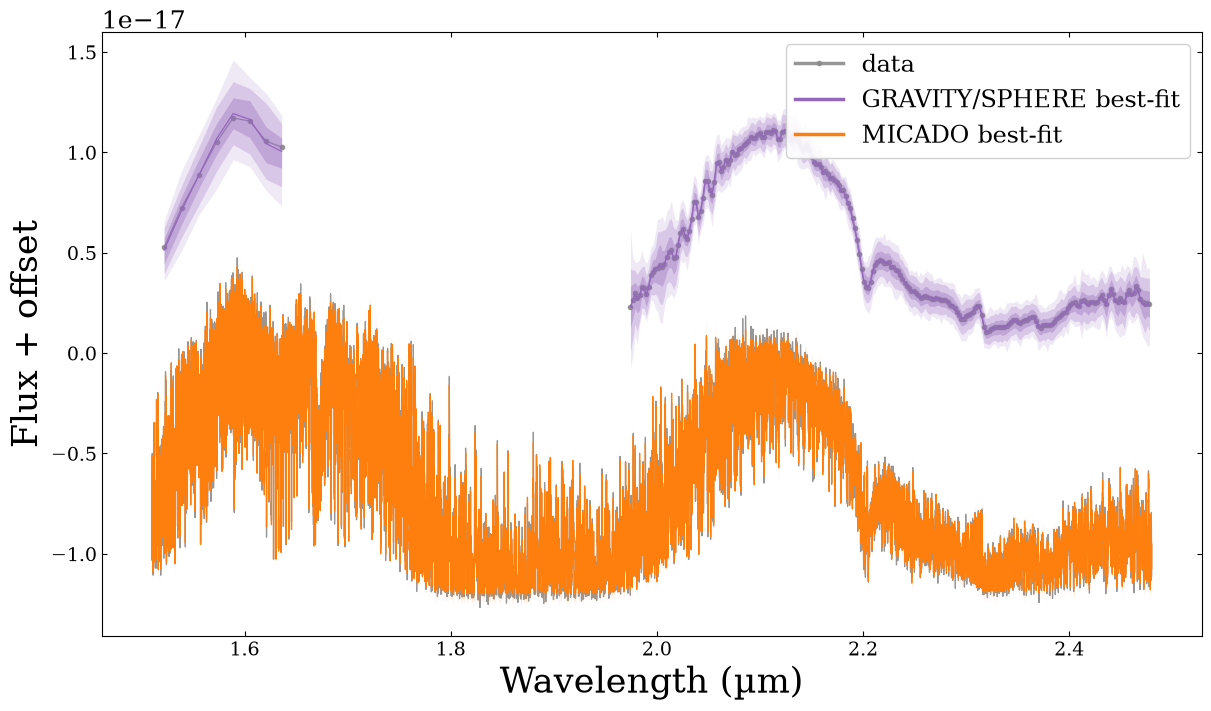}
    \caption{Simulated data (gray) and corresponding best-fit models for the SPHERE+GRAVITY-like observations (purple) and a single MICADO exposure (orange). An arbitrary vertical flux offset has been applied to the SPHERE+GRAVITY spectra for visualization.
    }
    \label{fig:fit_micado_spheregravity}
\end{figure}

To begin presenting our results, we discuss the MICADO LSS AF Lep b-like simulations without stellar contamination ($\square$ in Table \ref{tab:exposures_scenarios}).
Figure \ref{fig:scorner_aflep_nostar} shows the corresponding posterior distributions for three single-exposure examples (labeled "1st, 2nd, and 3rd exposure"). The resulting error bars are narrow, on the order of 0.5 K for \Teff and 0.001 dex for \met. These margins represent the purely statistical precision. 
The same behavior holds for the remaining parameters, as shown in the extended corner plot in Figure \ref{fig:corner_aflep_nostar}.

When we repeat the ForMoSA analysis independently for each of the 60 exposures, the statistical error bars remain consistently small. Yet, the derived parameter values fluctuate by amounts exceeding the single-exposure uncertainties (see Figure \ref{fig:scorner_aflep_nostar}). The black vertical dashed lines indicate the true injected values, though the individual exposure posteriors do not always enclose them.
In practice, this behavior stems from subtle artificial modulations introduced into the spectral continuum. Atmospheric turbulence shifts the PSF core slightly relative to the fixed physical slit (Figure \ref{fig:psf_slit}, right panel), inducing small changes in the continuum shape of the spectra and, therefore, in the retrieved parameters (Figure \ref{fig:scorner_aflep_nostar}). 
Concatenating the 60 posterior distributions yields the "all 60 runs" posterior (in gray), which displays larger uncertainties and a Gaussian peak better representing the true value. This allows us to account for the time-varying systematics introduced by atmospheric turbulence.

\subsubsection{Comparison to SPHERE+GRAVITY-like simulations}

Next, we performed atmospheric inversions for the SPHERE+GRAVITY-like simulated observations and compared them to the baseline AF Lep b scenario without stellar contamination ($^{c}$ vs $\square$ in Table \ref{tab:exposures_scenarios}). 
We chose this specific baseline because the SPHERE and GRAVITY datasets have been post-processed to remove stellar speckles. This means that an idealized, speckle-free MICADO simulation provides the most direct and fair comparison.
The resulting posterior distributions are presented in Figure \ref{fig:scorner_micado_spheregravity} and Figure \ref{fig:corner_micado_spheregravity} (full corner plot). Figure \ref{fig:fit_micado_spheregravity} also shows the simulated spectra and corresponding best-fit models. 
Figure \ref{fig:res_bestfit_single} shows a spectral region of the MICADO simulation, illustrating the effects of injected photon and readout noise (orange) alongside the best-fit model that reproduces the spectral features.
Compared with the SPHERE+GRAVITY simulations, MICADO yields constraints that are 40 to 75 times more precise for \Teff and \met, respectively, and up to 100 times more precise for other parameters. 
The MICADO posteriors collapse into remarkably sharp distributions, underscoring the unprecedented precision that will be offered by the ELT.

\begin{figure}[ht]
\centering
    \includegraphics[width=0.95\linewidth]{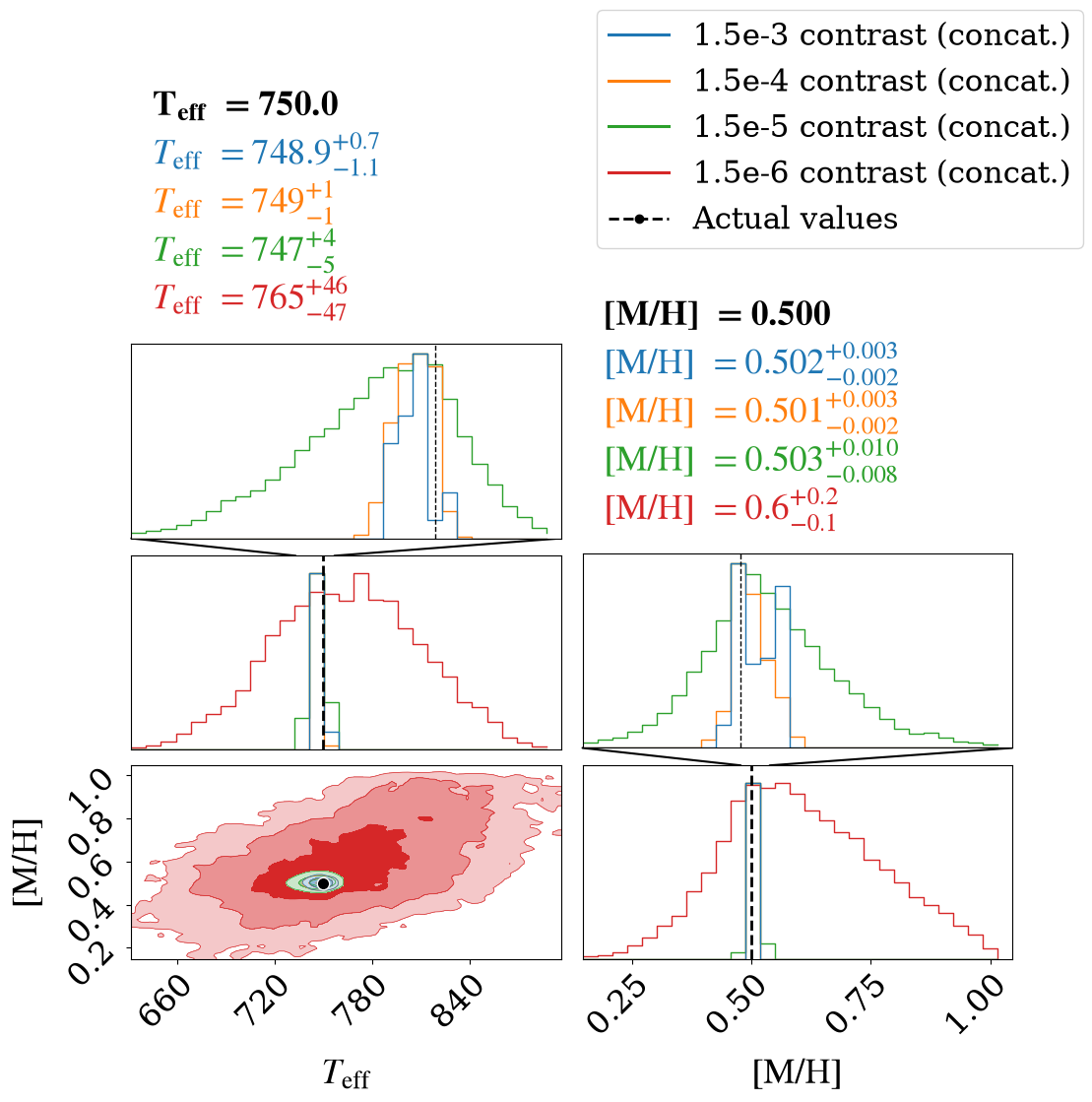}
    \caption{Posterior distributions in the absence of stellar contamination across varying planet-to-star contrasts ($\diamond$'s and $\square$ in Table \ref{tab:exposures_scenarios}). The baseline scenario (orange) is compared to cases where the contrast is scaled by $10\times$ (blue), $0.1\times$ (green), and $0.01\times$ (red). This corner plot shows two diagonals, with the second providing a zoomed-in view of the three brightest scenarios.}
    \label{fig:scorner_contrasts_nostar}
\end{figure}

\begin{figure}[ht]
\centering
    \includegraphics[width=\linewidth]{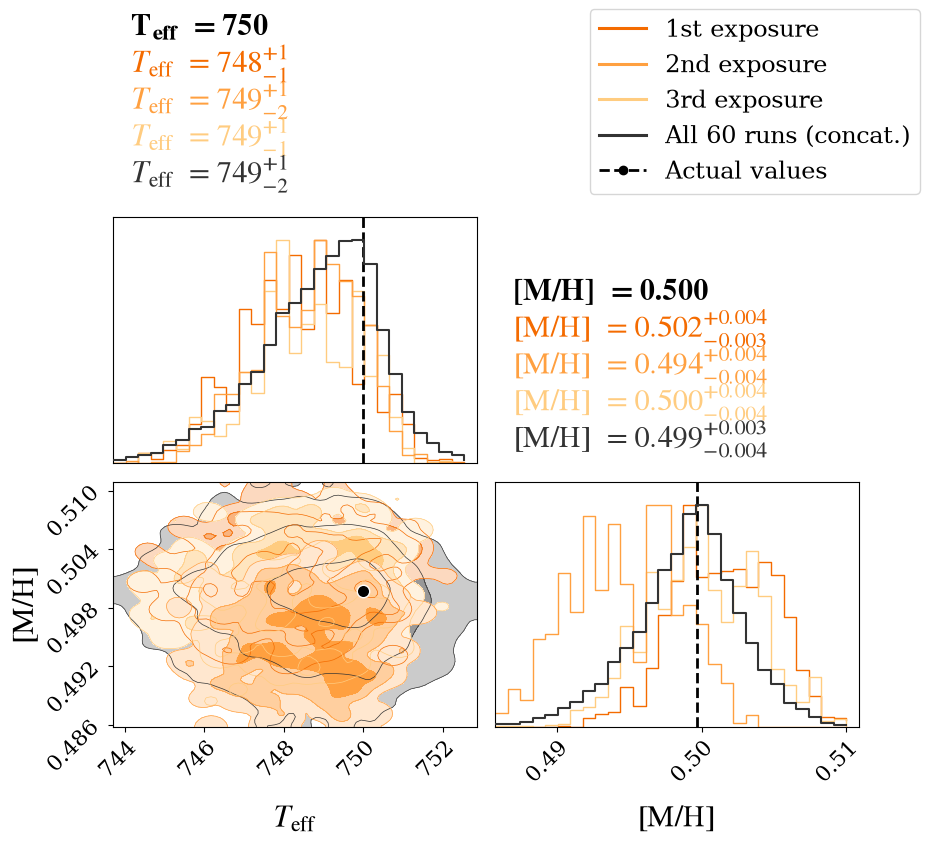}
    \caption{Posterior distributions analogous to Figure \ref{fig:scorner_aflep_nostar}, but including stellar speckle contamination ($\bigstar$ in Table \ref{tab:exposures_scenarios}). Adding stellar speckles and removing the continuum together degrade the individual exposure constraints by roughly a factor of two, yet the sequential exposures behave more stably over time. Consequently, the combined posterior shape is also approximately a factor of two wider than the speckle-free case.}
    \label{fig:scorner_aflep_speckles}
\end{figure}

\subsubsection{Comparison of contrasts ($c_p = 1.5 \times 10^{-3}$ to $1.5 \times 10^{-6}$)}

To explore the impact of varying planet-to-star contrast, we repeated the \formosa analysis across the speckle-free simulation set ($\diamond$'s and $\square$ in Table \ref{tab:exposures_scenarios}). 
These cases span contrast levels from $1.5 \times 10^{-3}$ down to $1.5 \times 10^{-6}$. 
Figure \ref{fig:scorner_contrasts_nostar} shows the resulting posterior distributions, with the full corner plot in Figure \ref{fig:corner_contrasts_nostar}.
Notably, we observe that the parameter uncertainties scale approximately linearly with the planetary signal: decreasing the contrast by a factor of 10 (planet is 10 times fainter) yields posterior constraints that are roughly 10 times less precise.

\subsection{Impact of stellar speckle and continuum removal}\label{ssec:yesstar}

\begin{figure*}[ht]
    \centering
    \includegraphics[width=0.95\linewidth]{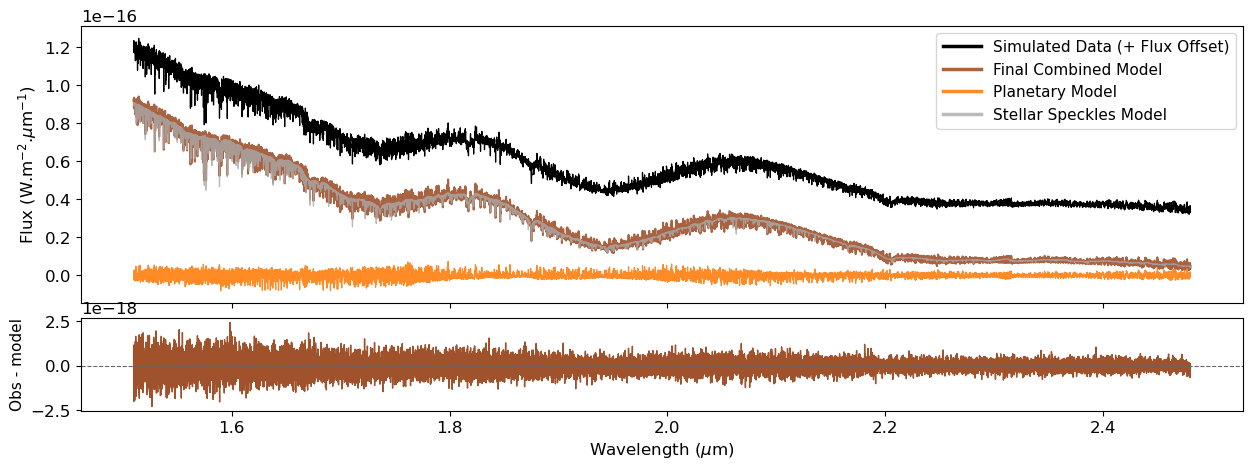}
    \caption{Simulation and best-fit spectral decomposition obtained with the \formosa HCI+HDS mode for the 1st exposure of the stellar-contaminated AF Lep b-like simulation. 
    The simulated MICADO data are shown in black (with a vertical offset for visualization), alongside the combined best-fit model in brown. This model is further decomposed into the continuum-free planetary contribution (orange) and the stellar speckle model (gray). 
    The bottom panel displays the residuals (data − final combined model) in brown.}
    \label{fig:fit_hchr}
\end{figure*}

\begin{figure}[ht]
\centering
    \includegraphics[width=0.95\linewidth]{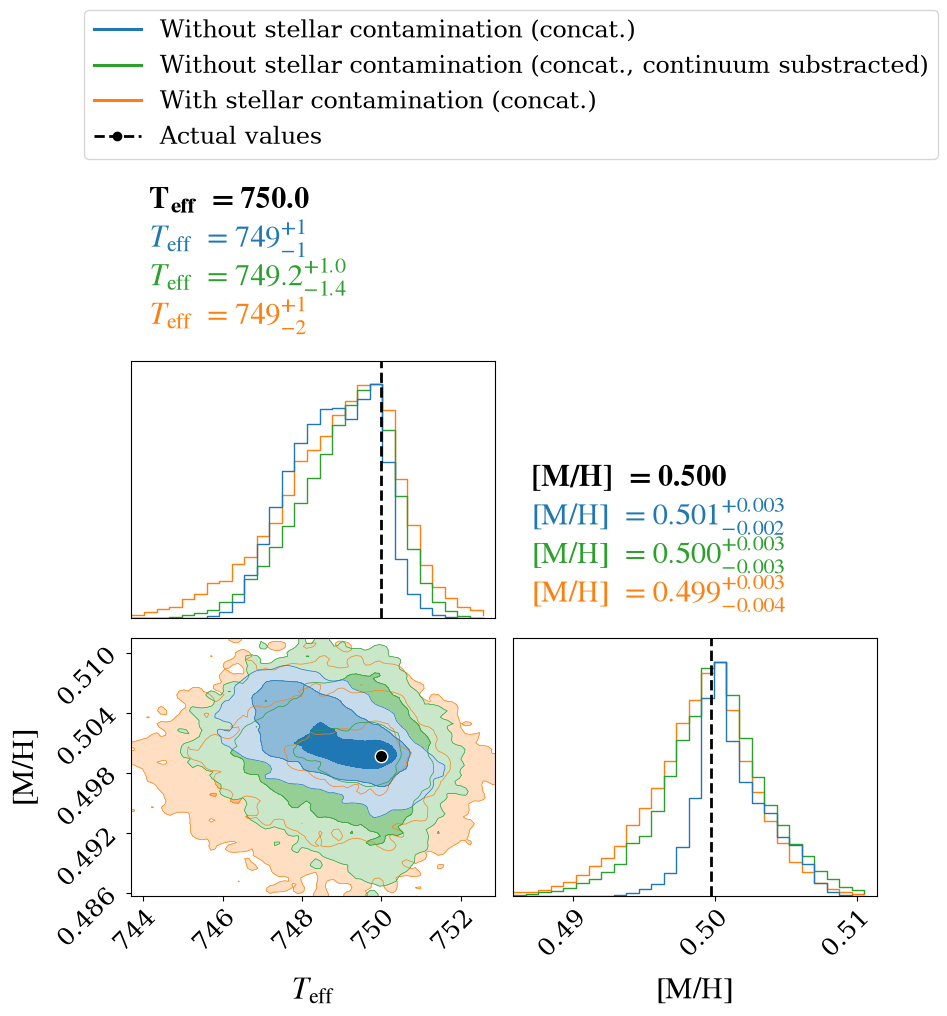}
    \caption{Comparison of concatenated posterior distributions for AF Lep b (contrast = $1.5 \times 10^{-4}$) simulations for three cases: without stellar contamination fitted with the continuum (blue; $\square$ in Table \ref{tab:exposures_scenarios}), without stellar contamination fitted with the continuum removed (green; $\square$ in Table \ref{tab:exposures_scenarios}), and with stellar contamination fitted with the continuum removed (orange; $\bigstar$ in Table \ref{tab:exposures_scenarios}).}
    \label{fig:scorner_comp_continuumandstar}
\end{figure}

With the speckle-free baseline established, we analyze the impact of stellar speckle contamination and spectral continuum removal. We begin with the nominal case at a contrast of $1.5 \times 10^{-4}$ and the 217 mas separation of AF Lep b ($\bigstar$ in Table \ref{tab:exposures_scenarios}), applying \formosa in its HCI+HDS mode (see Section \ref{sec:formosa}). Figure \ref{fig:scorner_aflep_speckles} shows the resulting posterior distributions, and the full corner plot is given in Figure \ref{fig:corner_aflep_speckles}.
The individual exposures now yield posteriors wider by a factor of $\sim$2, depending on the parameter. This broadening reflects both the loss of continuum information and the residual speckle noise, which contribute roughly equally (see below).

Figure \ref{fig:fit_hchr} displays the best-fit spectral decomposition obtained with \formosa in its HCI+HDS mode for the first exposure at the baseline separation and contrast of AF Lep b ($\bigstar$ in Table \ref{tab:exposures_scenarios}). Because this exposure falls near a telescope spider (position angle of $30^{\circ}$ in Figure \ref{fig:psf_slit_img}), sinusoidal modulations and the imprint of stellar lines are clearly visible in the data. The planetary contribution, without its continuum, is plotted in orange, the stellar speckle model in gray, and the residuals (data $-$ model) in the bottom panel.

We next compare the posterior distributions with and without stellar speckle contamination. To isolate the effect of continuum removal from that of the stellar speckles, we fit the planet-only simulations both with the standard \formosa mode, where the full continuum is modeled, and with the HCI+HDS mode (Eq. \ref{eq:hchr}), thus applying the same methodology as for the case with stellar contamination. Figures \ref{fig:scorner_comp_continuumandstar} and \ref{fig:corner_with_without_concat} present the posteriors for the three resulting cases: without stellar contamination and fitted with the continuum (blue; $\square$ in Table \ref{tab:exposures_scenarios}), without stellar contamination and fitted with the continuum removed (green; $\square$), and with stellar contamination and fitted with the continuum removed (orange; $\bigstar$).
Accounting for both the stellar contamination and the loss of continuum information broadens the posteriors by a factor of $\sim$2. As expected, the green solution lies between the blue and orange ones: approximately half of the loss in precision arises from the continuum removal and half from the stellar speckle contamination, with slight variations between parameters.
Note that this result assumes a perfect model vs data match (see Section \ref{sec:discu}).

\subsection{Comparison of varying contrasts and separations}\label{ssec:yesstar_all}

\begin{figure*}[h]
    \centering
    \includegraphics[width=0.95\linewidth]{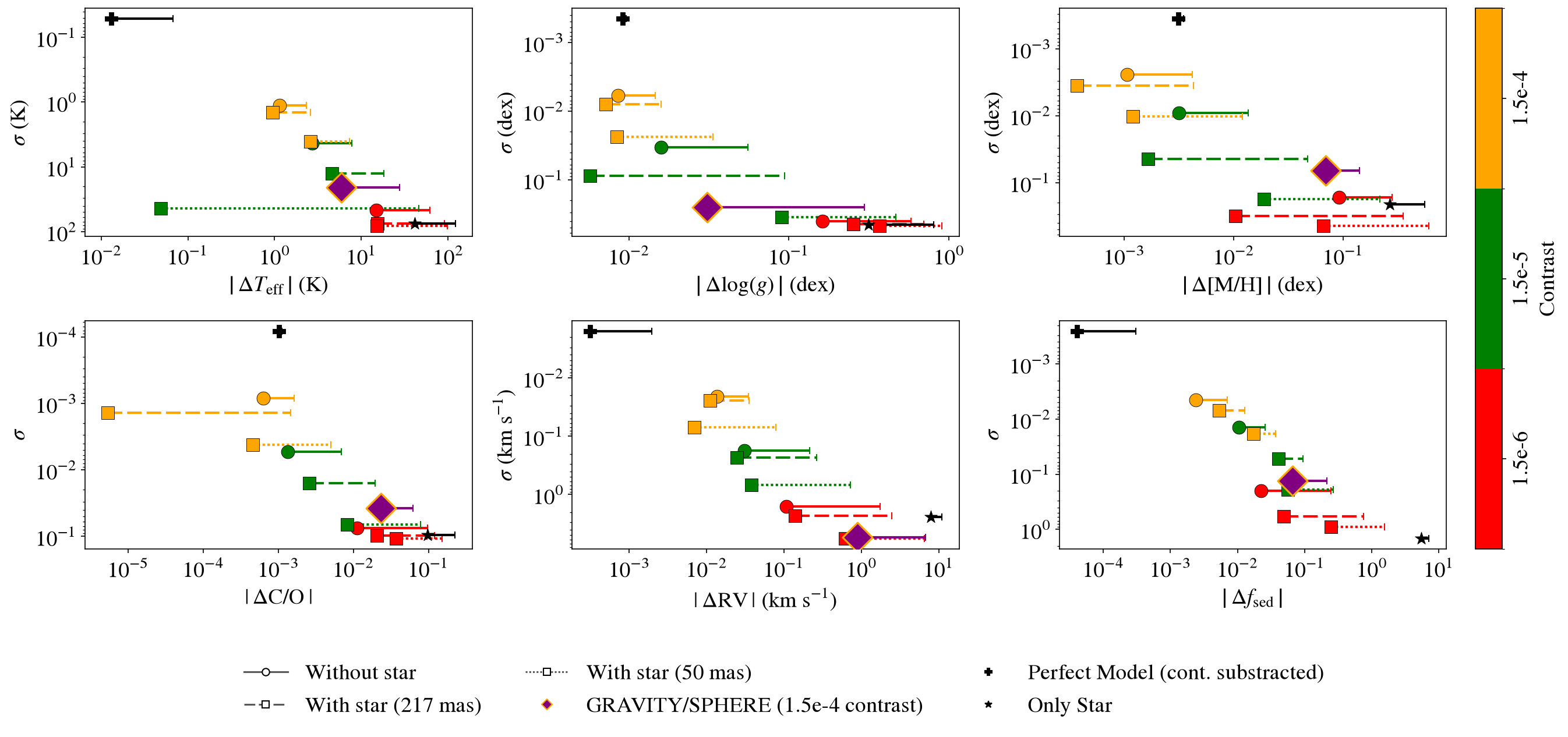}
    \caption{
    Posterior standard deviation ($\sigma$, inverted y-axis) versus absolute bias ($\Delta\theta = |\theta_{\rm ret}-\theta_{\rm true}|$) for each parameter. The metrics are compared across three separations (speckle-free: solid lines/circles; 217 mas: dashed/squares; 50 mas: dotted/squares) and three planet-to-star contrasts (baseline $1.5 \times 10^{-4}$ in orange, $1.5 \times 10^{-5}$ in green, and $1.5 \times 10^{-6}$ in red). Purple diamonds with orange outlines show the SPHERE+GRAVITY-like results. The black cross and black star represent the "perfect" \exor and the pure stellar contamination (no planetary signal) cases, respectively.
    }
    \label{fig:acc_prec}
\end{figure*}

To comprehensively evaluate the performance limits of MICADO's LSS mode, we expanded our forward-modeling analysis across the full set of stellar-contaminated simulations ($\times$'s and $\bigstar$ in Table \ref{tab:exposures_scenarios}). 
Applying the same modeling strategy used in Section \ref{ssec:yesstar} across the 60 exposures for all varying separations and contrasts, we performed a total of 960 independent \formosa HCI+HDS runs ($16 \times 60$).
Figure \ref{fig:corner_contrasts_withstar} and \ref{fig:corner_distances_withstar} in Appendix \ref{sec.a.formosa} display the posterior comparisons as a function of varying contrast at a fixed distance (217 mas) and varying distances at a fixed contrast ($1.5 \times 10^{-4}$), respectively.

After analyzing all simulations, we assessed the \formosa model quality using two metrics: precision, defined as the posterior standard deviation ($\sigma$), and accuracy, defined as the absolute bias from the ground truth ($\Delta\theta = |\theta_{\rm ret}-\theta_{\rm true}|$), with $\theta$ representing each free parameter. 
Figure \ref{fig:acc_prec} compares these metrics across three representative separations (50 mas, 217 mas for AF Lep b, and the speckle-free case) and three contrasts ($1.5 \times 10^{-4}$ to $1.5 \times 10^{-6}$). For clarity, we display only these 9 primary cases alongside the three extra control cases: the "perfect" \exor \texttt{k26} model fit, the pure stellar speckle analysis, and the SPHERE+GRAVITY results ($^a$, $^b$, and $^c$ in Table \ref{tab:exposures_scenarios}).
Detailed \formosa posteriors for the "perfect" \exor \texttt{k26} and the pure stellar speckle case are provided in Figures \ref{fig:corner_perf_exorem} and \ref{fig:corner_onlystar_expos}. 
Figure \ref{fig:acc_prec} shows that all parameters generally scale linearly: a tenfold improvement in precision yields an approximately tenfold improvement in accuracy, with the best and worst cases located in the upper-left and lower-right corners, respectively.

We also quantified the quality of the fits using the Root Mean Squared Error (RMSE), detailed in Appendix \ref{sec.a.comparisons}. Specifically, Figure \ref{fig:heat_map} shows a heatmap of RMSE versus separation and contrast for all simulated cases. In this figure, we observe that some parameters remain more stable (e.g., \Teff, \logg, \co). In contrast, others degrade more rapidly (e.g., \fsed, \met, RV), highlighting the varying sensitivities across the grid dimensions.

\section{Discussion and perspectives}\label{sec:discu}

While the absolute precision of our retrieved parameters may not perfectly match on-sky MICADO observations, the relative scaling of uncertainties as a function of target contrast and angular separation accurately reflects reality. 
In terms of observing strategy, although a single 30-second exposure could theoretically yield valid results, sequences spanning tens of minutes represent the safest operational approach, as a single frame cannot properly capture or quantify slit-loss variations driven by dynamic atmospheric turbulence. 
Depending on host-star brightness, exposure times can be optimized, enabling deeper planet-to-star contrast limits for favorable targets than the baseline cases considered here.

In our baseline analysis, we slightly penalize SPHERE by excluding wavelengths below $1.5 \mathrm{\mu}$m. Nevertheless, MICADO's improvement remains transformative, especially when considering integration time. The GRAVITY observations of AF Lep b presented by \citet{Balmer2025} required 9 hours of total integration, whereas with MICADO we achieve vastly superior precision in a simulated sequence of just 30 minutes. 
Across our simulated sequences, we observe that performance degradation with target contrast is approximately linear, with a factor of ten decrease in flux yielding roughly ten times broader posteriors. 
In contrast, performance degrades less rapidly with separation; simulations at 50 mas show more pronounced degradation due to proximity to the host star, while solutions at larger separations remain significantly more stable (Figure \ref{fig:corner_distances_withstar}).

Our work captures fundamental contrast limits and proposes a modeling strategy for MICADO's first light, but several instrumental and observational effects remain to be incorporated in future first-light preparatory work.
For example, to post-process the data, we opted for forward modeling rather than traditional spatial or spectral deconvolution \citep[e.g.,][]{Thatte2007}. Preliminary tests showed that numerical residuals from aggressive post-processing subtraction often exceeded the faint planetary signal (see \citealp{PalmaBifani2023sf2a}). 
Nevertheless, principal component analysis (PCA)-based spectral deconvolution using advanced methods like Signal-Safe Speckle Subtraction \citep[4S;][]{Bonse2025} is promising, but its application remains to be studied. 
Similarly, our assessment of continuum removal (Section \ref{sec:analysis}) assumes a perfect match between the model and the data. In real observations, model systematics combined with the loss of continuum information can bias the inferred parameters. For instance, high-resolution, continuum-subtracted analyses have yielded temperatures that are overestimated compared to photometric constraints \citep[e.g., for $\beta$ Pic b;][]{Landman2024}. In practice, jointly fitting MICADO LSS spectra with low-resolution spectra or photometry would help anchor the continuum and mitigate this bias \citep[see the methodology of][]{Ravet2026a}.
Another avenue to explore is detailed modeling of chromatic slit losses across varied atmospheric conditions, a broader diversity of stellar/planetary spectral templates, and detector-level systematics simulated via tools like \texttt{ScopeSIM} \citep{ScopeSIM}.

Nevertheless, MICADO's LSS observing mode opens unprecedented astrophysical avenues, for example:\\
%
\textbf{(1)} 
In just a few nights of ELT time, MICADO could conduct a rapid mini-survey targeting the benchmark population of directly imaged exoplanets and brown dwarfs, as well as the thousands of astrometrically detected companions anticipated from Gaia DR4 and DR5 \citep{Lammers2026} (see Appendix \ref{sec.a.yield}). 
For newly discovered targets, we suggest an initial detection campaign using MICADO's coronagraphic imaging mode, followed by LSS spectroscopic characterization.
A high-precision HK band spectral library will enable systematic constraints on $T_{\mathrm{eff}}$, $\log g$, cloud properties ($f_{\mathrm{sed}}$), and variations in $\mathrm{C/O}$ and $[\mathrm{M/H}]$ across planetary and architectural properties, directly testing formation and evolutionary pathways against isolated young brown dwarfs.\\
%
\textbf{(2)} 
MICADO's high sensitivity will extend high-contrast imaging combined with high-resolution spectroscopy (HCI-HRS) to companions in more distant star-forming regions (e.g., Orion, Hyades). The long slit will facilitate investigations into how local environmental density and radiation fields impact atmospheric properties across field populations.
Evaluating the operational trade-offs between the nominal SCAO mode and the MORFEO MCAO module will be critical for determining MICADO's sensitivity to companions around faint, distant, or old host stars, as well as cooler, isolated substellar objects.\\
%
\textbf{(3)} 
The high throughput, broad wavelength coverage, and high spectral resolution will allow access to fine chemical signatures, such as the measurement of isotope ratios (e.g., $^{13}\text{C}$/$^{12}\text{C}$, $^{18}\text{O}$/$^{16}\text{O}$, D/H), enabling sensitive diagnostics of planetesimal accretion locations relative to disk snowlines \citep{Molliere2019}. 
This also opens the possibility to detect and resolve Hydrogen accretion lines (e.g., $\text{Pa}_\beta$, $\text{Br}_\gamma$), directly tracing shock structures from circumstellar and circumplanetary disks onto young, actively forming planetary atmospheres \citep{Marleau2026}.
In addition, the HK bands cover several refractory and minor-species. In the H band, FeH absorption features across $\sim$1.56 - 1.76 $\mu$m trace iron-bearing chemistry and cloud condensation \citep{Cushing2003}, while in the K band, atomic lines such as the Na\,\textsc{i} doublet ($\sim$2.206 - 2.209 $\mu$m) and the Ca\,\textsc{i} triplet ($\sim$2.261--2.265 $\mu$m) provide probes of metallicity and surface gravity \citep{Cushing2005}. Although refractory species like FeH and Ca\,\textsc{i} are largely depleted by condensation in cool, L-T transition planets like AF Lep b ($\Teff \sim 750$\,K), MICADO LSS could target them in warmer young giants and late-M/L-type companions (with additional features such as CrH, TiO, VO, Fe\,\textsc{i}, and K\,\textsc{i} accessible in the IzY and J bands; \citealt{Cushing2005}). Conversely, at cooler temperatures, minor volatile species such as NH$_3$ and H$_2$S can be resolved across the 1.46 - 2.48 $\mu$m window \citep{Tannock2022}, together with weak near-infrared CO$_2$ bands, complementing stronger mid-infrared detections such as those from JWST \citep[e.g.,][]{Xuan2026}.
Quantifying the exact detectability of these chemical signatures and accretion tracers with MICADO LSS remains an important avenue for future simulations.\\
%
\textbf{(4)} 
MICADO LSS observations will also enable time-series spectroscopy. By monitoring rotational line broadening and spectral variability across planetary rotation periods, one could constrain 3D atmospheric dynamics, circulation patterns, and cloud patchiness predicted by general circulation models \citep[e.g.,][]{Tan2025, Teinturier2026}. A natural next step is to integrate time-dependent 3D atmospheric simulations into our framework to evaluate MICADO's ability to constrain latitudinal variations in chemical composition and cloud structure \citep{Charnay2026}, and perform Doppler imaging on benchmark companions \citep{Crossfield2014}. Such observations are usually done with high-resolution spectrographs ($R_{\lambda} = 50\,000 - 100\,000$). However, MICADO's resolution of $R_{\lambda} = 20\,000$ could be enough for targets with high signal-to-noise ratio and large vsini ($> 20 $km/s). In particular, $\beta$ Pictoris b could be a perfect candidate to test mapping with MICADO. \\
%
\textbf{(5)} 
The LSS spatial extent provides a data structure well suited to characterizing extended circumstellar features, such as protoplanetary disks, debris disks, and jets.
Furthermore, for tight binaries or targets at very small angular separations, MICADO's Integral Field Unit (IFU) mode, designed as a sequence of parallel slicers, is a powerful alternative that remains to be explored through synthetic simulations.\\
%
\textbf{(6)} 
MICADO's LSS capabilities will operate synergistically within the broader landscape of next-generation facilities. 
For instance, as direct imaging transitions toward the reflected-light regime, evaluating MICADO's short-wavelength filters (IzY and J bands) will be crucial for probing reflected light from closer, older, or cooler planets, providing vital follow-up for Roman Space Telescope discoveries.
Furthermore, MICADO atmospheric characterization will lay essential groundwork for complementary mid-infrared observations with METIS. 
Ultimately, as the ELT enters its full operational era with HARMONI and ANDES coming online in the mid-2030s, MICADO first-light campaigns will directly inform observational strategies for high spatial/spectral resolution with HARMONI, ultra-high-resolution spectroscopy with ANDES ($R_{\lambda} \sim 100\,000$), and the ultimate HCI-HRS capabilities envisioned for PCS.

\section{Conclusions}\label{sec:concl}

This study contributes to a broader community effort to prepare for the ELT era. Extensive simulation work is currently underway across future ELT instruments and observing modes, including MICADO's dedicated high-contrast imaging mode \citep{Baudoz2024}, METIS coronagraphy for temperate exoplanets \citep{Carlomagno2020}, ANDES high-resolution cross-correlation spectroscopy \citep{Marconi2022, Dash2026}, HARMONI integral field spectroscopy \citep{Houlle2021, Vaughan2024}, and the ultimate capabilities of PCS \citep{Kasper2021}. 
By quantifying the atmospheric characterization performance of MICADO LSS, this work addresses a key gap in these preparatory efforts and offers insights to help optimize observing strategies across the entire ELT instrument suite.

With ELT/MICADO first light anticipated for 2030, this study presents the first in-depth performance analysis of its Long-Slit Spectroscopy (LSS) mode for characterizing directly imaged exoplanets. Using realistic HK band simulations, we show that MICADO can robustly characterize young gas giants down to 50-100 times fainter than AF Lep b and at least half as close to its host in under an hour of observing time. For our baseline scenario mimicking AF Lep b, the LSS mode retrieves the fundamental atmospheric parameters with $< 1\%$ accuracy. 
Including a realistic stellar speckle field and removing the spectral continuum together degrade the precision of the retrieved parameters by a factor of $\sim$2, with roughly equal contributions from each effect, yet the atmospheric properties remain tightly constrained.

Beyond this baseline, our forward-modeling results show predictable scaling of the instrument's performance across environments. Specifically, posterior-distribution broadening scales roughly linearly with planet-to-star contrast: a target that is $10\times$ fainter yields parameter uncertainties that are approximately $10\times$ wider. Crucially, our simulations show that a single sub-hour sequence of MICADO LSS observations can match the parameter constraints currently achieved by state-of-the-art VLT SPHERE+GRAVITY data for a planet $\sim 100\times$ fainter than AF Lep b.

Building on these findings, we outlined provisional first-light science programs for MICADO LSS (Section \ref{sec:discu}). These include rapid surveys of known and Gaia-detected companions, characterization of companions in more distant star-forming regions, isotopologue and accretion-line measurements, time-resolved spectroscopy and Doppler imaging, and studies of extended circumstellar structures. Right from ELT first light, this observing mode will therefore be highly competitive, enabling detailed physical and chemical characterization of exoplanetary atmospheres beyond the reach of current facilities.

\begin{acknowledgements}
We acknowledge the support of the MICADO and MORFEO consortia and their respective science teams. We specifically thank the French MICADO team at LIRA and the MORFEO team at IPAG for their direct support to this project.
\end{acknowledgements}

\bibliographystyle{aa} 
\bibliography{biblio}

\begin{thebibliography}{77}
\expandafter\ifx\csname natexlab\endcsname\relax\def\natexlab#1{#1}\fi

\bibitem[{{Allard} {et~al.}(2012){Allard}, {Homeier}, {Freytag}, \&
  {Sharp}}]{Allard2012}
{Allard}, F., {Homeier}, D., {Freytag}, B., \& {Sharp}, C.~M. 2012, in EAS
  Publications Series, Vol.~57, EAS Publications Series, ed. C.~{Reyl{\'e}},
  C.~{Charbonnel}, \& M.~{Schultheis}, 3--43

\bibitem[{{Balmer} {et~al.}(2025){Balmer}, {Franson}, {Chomez}, {Pueyo},
  {Stolker}, {Lacour}, {Nowak}, {Nasedkin}, {Bonse}, {Thorngren},
  {Palma-Bifani}, {Molli{\`e}re}, {Wang}, {Zhang}, {Chavez}, {Kammerer},
  {Blunt}, {Bowler}, {Bonnefoy}, {Brandner}, {Charnay}, {Chauvin}, {Henning},
  {Lagrange}, {Pourr{\'e}}, {Rickman}, {De Rosa}, {Vigan}, \&
  {Winterhalder}}]{Balmer2025}
{Balmer}, W.~O., {Franson}, K., {Chomez}, A., {et~al.} 2025, \aj, 169, 30

\bibitem[{{Baudino} {et~al.}(2015){Baudino}, {B{\'e}zard}, {Boccaletti},
  {Bonnefoy}, {Lagrange}, \& {Galicher}}]{Baudino2015}
{Baudino}, J.~L., {B{\'e}zard}, B., {Boccaletti}, A., {et~al.} 2015, \aap, 582,
  A83

\bibitem[{{Baudino} {et~al.}(2017){Baudino}, {Molli{\`e}re}, {Venot},
  {Tremblin}, {B{\'e}zard}, \& {Lagage}}]{Baudino2017}
{Baudino}, J.-L., {Molli{\`e}re}, P., {Venot}, O., {et~al.} 2017, \apj, 850,
  150

\bibitem[{{Baudoz} {et~al.}(2024){Baudoz}, {Huby}, {Dupuis}, {Lecoeur},
  {Schleipen}, {Kervella}, {Rousset}, {Cl{\'e}net}, {Chemla}, {Cohen}, {De Batz
  de Trenquelle}, {Boccaletti}, \& {Davies}}]{Baudoz2024}
{Baudoz}, P., {Huby}, E., {Dupuis}, O., {et~al.} 2024, in Adaptive Optics
  Systems IX, Vol. 13097, Proc. SPIE, 1309752

\bibitem[{Best {et~al.}(2025)Best, Dupuy, Liu, Sanghi, Siverd, \&
  Zhang}]{Best2025}
Best, W., Dupuy, T., Liu, M., {et~al.} 2025, The UltracoolSheet: Photometry,
  Astrometry, Spectroscopy, and Multiplicity for 4000+ Ultracool Dwarfs and
  Imaged Exoplanets

\bibitem[{Blain {et~al.}(2021)Blain, Charnay, \& B{\'{e}}zard}]{Blain2021}
Blain, D., Charnay, B., \& B{\'{e}}zard, B. 2021, \aap, 646, A15

\bibitem[{{Bonse} {et~al.}(2025){Bonse}, {Gebhard}, {Dannert}, {Absil},
  {Cantalloube}, {Christiaens}, {Cugno}, {Garvin}, {Hayoz}, {Kasper},
  {Matthews}, {Sch{\"o}lkopf}, \& {Quanz}}]{Bonse2025}
{Bonse}, M.~J., {Gebhard}, T.~D., {Dannert}, F.~A., {et~al.} 2025, \aj, 169,
  194

\bibitem[{Bowler(2016)}]{Bowler2016}
Bowler, B.~P. 2016, Publications of the Astronomical Society of the Pacific,
  128, 102001

\bibitem[{{Carlomagno} {et~al.}(2020){Carlomagno}, {Delacroix}, {Absil},
  {Cantalloube}, {G{\'o}mez Gonz{\'a}lez}, {Glasse}, {Kenworthy}, {Baudoz},
  {Brandl}, \& {Casalta}}]{Carlomagno2020}
{Carlomagno}, B., {Delacroix}, C., {Absil}, O., {et~al.} 2020, Journal of
  Astronomical Telescopes, Instruments, and Systems, 6, 035005

\bibitem[{{Charnay} {et~al.}(2018){Charnay}, {B{\'e}zard}, {Baudino},
  {Bonnefoy}, {Boccaletti}, \& {Galicher}}]{mod_Charnay2018}
{Charnay}, B., {B{\'e}zard}, B., {Baudino}, J.~L., {et~al.} 2018, \apj, 854,
  172

\bibitem[{{Charnay} {et~al.}(2026){Charnay}, {de Regt}, {Ravet}, {Teinturier},
  {Kiefer}, {Chauvin}, {Denis}, {Bonnefoy}, {Palma-Bifani}, {Radcliffe}, \&
  {Vigan}}]{Charnay2026}
{Charnay}, B., {de Regt}, S., {Ravet}, M., {et~al.} 2026, arXiv e-prints,
  arXiv:2607.11642

\bibitem[{Christiansen {et~al.}(2025)Christiansen, McElroy, Harbut, Ciardi,
  Crane, Good, Hardegree-Ullman, Kesseli, Lund, Lynn, Muthiar, Nilsson,
  Oluyide, Papin, Rivera, Swain, Susemiehl, Tam, van Eyken, \&
  Beichman}]{Christiansen2025}
Christiansen, J.~L., McElroy, D.~L., Harbut, M., {et~al.} 2025, The Planetary
  Science Journal, 6, 186

\bibitem[{Cirasuolo {et~al.}(2024)Cirasuolo, Tamai, Koehler, Biancat-Marchet,
  Gonz{'{a}}les~Herrera, \& the ELT~Team}]{Cirasuolo2024}
Cirasuolo, M., Tamai, R., Koehler, B., {et~al.} 2024, The Messenger, 192, 3

\bibitem[{{Cl{\'e}net} {et~al.}(2026){Cl{\'e}net}, {Lapeyr{\`e}re}, {Gendron},
  {Vidal}, {Chapron}, {Cohen}, {Guieu}, {Dembet}, {Meyer}, {Sevin}, {Chemla},
  {Dupuis}, {Cloiseau}, {Fasola}, {Hussein}, {Isambert}, {Gaudemard},
  {Ferreira}, {Locatelli}, {Gautherot}, {Poyard}, {Ghouchou}, {Tisserand},
  {Blin}, {Berthe}, {Ramalingam}, {Collin}, {Porras}, {Levraud}, {Kulcs{\'a}r},
  {Raynaud}, {Sassolas}, {Pinard}, {Michel}, {Blanchard}, {Ibn Ta{\"\i}eb},
  {Wang}, {Maria}, {Buey}, {Chevalier}, {Taburet}, {Djetten}, {Meyer},
  {Baudoz}, {Huby}, {Rabien}, {Sturm}, \& {Davies}}]{Clenet2026}
{Cl{\'e}net}, Y., {Lapeyr{\`e}re}, V., {Gendron}, E., {et~al.} 2026, arXiv
  e-prints, arXiv:2607.12854

\bibitem[{{Crossfield}(2014)}]{Crossfield2014}
{Crossfield}, I. J.~M. 2014, \aap, 566, A130

\bibitem[{{Crossfield} {et~al.}(2012){Crossfield}, {Hansen}, \&
  {Barman}}]{Crossfield2012}
{Crossfield}, I. J.~M., {Hansen}, B. M.~S., \& {Barman}, T. 2012, \apj, 746, 46

\bibitem[{{Currie} {et~al.}(2023){Currie}, {Biller}, {Lagrange}, {Marois},
  {Guyon}, {Nielsen}, {Bonnefoy}, \& {De Rosa}}]{Currie2023}
{Currie}, T., {Biller}, B., {Lagrange}, A., {et~al.} 2023, in Astronomical
  Society of the Pacific Conference Series, Vol. 534, Protostars and Planets
  VII, ed. S.~{Inutsuka}, Y.~{Aikawa}, T.~{Muto}, K.~{Tomida}, \& M.~{Tamura}
  (ASP), 799

\bibitem[{Cushing {et~al.}(2003)Cushing, Rayner, Davis, \& Vacca}]{Cushing2003}
Cushing, M.~C., Rayner, J.~T., Davis, S.~P., \& Vacca, W.~D. 2003, The
  Astrophysical Journal, 582, 1066

\bibitem[{{Cushing} {et~al.}(2005){Cushing}, {Rayner}, \&
  {Vacca}}]{Cushing2005}
{Cushing}, M.~C., {Rayner}, J.~T., \& {Vacca}, W.~D. 2005, \apj, 623, 1115

\bibitem[{{Cutri} {et~al.}(2003){Cutri}, {Skrutskie}, {van Dyk}, {Beichman},
  {Carpenter}, {Chester}, {Cambresy}, {Evans}, {Fowler}, {Gizis}, {Howard},
  {Huchra}, {Jarrett}, {Kopan}, {Kirkpatrick}, {Light}, {Marsh}, {McCallon},
  {Schneider}, {Stiening}, {Sykes}, {Weinberg}, {Wheaton}, {Wheelock}, \&
  {Zacarias}}]{vizier}
{Cutri}, R.~M., {Skrutskie}, M.~F., {van Dyk}, S., {et~al.} 2003, {VizieR
  Online Data Catalog: 2MASS All-Sky Catalog of Point Sources (Cutri+ 2003)},
  VizieR On-line Data Catalog: II/246. Originally published in: University of
  Massachusetts and Infrared Processing and Analysis Center, (IPAC/California
  Institute of Technology) (2003)

\bibitem[{{Dash} {et~al.}(2026){Dash}, {Dubey}, \& {Majumdar}}]{Dash2026}
{Dash}, S., {Dubey}, D., \& {Majumdar}, L. 2026, arXiv e-prints,
  arXiv:2602.22830

\bibitem[{{Davies} {et~al.}(2021){Davies}, {H{\"o}rmann}, {Rabien}, {Sturm},
  {Alves}, {Cl{\'e}net}, {Kotilainen}, {Lang-Bardl}, {Nicklas}, {Pott},
  {Tolstoy}, {Vulcani}, \& {MICADO Consortium}}]{Davies2021}
{Davies}, R., {H{\"o}rmann}, V., {Rabien}, S., {et~al.} 2021, The Messenger,
  182, 17

\bibitem[{De~Rosa {et~al.}(2023)De~Rosa, Nielsen, Wahhaj, Ruffio, Kalas, Peck,
  Hirsch, \& Roberson}]{deRosa2023}
De~Rosa, R.~J., Nielsen, E.~L., Wahhaj, Z., {et~al.} 2023, \aap, 672, A94

\bibitem[{{Delorme} {et~al.}(2021){Delorme}, {Jovanovic}, {Echeverri}, {Mawet},
  {Kent Wallace}, {Bartos}, {Cetre}, {Wizinowich}, {Ragland}, {Lilley}, \&
  et~al.}]{Delorme2021}
{Delorme}, J.-R., {Jovanovic}, N., {Echeverri}, D., {et~al.} 2021, Journal of
  Astronomical Telescopes, Instruments, and Systems, 7, 035006

\bibitem[{{Denis} {et~al.}(2025){Denis}, {Vigan}, {Costes}, {Chauvin},
  {Radcliffe}, {Ravet}, {Balmer}, {Palma-Bifani}, {Petrus}, {Parmentier},
  {Martos}, {Simonnin}, {Bonnefoy}, {Cadet}, {Forveille}, {Charnay}, {Kiefer},
  {Lagrange}, {Chiavassa}, {Stolker}, {Lavail}, {Godoy}, {Janson}, {Pourcelot},
  {Delorme}, {Rickman}, {Cont}, {Reiners}, {De Rosa}, {Anwand-Heerwart},
  {Charles}, {Costille}, {El Morsy}, {Garcia}, {Houll{\'e}}, {Lopez}, {Murray},
  {Muslimov}, {Otten}, {Paufique}, {Phillips}, {Seemann}, {Viret}, \&
  {Zins}}]{Denis2025}
{Denis}, A., {Vigan}, A., {Costes}, J., {et~al.} 2025, \aap, 696, A6

\bibitem[{{Denis} {et~al.}(2026){Denis}, {Vigan}, {Costes}, {Chauvin},
  {Radcliffe}, {Ravet}, {Balmer}, {Palma-Bifani}, {Petrus}, {Parmentier},
  {Martos}, {Simonnin}, {Bonnefoy}, {Cadet}, {Forveille}, {Charnay}, {Kiefer},
  {Lagrange}, {Chiavassa}, {Stolker}, {Lavail}, {Godoy}, {Janson}, {Pourcelot},
  {Delorme}, {Rickman}, {Cont}, {Reiners}, {De Rosa}, {Anwand-Heerwart},
  {Charles}, {Costille}, {El Morsy}, {Garcia}, {Houll{\'e}}, {Lopez}, {Murray},
  {Muslimov}, {Otten}, {Paufique}, {Phillips}, {Seemann}, {Viret}, \&
  {Zins}}]{Denis2026}
{Denis}, A., {Vigan}, A., {Costes}, J., {et~al.} 2026, \aap, 707, L13

\bibitem[{{Dorn} {et~al.}(2023){Dorn}, {Bristow}, {Smoker}, {Rodler}, {Lavail},
  {Accardo}, {van den Ancker}, {Baade}, {Baruffolo}, {Courtney-Barrer}, \&
  et~al.}]{Dorn2023}
{Dorn}, R.~J., {Bristow}, P., {Smoker}, J.~V., {et~al.} 2023, \aap, 671, A24

\bibitem[{{ESO\,ELT}(2026)}]{ESO_ELT_facts}
{ESO\,ELT}. 2026, {Facts about the ELT},
  \url{https://elt.eso.org/about/facts/}, accessed: 2026-07-30

\bibitem[{{ESO\,ELT\,MICADO}(2026)}]{MICADO_ESO}
{ESO\,ELT\,MICADO}. 2026, {MICADO: Multi-AO Imaging Camera for Deep
  Observations}, \url{https://elt.eso.org/instrument/MICADO/}, accessed:
  2026-07-23

\bibitem[{{Extrasolar Planets Encyclopaedia}(2026)}]{exoplanet_eu_catalog}
{Extrasolar Planets Encyclopaedia}. 2026, Interactive Extra-solar Planets
  Catalog, \url{https://exoplanet.eu/catalog/}, accessed: 2026-07-30

\bibitem[{{Filippenko}(1982)}]{Filippenko1982}
{Filippenko}, A.~V. 1982, \pasp, 94, 715

\bibitem[{Follette(2023)}]{Follette2023}
Follette, K.~B. 2023, Publications of the Astronomical Society of the Pacific,
  135, 093001

\bibitem[{ForMoSA-Collaboration {et~al.}(2026)ForMoSA-Collaboration, Petrus,
  Palma-Bifani, Ravet, Denis, Rajpoot, Bonnefoy, Chauvin, Vigan, Radcliffe,
  Requeijo, \& Hoy}]{formosa2026}
ForMoSA-Collaboration, Petrus, S., Palma-Bifani, P., {et~al.} 2026, arXiv
  e-prints, arXiv:2607.26243

\bibitem[{Franson {et~al.}(2023)Franson, Bowler, Zhou, Pearce,
  Bardalez~Gagliuffi, Biddle, Brandt, Crepp, Dupuy, Faherty, Jensen-Clem,
  Morgan, Sanghi, Theissen, Tran, \& Wolf}]{Franson2023}
Franson, K., Bowler, B.~P., Zhou, Y., {et~al.} 2023, The Astrophysical Journal
  Letters, 950, L19

\bibitem[{{Houll{\'e}} {et~al.}(2021){Houll{\'e}}, {Vigan}, {Carlotti},
  {Choquet}, {Cantalloube}, {Phillips}, {Sauvage}, {Schwartz}, {Otten},
  {F{\'e}nart}, {Muslimov}, {Thatte}, {Tecza}, {Burtscher}, {Kruells}, {Mateo},
  \& {Gonzalez}}]{Houlle2021}
{Houll{\'e}}, M., {Vigan}, A., {Carlotti}, A., {et~al.} 2021, \aap, 652, A67

\bibitem[{{Huby} {et~al.}(2024){Huby}, {Baudoz}, {Vidal}, {Baran},
  {Cl{\'e}net}, \& {Davies}}]{Huby2024}
{Huby}, E., {Baudoz}, P., {Vidal}, F., {et~al.} 2024, arXiv e-prints,
  arXiv:2408.17123

\bibitem[{{Kasagi} {et~al.}(2025){Kasagi}, {Kawashima}, {Kawahara}, {Kotani},
  {Masuda}, {Ahn}, {Guyon}, {Hirano}, {Jovanovic}, {Kuzuhara}, \&
  et~al.}]{Kasagi2025}
{Kasagi}, Y., {Kawashima}, Y., {Kawahara}, H., {et~al.} 2025, \aj, 170, 211

\bibitem[{{Kasper} {et~al.}(2021){Kasper}, {Cerpa Urra}, {Pathak}, {Heritier},
  {V{\'e}rinaud}, {Leveratto}, {Madec}, {B{\'e}chet}, {Boccaletti}, {Gendron},
  {Huby}, {Keller}, {Kenworthy}, {Lagrange}, {Vigan}, {Sauvage}, {Snellen},
  {Snik}, \& {Otten}}]{Kasper2021}
{Kasper}, M., {Cerpa Urra}, N., {Pathak}, P., {et~al.} 2021, The Messenger,
  182, 38

\bibitem[{{Kotani} {et~al.}(2020){Kotani}, {Kawahara}, {Ishizuka}, {Jovanovic},
  {Vievard}, {Lozi}, {Sahoo}, {Guyon}, {Yoneta}, \& {Tamura}}]{Kotani2020}
{Kotani}, T., {Kawahara}, H., {Ishizuka}, M., {et~al.} 2020, in Society of
  Photo-Optical Instrumentation Engineers (SPIE) Conference Series, Vol. 11448,
  Adaptive Optics Systems VII, ed. L.~{Schreiber}, D.~{Schmidt}, \&
  E.~{Vernet}, 1144878

\bibitem[{{Lacour} {et~al.}(2021){Lacour}, {Wang}, {Rodet}, {Nowak},
  {Shangguan}, {Beust}, {Lagrange}, {Abuter}, {Amorim}, {Asensio-Torres},
  {Benisty}, {Berger}, {Blunt}, {Boccaletti}, {Bohn}, {Bolzer}, {Bonnefoy},
  {Bonnet}, {Bourdarot}, {Brandner}, {Cantalloube}, {Caselli}, {Charnay},
  {Chauvin}, {Choquet}, {Christiaens}, {Cl{\'e}net}, {Coud{\'e} Du Foresto},
  {Cridland}, {Dembet}, {Dexter}, {de Zeeuw}, {Drescher}, {Duvert}, {Eckart},
  {Eisenhauer}, {Gao}, {Garcia}, {Garcia Lopez}, {Gendron}, {Genzel},
  {Gillessen}, {Girard}, {Haubois}, {Hei{\ss}el}, {Henning}, {Hinkley},
  {Hippler}, {Horrobin}, {Houll{\'e}}, {Hubert}, {Jocou}, {Kammerer},
  {Keppler}, {Kervella}, {Kreidberg}, {Lapeyr{\`e}re}, {Le Bouquin},
  {L{\'e}na}, {Lutz}, {Maire}, {M{\'e}rand}, {Molli{\`e}re}, {Monnier},
  {Mouillet}, {Nasedkin}, {Ott}, {Otten}, {Paladini}, {Paumard}, {Perraut},
  {Perrin}, {Pfuhl}, {Rickman}, {Pueyo}, {Rameau}, {Rousset}, {Rustamkulov},
  {Samland}, {Shimizu}, {Sing}, {Stadler}, {Stolker}, {Straub}, {Straubmeier},
  {Sturm}, {Tacconi}, {van Dishoeck}, {Vigan}, {Vincent}, {von Fellenberg},
  {Ward-Duong}, {Widmann}, {Wieprecht}, {Wiezorrek}, {Woillez}, {Yazici},
  {Young}, \& {Gravity Collaboration}}]{Lacour2021}
{Lacour}, S., {Wang}, J.~J., {Rodet}, L., {et~al.} 2021, \aap, 654, L2

\bibitem[{{Lammers} \& {Winn}(2026)}]{Lammers2026}
{Lammers}, C. \& {Winn}, J.~N. 2026, \aj

\bibitem[{{Landman} {et~al.}(2024){Landman}, {Stolker}, {Snellen}, {Costes},
  {de Regt}, {Zhang}, {Gandhi}, {Molliere}, {Kesseli}, {Vigan}, \&
  {Sanchez-L{\'o}pez}}]{Landman2024}
{Landman}, R., {Stolker}, T., {Snellen}, I.~A.~G., {et~al.} 2024, \aap, 682,
  A48

\bibitem[{Leschinski {et~al.}(2020)Leschinski, Buddelmeijer, Czoske, Verdugo,
  Verdoes-Kleijn, \& Zeilinger}]{ScopeSIM}
Leschinski, K., Buddelmeijer, H., Czoske, O., {et~al.} 2020, in Proceedings of
  the SPIE, Vol. 11452, Software and Cyberinfrastructure for Astronomy VI, ed.
  J.~C. Guzman \& J.~Ibsen, 114521Z

\bibitem[{{Marconi} {et~al.}(2022){Marconi}, {Abreu}, {Adibekyan}, {Alibert},
  {Amado}, {Amans}, {Bacciotti}, {Barcons}, {Bastian}, \&
  {Bouchy}}]{Marconi2022}
{Marconi}, A., {Abreu}, M., {Adibekyan}, V., {et~al.} 2022, in Ground-based and
  Airborne Instrumentation for Astronomy IX, Vol. 12184, Proc. SPIE, 1218424

\bibitem[{{Marleau} {et~al.}(2025){Marleau}, {Henning}, {van Boekel},
  {Benisty}, {Aoyama}, \& {Kamp}}]{Marleau2026}
{Marleau}, G.-D., {Henning}, T., {van Boekel}, R., {et~al.} 2025, arXiv
  e-prints, arXiv:2511.10751

\bibitem[{{Marley} \& {Robinson}(2015)}]{Marley2015}
{Marley}, M.~S. \& {Robinson}, T.~D. 2015, \araa, 53, 279

\bibitem[{Mesa {et~al.}(2023)Mesa, Gratton, Kervella, Bonavita, Desidera,
  D’Orazi, Marino, Zurlo, \& Rigliaco}]{Mesa2023}
Mesa, D., Gratton, R., Kervella, P., {et~al.} 2023, \aap, 672, A93

\bibitem[{{Molli{\`e}re} \& {Snellen}(2019)}]{Molliere2019}
{Molli{\`e}re}, P. \& {Snellen}, I.~A.~G. 2019, \aap, 622, A139

\bibitem[{Morris {et~al.}(2024)Morris, Wang, Hsu, Ruffio, Xuan, Delorme, Hood,
  Bryan, Martin, Pezzato, Mawet, Skemer, Baker, Bartos, Calvin, Cetre,
  Doppmann, Echeverri, Finnerty, Fitzgerald, Jovanovic, Liberman, Lopez,
  Sappey, Schofield, Wallace, \& Wang}]{Morris2024}
Morris, E.~C., Wang, J.~J., Hsu, C.-C., {et~al.} 2024, The Astronomical
  Journal, 168, 144

\bibitem[{Nielsen {et~al.}(2019)Nielsen, De~Rosa, Macintosh, Wang, Ruffio,
  Chiang, Marley, Saumon, Savransky, Mark~Ammons, Bailey, Barman, Blain,
  Bulger, Burrows, Chilcote, Cotten, Czekala, Doyon, Duchêne, Esposito,
  Fabrycky, Fitzgerald, Follette, Fortney, Gerard, Goodsell, Graham, Greenbaum,
  Hibon, Hinkley, Hirsch, Hom, Hung, Ilene~Dawson, Ingraham, Kalas, Konopacky,
  Larkin, Lee, Lin, Maire, Marchis, Marois, Metchev, Millar-Blanchaer,
  Morzinski, Oppenheimer, Palmer, Patience, Perrin, Poyneer, Pueyo, Rafikov,
  Rajan, Rameau, Rantakyrö, Ren, Schneider, Sivaramakrishnan, Song, Soummer,
  Tallis, Thomas, Ward-Duong, \& Wolff}]{Nielsen2019}
Nielsen, E.~L., De~Rosa, R.~J., Macintosh, B., {et~al.} 2019, The Astronomical
  Journal, 158, 13

\bibitem[{{Palma-Bifani} {et~al.}(2023{\natexlab{a}}){Palma-Bifani}, {Baudoz},
  {Huby}, \& {Chauvin}}]{PalmaBifani2023sf2a}
{Palma-Bifani}, P., {Baudoz}, P., {Huby}, E., \& {Chauvin}, G.
  2023{\natexlab{a}}, in SF2A-2023: Proceedings of the Annual meeting of the
  French Society of Astronomy and Astrophysics, ed. M.~{N'Diaye}, A.~{Siebert},
  N.~{Lagarde}, O.~{Venot}, K.~{Bailli{\'e}e}, M.~{B{\'e}thermin},
  E.~{Lagadec}, J.~{Malzac}, \& J.~{Richard}, 239--242

\bibitem[{{Palma-Bifani} {et~al.}(2023{\natexlab{b}}){Palma-Bifani}, {Chauvin},
  {Bonnefoy}, {Rojo}, {Petrus}, {Rodet}, {Langlois}, {Allard}, {Charnay},
  {Desgrange}, {Homeier}, {Lagrange}, {Beuzit}, {Baudoz}, {Boccaletti},
  {Chomez}, {Delorme}, {Desidera}, {Feldt}, {Ginski}, {Gratton}, {Maire},
  {Meyer}, {Samland}, {Snellen}, {Vigan}, \& {Zhang}}]{Palma-Bifani2023}
{Palma-Bifani}, P., {Chauvin}, G., {Bonnefoy}, M., {et~al.} 2023{\natexlab{b}},
  \aap, 670, A90

\bibitem[{{Palma-Bifani} {et~al.}(2024){Palma-Bifani}, {Chauvin}, {Borja},
  {Bonnefoy}, {Petrus}, {Mesa}, {De Rosa}, {Gratton}, {Baudoz}, {Boccaletti},
  {Charnay}, {Desgrange}, {Tremblin}, \& {Vigan}}]{PalmaBifani2024}
{Palma-Bifani}, P., {Chauvin}, G., {Borja}, D., {et~al.} 2024, \aap, 683, A214

\bibitem[{{Pearce} {et~al.}(2022){Pearce}, {Wyatt}, {Kennedy}, {Matr\`a},
  {Kalas}, {Esposito}, {Graham}, {Marino}, {Ricci}, {Stephan}, \&
  {Weinberger}}]{Pearce2022}
{Pearce}, T.~D., {Wyatt}, M.~C., {Kennedy}, G.~M., {et~al.} 2022, MNRAS, 510,
  384

\bibitem[{{Pollack} {et~al.}(1996){Pollack}, {Hubickyj}, {Bodenheimer},
  {Lissauer}, {Podolak}, \& {Greenzweig}}]{Pollack1996}
{Pollack}, J.~B., {Hubickyj}, O., {Bodenheimer}, P., {et~al.} 1996, \icarus,
  124, 62

\bibitem[{{Radcliffe} {et~al.}(2026){Radcliffe}, {Charnay}, {Lagrange},
  {Kiefer}, {B{\'e}zard}, {Petrus}, {Palma-Bifani}, {Ravet}, {Leconte}, \&
  {Marleau}}]{Radcliffe2026}
{Radcliffe}, A., {Charnay}, B., {Lagrange}, A.-M., {et~al.} 2026, \aap, 711,
  A257

\bibitem[{{Ravet} {et~al.}(2025){Ravet}, {Bonnefoy}, {Chauvin}, {Lacour},
  {Nowak}, {Charnay}, {Tremblin}, {Homeier}, {Morley}, {Fortney}, \&
  et~al.}]{Ravet2026a}
{Ravet}, M., {Bonnefoy}, M., {Chauvin}, G., {et~al.} 2025, \aap, 704, A325

\bibitem[{Savitzky \& Golay(1964)}]{savitzky1964smoothing}
Savitzky, A. \& Golay, M. J.~E. 1964, Analytical Chemistry, 36, 1627

\bibitem[{{Schneider} {et~al.}(2011){Schneider}, {Dedieu}, {Le Sidaner},
  {Savalle}, \& {Zolotukhin}}]{Schneider2011}
{Schneider}, J., {Dedieu}, C., {Le Sidaner}, P., {Savalle}, R., \&
  {Zolotukhin}, I. 2011, \aap, 532, A79

\bibitem[{Skemer {et~al.}(2009)Skemer, Hinz, Hoffmann, Close, Kendrew, Mathar,
  Stuik, Greene, Woodward, \& Kelley}]{Skemer2009}
Skemer, A.~J., Hinz, P.~M., Hoffmann, W.~F., {et~al.} 2009, Publications of the
  Astronomical Society of the Pacific, 121, 897

\bibitem[{{Snellen} {et~al.}(2015){Snellen}, {de Kok}, {Birkby}, {Brandl},
  {Brogi}, {Keller}, {Kenworthy}, {Schwarz}, \& {Stuik}}]{Snellen2015}
{Snellen}, I., {de Kok}, R., {Birkby}, J.~L., {et~al.} 2015, \aap, 576, A59

\bibitem[{Tan {et~al.}(2025)Tan, Zhang, Marley, Zhou, Lew, Miles, Batalha,
  Biller, Chauvin, Hinkley, Hoch, Manjavacas, Metchev, Petrus, Rickman, Skemer,
  Suárez, Sutlieff, Vos, \& Whiteford}]{Tan2025}
Tan, X., Zhang, X., Marley, M.~S., {et~al.} 2025, Science Advances, 11,
  eadv3324

\bibitem[{{Tannock} {et~al.}(2022){Tannock}, {Metchev}, {Hood}, {Mace},
  {Fortney}, {Morley}, {Jaffe}, \& {Lupu}}]{Tannock2022}
{Tannock}, M.~E., {Metchev}, S., {Hood}, C.~E., {et~al.} 2022, \mnras, 514,
  3160

\bibitem[{{Teinturier} {et~al.}(2026){Teinturier}, {Charnay}, {Spiga}, \&
  {B{\'e}zard}}]{Teinturier2026}
{Teinturier}, L., {Charnay}, B., {Spiga}, A., \& {B{\'e}zard}, B. 2026, Nature
  Astronomy, 10, 224

\bibitem[{{Thatte} {et~al.}(2007){Thatte}, {Abuter}, {Tecza}, {Nielsen},
  {Clarke}, \& {Close}}]{Thatte2007}
{Thatte}, N., {Abuter}, R., {Tecza}, M., {et~al.} 2007, \mnras, 378, 1229

\bibitem[{{Thorngren} {et~al.}(2016){Thorngren}, {Fortney}, {Murray-Clay}, \&
  {Lopez}}]{Thorngren2016}
{Thorngren}, D.~P., {Fortney}, J.~J., {Murray-Clay}, R.~A., \& {Lopez}, E.~D.
  2016, \apj, 831, 64

\bibitem[{{Vaughan} {et~al.}(2024){Vaughan}, {Birkby}, {Thatte}, {Carlotti},
  {Houll{\'e}}, {Pereira-Santaella}, {Clarke}, {Vigan}, {Lin}, \&
  {Kaltenegger}}]{Vaughan2024}
{Vaughan}, S.~R., {Birkby}, J.~L., {Thatte}, N., {et~al.} 2024, \mnras, 528,
  3509

\bibitem[{{Vidal} {et~al.}(2019){Vidal}, {Rozel}, {Deo}, {Ferreira}, {Sevin},
  {Gendron}, {Cl{\'e}net}, {Gratadour}, {Rousset}, \& {Davies}}]{Vidal2019}
{Vidal}, F., {Rozel}, M., {Deo}, V., {et~al.} 2019, in Proceedings of the
  AO4ELT6 conference, 401--PG7Z--251

\bibitem[{{Vigan} {et~al.}(2024){Vigan}, {El Morsy}, {Lopez}, {Otten},
  {Garcia}, {Costes}, {Muslimov}, {Viret}, {Charles}, {Zins}, \&
  et~al.}]{Vigan2024}
{Vigan}, A., {El Morsy}, M., {Lopez}, M., {et~al.} 2024, \aap, 682, A16

\bibitem[{{Vigan} {et~al.}(2021){Vigan}, {Fontanive}, {Meyer}, {Biller},
  {Bonavita}, {Feldt}, {Desidera}, {Marleau}, {Emsenhuber}, {Galicher}, \&
  et~al.}]{Vigan2021}
{Vigan}, A., {Fontanive}, C., {Meyer}, M., {et~al.} 2021, \aap, 651, A72

\bibitem[{{Wang} {et~al.}(2021{\natexlab{a}}){Wang}, {Kulikauskas}, \&
  {Blunt}}]{Wang2021_whereistheplanet}
{Wang}, J.~J., {Kulikauskas}, M., \& {Blunt}, S. 2021{\natexlab{a}},
  {whereistheplanet: Predicting positions of directly imaged companions},
  ascl:2101.003

\bibitem[{{Wang} {et~al.}(2021{\natexlab{b}}){Wang}, {Vigan}, {Lacour},
  {Nowak}, {Stolker}, {De Rosa}, {Ginzburg}, {Gao}, {Abuter}, {Amorim},
  {Asensio-Torres}, {Baub{\"o}ck}, {Benisty}, {Berger}, {Beust}, {Beuzit},
  {Blunt}, {Boccaletti}, {Bohn}, {Bonnefoy}, {Bonnet}, {Brandner},
  {Cantalloube}, {Caselli}, {Charnay}, {Chauvin}, {Choquet}, {Christiaens},
  {Cl{\'e}net}, {Coud{\'e} Du Foresto}, {Cridland}, {de Zeeuw}, {Dembet},
  {Dexter}, {Drescher}, {Duvert}, {Eckart}, {Eisenhauer}, {Facchini}, {Gao},
  {Garcia}, {Garcia Lopez}, {Gardner}, {Gendron}, {Genzel}, {Gillessen},
  {Girard}, {Haubois}, {Hei{\ss}el}, {Henning}, {Hinkley}, {Hippler},
  {Horrobin}, {Houll{\'e}}, {Hubert}, {Jim{\'e}nez-Rosales}, {Jocou},
  {Kammerer}, {Keppler}, {Kervella}, {Meyer}, {Kreidberg}, {Lagrange},
  {Lapeyr{\`e}re}, {Le Bouquin}, {L{\'e}na}, {Lutz}, {Maire}, {M{\'e}nard},
  {M{\'e}rand}, {Molli{\`e}re}, {Monnier}, {Mouillet}, {M{\"u}ller},
  {Nasedkin}, {Ott}, {Otten}, {Paladini}, {Paumard}, {Perraut}, {Perrin},
  {Pfuhl}, {Pueyo}, {Rameau}, {Rodet}, {Rodr{\'\i}guez-Coira}, {Rousset},
  {Scheithauer}, {Shangguan}, {Shimizu}, {Stadler}, {Straub}, {Straubmeier},
  {Sturm}, {Tacconi}, {van Dishoeck}, {Vincent}, {von Fellenberg},
  {Ward-Duong}, {Widmann}, {Wieprecht}, {Wiezorrek}, {Woillez}, \& {Gravity
  Collaboration}}]{Wang2021}
{Wang}, J.~J., {Vigan}, A., {Lacour}, S., {et~al.} 2021{\natexlab{b}}, \aj,
  161, 148

\bibitem[{{Xuan} {et~al.}(2026){Xuan}, {Balmer}, {Chachan}, {Ruffio}, {Ohno},
  {De Rosa}, {Baburaj}, {Nielsen}, {Murray-Clay}, {Fortney}, \&
  et~al.}]{Xuan2026}
{Xuan}, J.~W., {Balmer}, W.~O., {Chachan}, Y., {et~al.} 2026, \aj, 172, 233

\bibitem[{Xuan {et~al.}(2024)Xuan, Hsu, Finnerty, Wang, Ruffio, Zhang, Knutson,
  Mawet, Mamajek, Inglis, Wallack, Bryan, Blake, Mollière, Hejazi, Baker,
  Bartos, Calvin, Cetre, Delorme, Doppmann, Echeverri, Fitzgerald, Jovanovic,
  Liberman, López, Morris, Pezzato, Sappey, Schofield, Skemer, Wallace, Wang,
  Agrawal, \& Horstman}]{Xuan2024}
Xuan, J.~W., Hsu, C.-C., Finnerty, L., {et~al.} 2024, The Astrophysical
  Journal, 970, 71

\bibitem[{{Zhang} {et~al.}(2024){Zhang}, {Xuan}, {Mawet}, {Wang}, {Hsu},
  {Ruffio}, {Knutson}, {Inglis}, {Blake}, {Chachan}, \& et~al.}]{Zhang2024}
{Zhang}, Y., {Xuan}, J.~W., {Mawet}, D., {et~al.} 2024, \aj, 168, 131

\bibitem[{Zhang {et~al.}(2023)Zhang, Molli{\`{e}}re, Hawkins, Manea, Fortney,
  Morley, Skemer, Marley, Bowler, Carter, Franson, Maas, \& Sneden}]{Zhang2023}
Zhang, Z., Molli{\`{e}}re, P., Hawkins, K., {et~al.} 2023, \aj, 166, 198

\end{thebibliography}

\nolinenumbers
\begin{appendix} 

\nolinenumbers
\twocolumn
\section{Yield for MICADO LSS}\label{sec.a.yield}

\begin{figure}[htbp]
    \centering
    \includegraphics[width=\columnwidth]{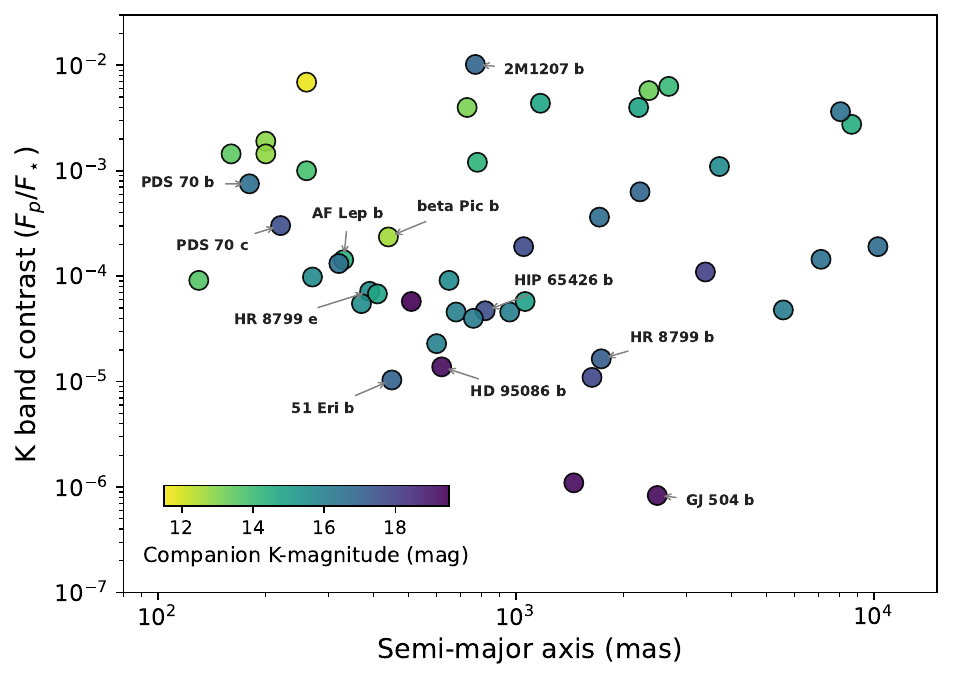}
    \caption{K band contrast versus angular semi-major axis (in mas) for known directly imaged exoplanets. The colorbar indicates the apparent K band magnitude of each target.}
    \label{fig:yield}
\end{figure}

To contextualize the scientific yield of the MICADO Long Slit Spectrograph (LSS) mode, we evaluate its accessible parameter space in terms of K band planet-to-star contrast ($F_{p}/F_\star$) and angular separation (in mas). 
Figure \ref{fig:yield} presents a mini-survey of known directly imaged planetary-mass companions. 
This sample could be complemented with observations of known field brown dwarfs, as well as new discoveries from Gaia DR3, DR4, and future releases, to build an HK band spectral library of young giant planets and brown dwarfs. Such a library will enable systematic exploration of \Teff, \logg, cloud sedimentation (\fsed), and variations in \co and \met as a function of system architecture and planetary properties, ultimately placing tighter constraints on their formation, migration, and evolutionary histories. 
In Figure \ref{fig:yield}, we cannot yet provide contrast curves, as we must first extend our framework to additional planetary spectral types and scale it within the evolutionary model predictions for these targets.

Table \ref{tab:astrometry_targets} summarizes the predicted astrometric and photometric properties for a selection of prime benchmark targets at the nominal epoch of 2030. With integration times as short as 30 minutes, MICADO LSS will achieve high signal-to-noise ratio spectra at $R \sim 20000$ for targets like AF Lep b, PDS 70 b, and $\beta$ Pic c. Therefore, MICADO's LSS observing mode will enable an efficient mini-survey strategy to systematically characterize exoplanets and brown dwarfs.

\begin{table*}[b]
\caption{Astrometric and photometric properties of some prime targets for MICADO LSS observing mode.}
\label{tab:astrometry_targets}
\centering
\small
\begin{tabular}{l c c c c c c l}
\hline
\noalign{\smallskip}
Target & $\Delta$RA (mas) & $\Delta$Dec (mas) & Sep. (mas) & PA (deg) & $\Delta K$ (mag) & Contrast ($F_p/F_*$) & Reference \\
\noalign{\smallskip}
\hline
\noalign{\smallskip}
PDS 70 b      & $117.0 \pm 3.4$  & $-20.9 \pm 5.0$  & $119.0$ & $100.2$ & $9.3$ & $1.9 \times 10^{-4}$ & \citet{Wang2021} \\
$\beta$ Pic c & $-76.5 \pm 1.5$  & $-124.5 \pm 3.0$ & $146.1$ & $211.6$ & $11.0$ & $3.9 \times 10^{-5}$ &  \citet{Lacour2021} \\
AF Lep b      & $-46.7 \pm 22.5$ & $-210.0 \pm 8.0$ & $217.1$ & $192.5$ & $9.6$ & $1.5 \times 10^{-4}$ & \citet{Balmer2025} \\
51 Eri b      & $-190.4 \pm 4.3$ & $-135.2 \pm 6.1$ & $233.6$ & $234.7$ & $12.9$ & $6.9 \times 10^{-6}$ & GRAVITY \citet{Wang2021_whereistheplanet} \\
HR 8799 e     & $24.7 \pm 1.3$   & $421.8 \pm 2.0$  & $422.5$ & $3.3$   & $10.9$ & $4.3 \times 10^{-5}$ & GRAVITY \citet{Wang2021_whereistheplanet} \\
\noalign{\smallskip}
\hline
\end{tabular}
\end{table*}

\vspace{4cm}
\section{\texttt{MISTHIC} configuration}\label{sec.a.misthic}

To simulate the complex instrumental response of the ELT, we utilize the MICADO SimulaTor for HIgh Contrast (\texttt{MISTHIC}) pipeline \citep{Huby2024}. While \texttt{MISTHIC} is a versatile framework for modeling different MICADO high-contrast modes, including classical Lyot coronagraphs, vector apodized phase plates (vAPP), and sparse aperture masking, we use it here to produce high-fidelity, chromatic PSF cubes. 
Specifically, we leverage \texttt{MISTHIC} to model the chromatic evolution of the PSF, incorporating realistic constraints such as non-common path aberrations (NCPA), turbulent adaptive optics (AO) residuals, and the absence of atmospheric dispersion compensation before the focal-plane mask. By sampling the PSF across the HK bands, we can precisely isolate and extract the spectral components that fall within the long-slit (LSS) geometry. 

\begin{figure}
    \centering
    \includegraphics[width=\linewidth]{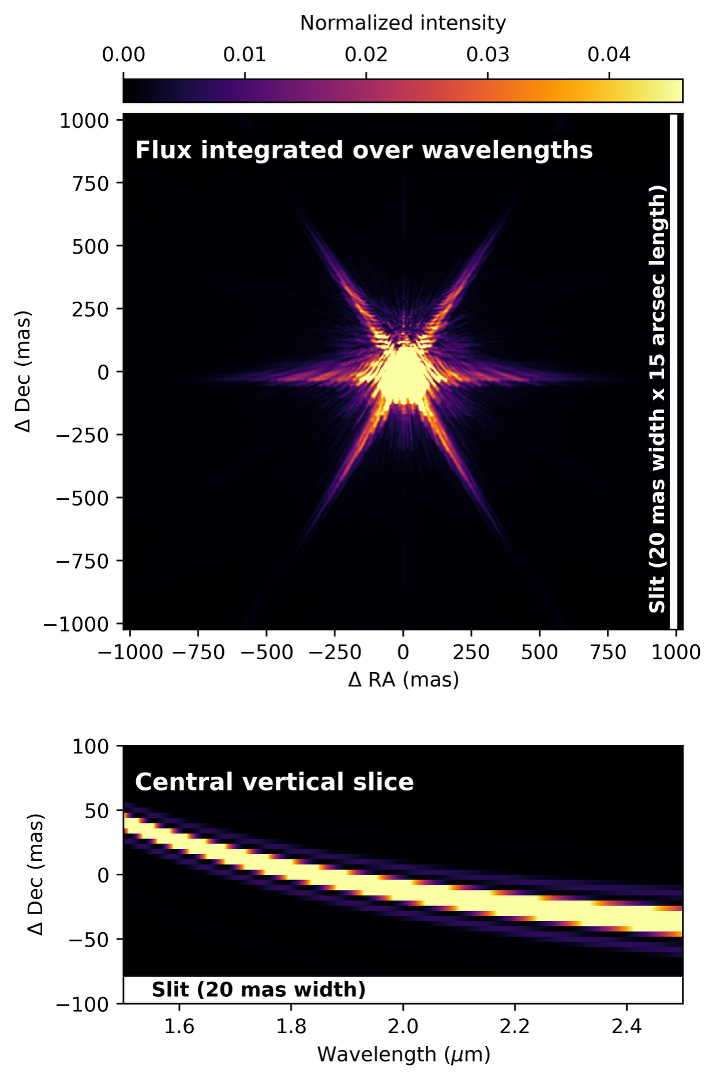}
    \caption{
    MICADO PSF simulation generated with \texttt{MISTHIC} for a zenith angle of 50$^{\circ}$ and the parameters listed in Table \ref{tab:misthic_config_ncpa}. 
    \textbf{Top panel}: Flux integrated over the wavelength range. The vertical asymmetry due to atmospheric dispersion is visible. 
    \textbf{Bottom panel}: Vertical cross-section of the PSF core as a function of wavelength. The chromatic shift in the centroid position follows the atmospheric dispersion. 
    The 20 mas slit width is indicated by the white rectangles in both panels (vertical in the top panel and horizontal in the bottom panel). To prevent wavelength-dependent flux loss, the slit must remain aligned with the parallactic angle (as in the top panel), ensuring that atmospheric dispersion occurs along the slit length.
    }
    \label{fig:psf_zenith50}
\end{figure}

For the initial PSF shown in Figure \ref{fig:psf_zenith50}, Table \ref{tab:misthic_config_ncpa} summarizes the parameters considered. In this instance, we performed spectral cube modeling using 500 wavelength channels sampled between 1.5 and 2.5 $\mu$m. While atmospheric turbulence was not included, we modeled the NCPAs across a large field of view of 256 $\lambda/D$ at a zenith angle of 50$^{\circ}$. This PSF computation required approximately 17 hours to complete. The data cube generated with this configuration has a size of 6.5 gigabytes (GB). 

From Figure \ref{fig:psf_turbulence} to \ref{fig:psf_slit}, we adopted an alternative approach for computational efficiency. Table \ref{tab:misthic_config} summarizes the configuration used to generate these PSFs. In this setup, the \texttt{MISTHIC} simulations were performed monochromatically, but including atmospheric turbulence. We iterated over the spectral range, repeating the configuration for 60 equally spaced wavelengths between 1.50093 and 2.48426 $\mu$m. These specific wavelength values were selected to facilitate accurate sampling and scaling in Fourier space. For this setup, NCPAs were omitted, and atmospheric refraction was neglected by assuming a zenith angle of 0$^{\circ}$. We also modeled a much smaller field of view of 64 $\lambda/D$, and each wavelength took about 30 minutes to complete, so the whole PSF was sampled in about 30 hours. The 60 datacubes, each encompassing 1800 frames at a single wavelength, generated with this configuration, have a total size of 380 GB.

\begin{table}[h]
\centering
\caption{\texttt{MISTHIC} simulation parameters for Figure \ref{fig:psf_zenith50}: This setup includes Non-Common Path Aberrations (NCPA) and atmospheric refraction at a $50^{\circ}$ zenith angle.
}
\label{tab:misthic_config_ncpa}
\small
\begin{tabular}{l p{4cm}}
\hline
\noalign{\smallskip}
Parameter & Value \\
\noalign{\smallskip}
\hline
\noalign{\smallskip}
\textbf{Telescope \& Site} & \\
Diameter ($D$) & 38.542 m \\
Latitude & $-24.5^{\circ}$ \\
Zenith Distance & $50.0^{\circ}$ \\
\noalign{\smallskip}
\textbf{Observation Grid} & \\
Frames ($n_{\text{images}}$) & 1 (Spectral Cube) \\
$\hookrightarrow$ Wavelength Channels ($n_{\text{wave}}$) & 500 \\
Central $\lambda_0$ & 2.0 $\mu$m ($H+K$ range) \\
Bandwidth $\Delta \lambda$ & 1.0 $\mu$m \\
\noalign{\smallskip}
\textbf{Pupil \& Mask} & \\
Pupil File & ELT\_v02 \\
Central Obstruction & 24\% \\
Pupil Ratio & 0.9 \\
FP Mask Type & \texttt{nocoro} \\
\noalign{\smallskip}
\textbf{Atmosphere \& Aberrations} & \\
Turbulence (Phase) & \texttt{OFF} \\
Atm. Refraction & \texttt{ON} \\
Static Aberrations (NCPA) & \texttt{ON} (Fits screen) \\
$\hookrightarrow$ Pressure / Temp / Humidity & 534 mbar / 10$^{\circ}$C / 20\% \\
\noalign{\smallskip}
\textbf{Detector} & \\
Full Field of View & 256.0 $\lambda/D$ \\
Pixel Sampling & 8.0 pix/($\lambda/D$) \\
Centering & \texttt{FFTSTYLE} \\
\noalign{\smallskip}
\textbf{Execution} & \\
Simulation Date & 2023-02-10 \\
Total Runtime & 1043.89 min \\
\hline
\end{tabular}
\end{table}

\begin{table}[h]
\centering
\caption{\texttt{MISTHIC} simulation parameters for Figures \ref{fig:psf_turbulence} to \ref{fig:psf_slit}: This setup includes atmospheric turbulence (1800 frames) and we repeated it for 60 different wavelengths.}
\label{tab:misthic_config}
\small
\begin{tabular}{l p{4cm}}
\hline
\noalign{\smallskip}
Parameter & Value \\
\noalign{\smallskip}
\hline
\noalign{\smallskip}
\textbf{Telescope \& Site} & \\
Diameter ($D$) & 38.542 m \\
Latitude & $-24.5^{\circ}$ \\
Zenith Distance & $0.0^{\circ}$ \\
\noalign{\smallskip}
\textbf{Observation Grid} & \\
Frames ($n_{\text{images}}$) & 1800 \\
$\hookrightarrow$ Time step ($\Delta t$) & 1.0 s \\
Central $\lambda_0$ & 1.5009 $\mu$m \\
Bandwidth $\Delta \lambda$ & 0.0 $\mu$m (Monochromatic) \\
\noalign{\smallskip}
\textbf{Pupil \& Mask} & \\
Pupil File & ELT\_v02 \\
Central Obstruction & 24\% \\
Pupil Ratio & 0.9905 \\
FP Mask Type & \texttt{nocoro} \\
\noalign{\smallskip}
\textbf{Atmosphere \& Aberrations} & \\
Turbulence (Phase) & \texttt{ON} (COMPASS) \\
$\hookrightarrow$ $\Delta n$ Phase & 1 \\
Atm. Refraction & \texttt{OFF} \\
Static Aberrations & \texttt{OFF} (0.0 nm rms) \\
\noalign{\smallskip}
\textbf{Detector} & \\
Full Field of View & 64.0 $\lambda/D$ \\
Pixel Sampling & 7.99 pix/($\lambda/D$) \\
Centering & \texttt{FFTSTYLE} \\
\noalign{\smallskip}
\textbf{Execution} & \\
Simulation Date & 2024-06-10 \\
Total Runtime & 26.74 min \\
\hline
\end{tabular}
\end{table}

\onecolumn
\section{LSS simulated observations}\label{sec.a.lss_obs}

Intermediate data products generated by our simulation pipeline before injecting statistical noise. Visualizing these idealized extractions illustrates the temporal evolution of the stellar speckle field and its wavelength-dependent modulation across the slit. 
Specifically, these data demonstrate how the telescope's diffraction features interact with the target over the course of a simulated 30-minute observing sequence. 
Near the beginning and end of the sequence, when the slit is aligned closest to the telescope spider arms (see Figure \ref{fig:psf_slit_img}), stellar speckle contamination is significantly stronger, manifesting as larger continuum modulations (highlighted by the elevated photon counts shown in yellow).

\begin{figure*}[h]
    \centering
    \includegraphics[width=\linewidth]{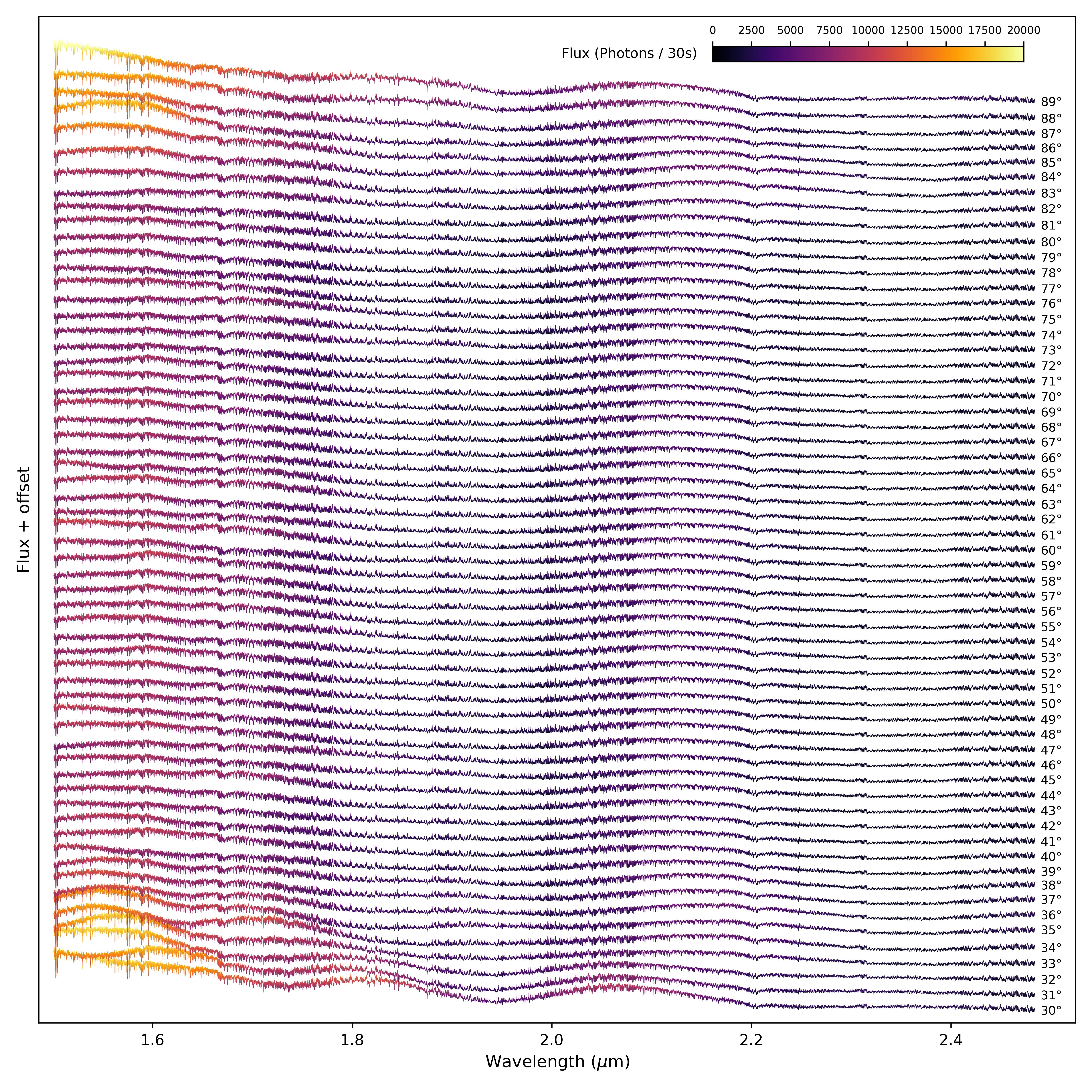}
    \caption{Sequence of 60 simulated 30-second exposures for the AF Lep b scenario,  tracking the companion as it passes between two telescope spider arms (from a position angle of $30^{\circ}$ at the bottom to $89^{\circ}$ at the top).
    The horizontal axis covers the MICADO LSS HK band wavelength range, while the vertical axis displays the extracted flux in photon counts, with an arbitrary offset applied to separate successive exposures.
    }
    \label{fig:aflep_ext_spec}
\end{figure*}

\clearpage
\twocolumn
\section{\formosa results with full corner plots}\label{sec.a.formosa}

Here we present the result corner plots displaying the posteriors for all free parameters to complement Section \ref{ssec:nostar}. 

\subsection{Appendix for the results without stellar contamination}

\begin{figure}[h]
\centering
    \includegraphics[width=\linewidth]{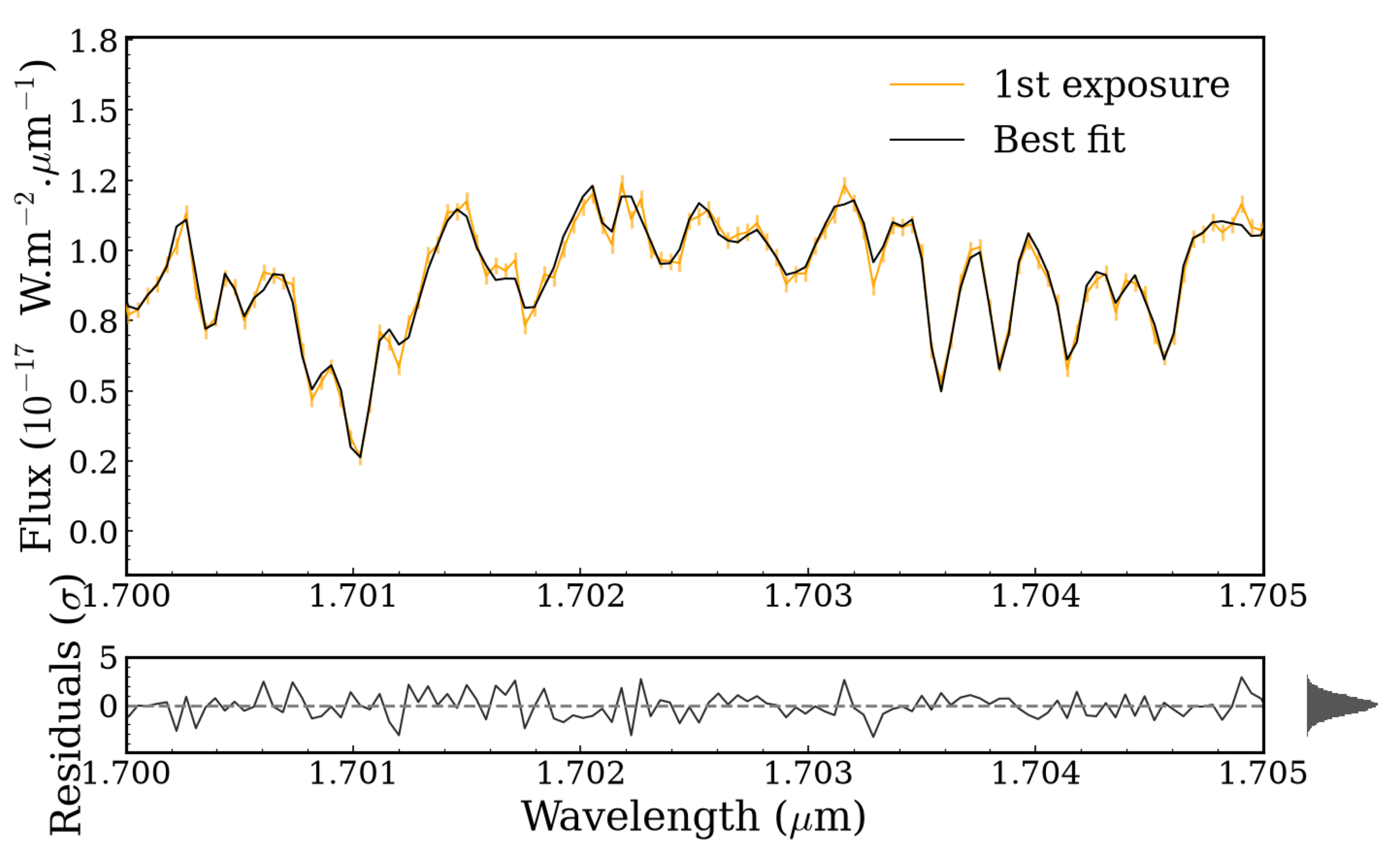}
    \caption{Wavelength zoomed view of one exposure of the AF Lep b-like planet without stellar contamination. The data and uncertainties are in orange, while the best-fit model is in black. The bottom panel displays the residuals in units of $\sigma$, representing the number of standard deviations each observed data point deviates from the best-fit model.}
    \label{fig:res_bestfit_single}
\end{figure}

\begin{figure}[h]
\centering
    \includegraphics[width=\linewidth]{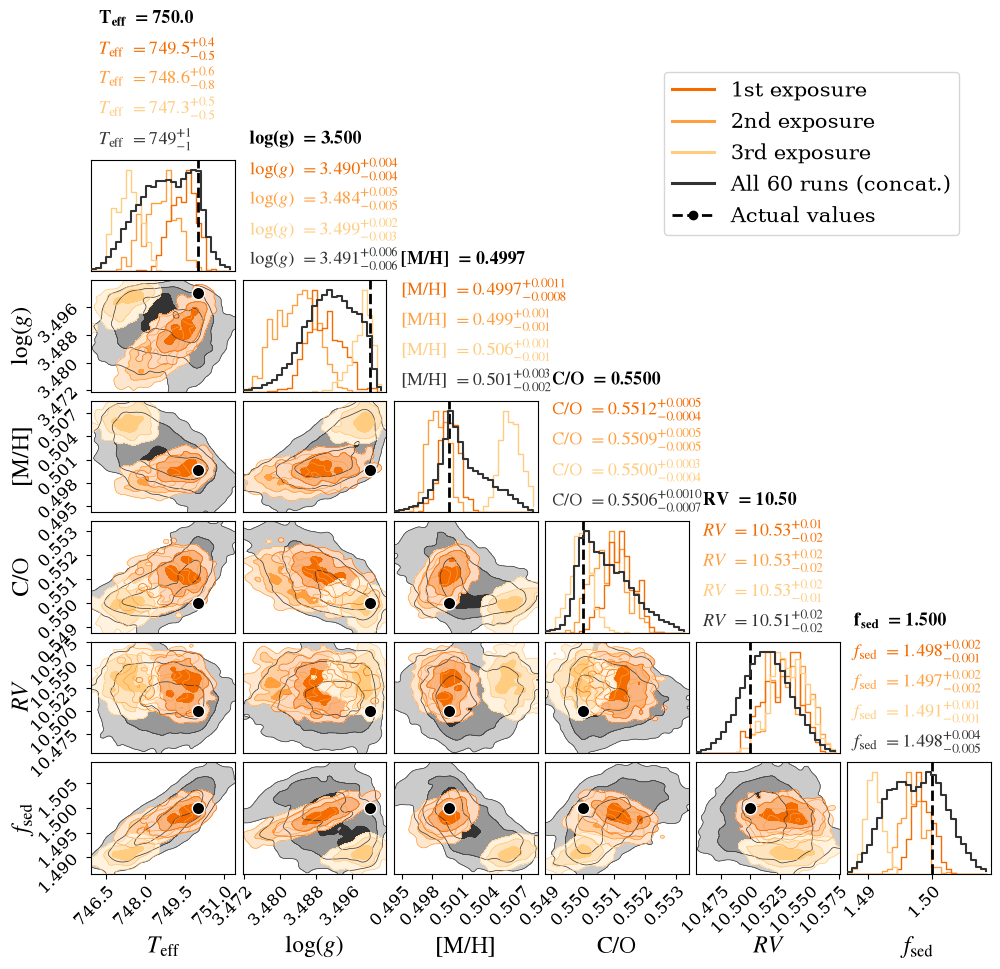}
    \caption{Posterior distributions for the sequence of exposures at a contrast of $1.5 \times 10^{-4}$ without stellar speckle contamination. Same as Figure \ref{fig:scorner_aflep_nostar}, but for all free parameters.}
    \label{fig:corner_aflep_nostar}
\end{figure}

\begin{figure}[h]
\centering
    \includegraphics[width=\linewidth]{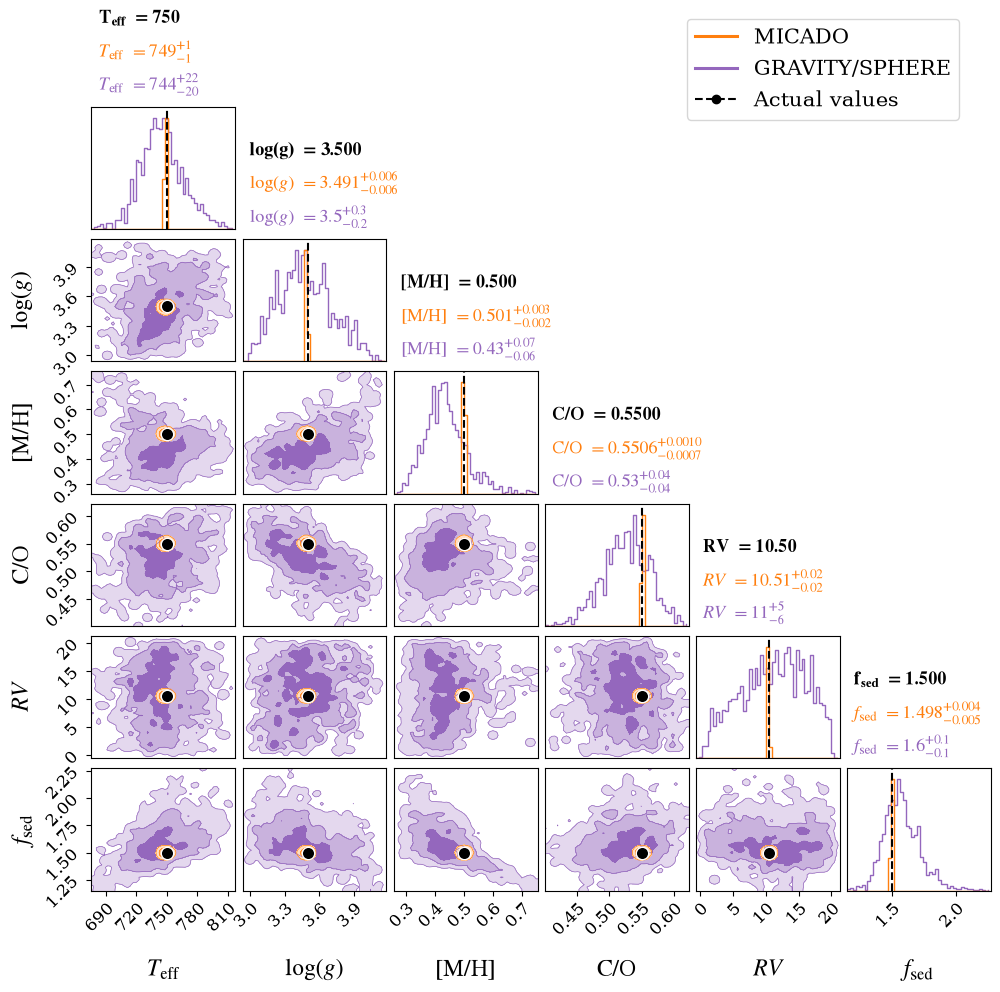}
    \caption{Same as Figure \ref{fig:scorner_micado_spheregravity}, but for all free parameters.}
    \label{fig:corner_micado_spheregravity}
\end{figure}

\begin{figure}[h]
\centering
    \includegraphics[width=\linewidth]{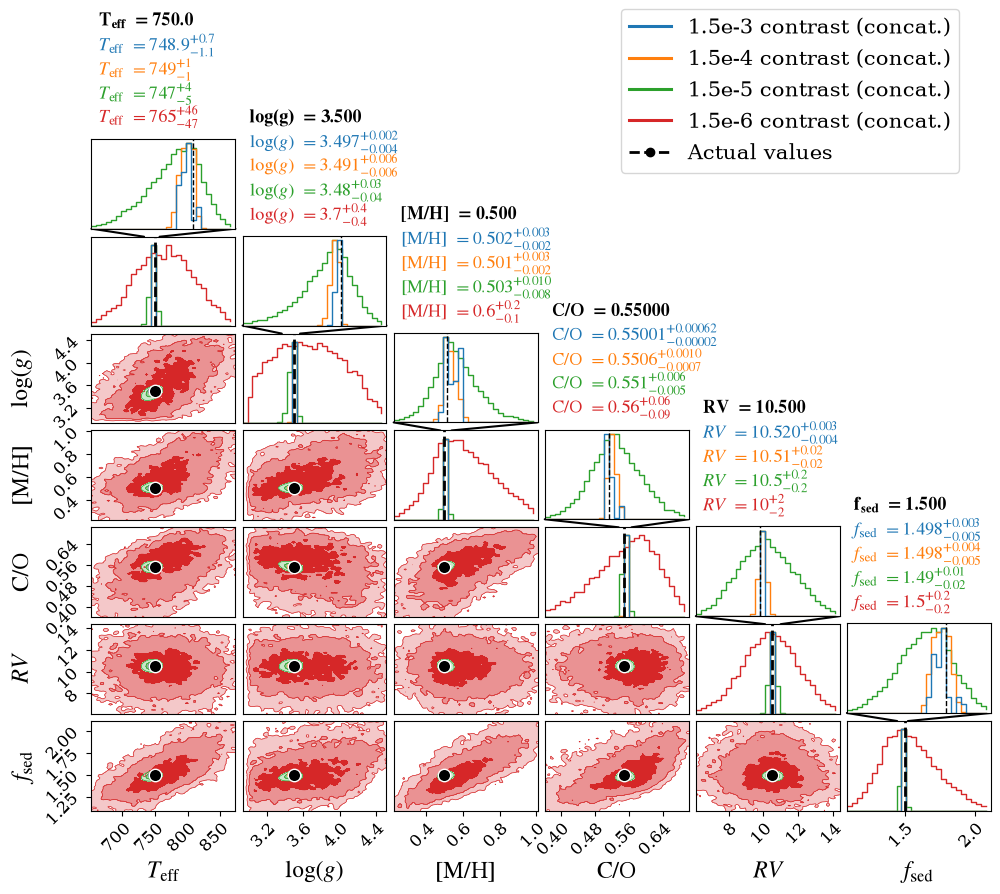}
    \caption{Same as Figure \ref{fig:scorner_contrasts_nostar}, but for all free parameters. This corner plot features two diagonals, where the second diagonal provides a zoomed-in view of the two brightest scenarios.}
    \label{fig:corner_contrasts_nostar}
\end{figure}

We first present the results for the full sequence of MICADO exposures for the AF Lep b baseline case without stellar contamination (Figures \ref{fig:res_bestfit_single} and \ref{fig:corner_aflep_nostar}).
Next, we compare the SPHERE+GRAVITY and MICADO simulations (Figures \ref{fig:fit_micado_spheregravity} and \ref{fig:corner_micado_spheregravity}). 
Finally, we provide the corner plots for the varying-contrast scenarios in the absence of stellar speckle noise (Figure \ref{fig:corner_contrasts_nostar}).

\subsection{Appendix for the results with stellar contamination}

\begin{figure}[h]
\centering
    \includegraphics[width=\linewidth]{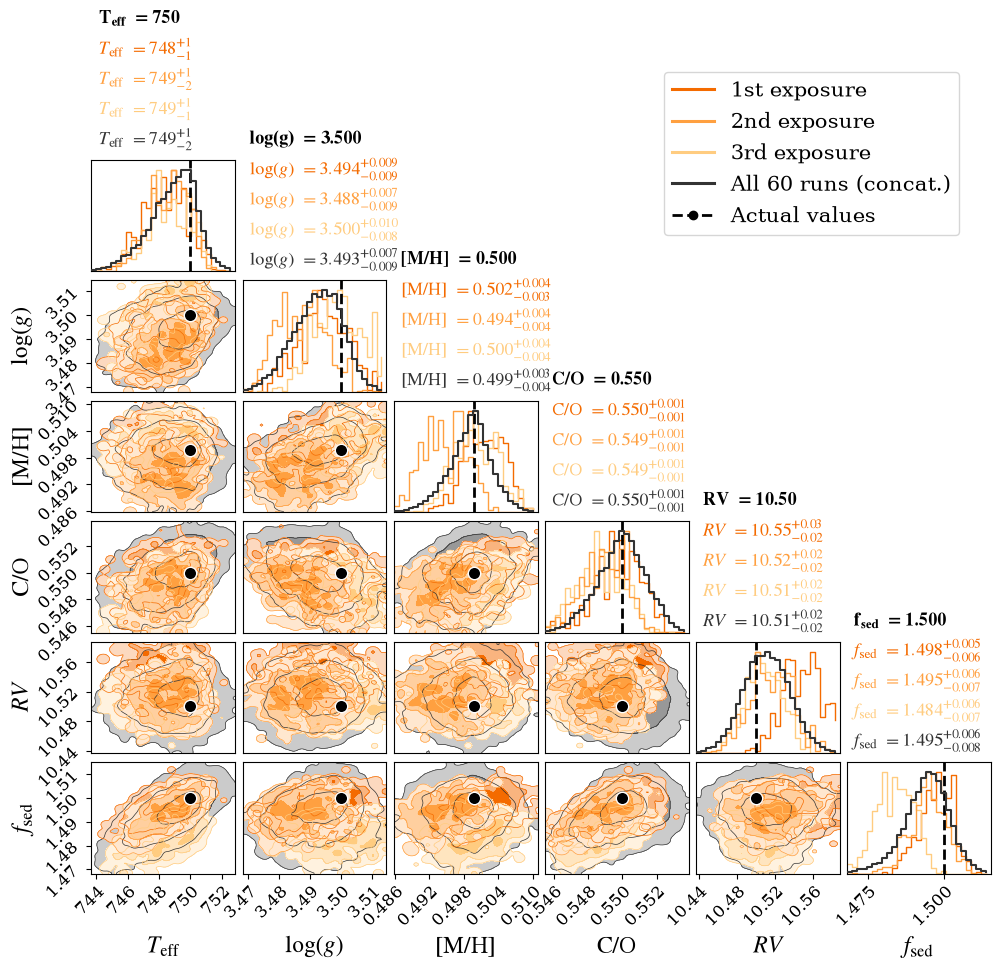}
    \caption{Same as Figure \ref{fig:scorner_aflep_speckles}, but for all free parameters.}
    \label{fig:corner_aflep_speckles}
\end{figure}

\begin{figure}[h]
\centering
    \includegraphics[width=\linewidth]{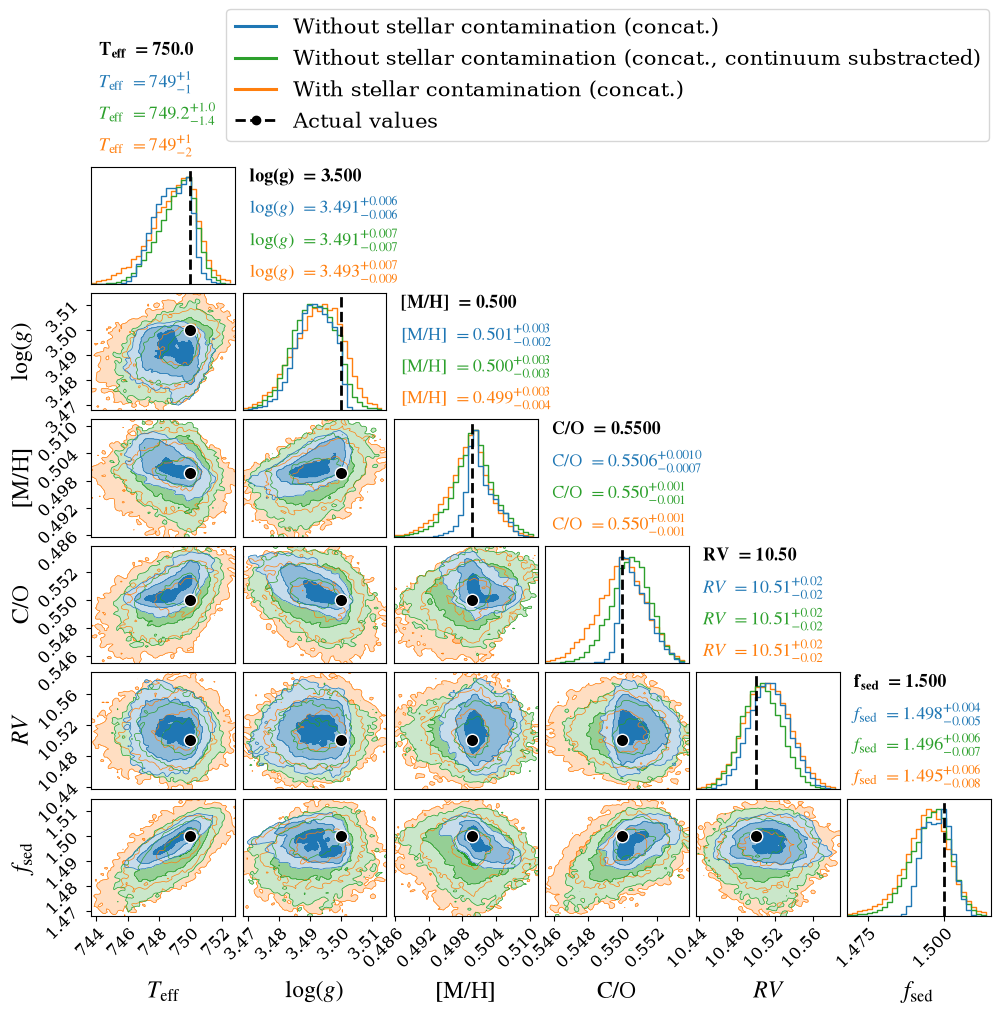}
    \caption{Concatenated posterior distributions across all free parameters, comparing the AF Lep b contrast ($1.5 \times 10^{-4}$) simulation for three cases: without stellar contamination fitted with the continuum (blue), without stellar contamination fitted with the continuum removed (green), and with stellar contamination fitted with the continuum removed (orange).}
    \label{fig:corner_with_without_concat}
\end{figure}

\begin{figure}[h]
\centering
    \includegraphics[width=\linewidth]{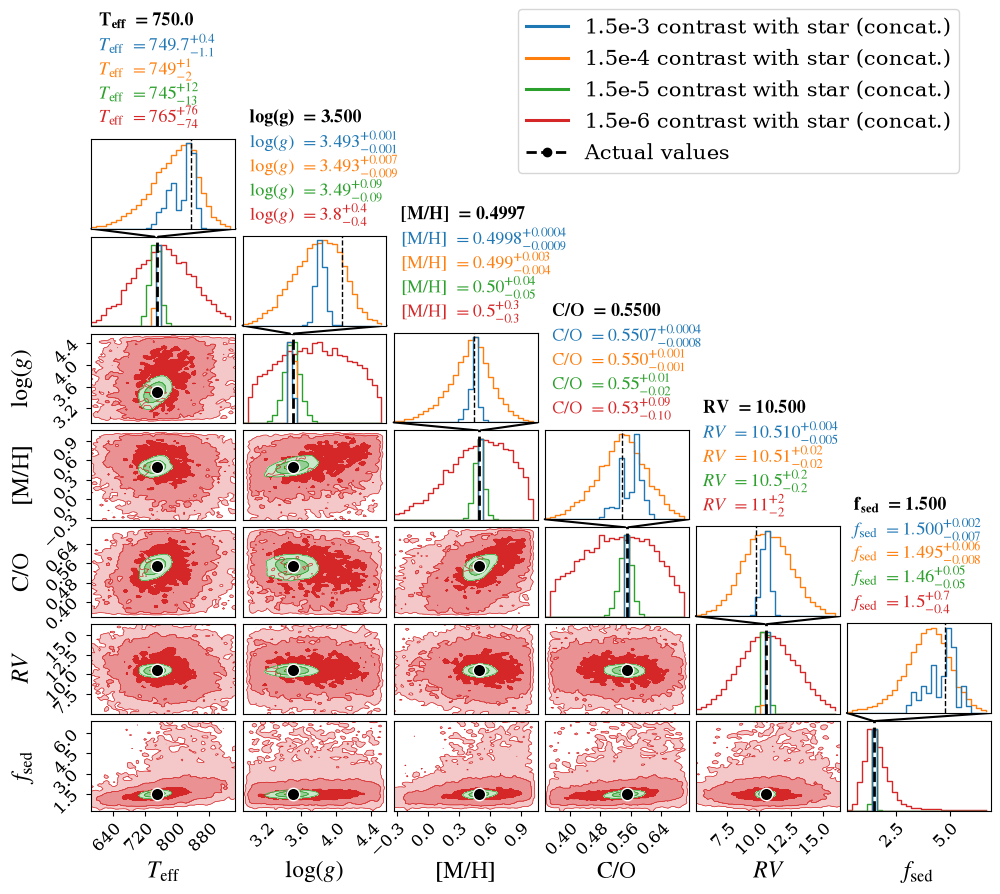}
    \caption{Full posterior distributions across all free parameters for the concatenated sequences at varying contrasts, including stellar speckle contamination at a fixed separation of 217 mas. 
    This corner plot features two diagonals, where the second diagonal provides a zoomed-in view of the two brightest scenarios.}
    \label{fig:corner_contrasts_withstar}
\end{figure}

\begin{figure}[h]
\centering
    \includegraphics[width=\linewidth]{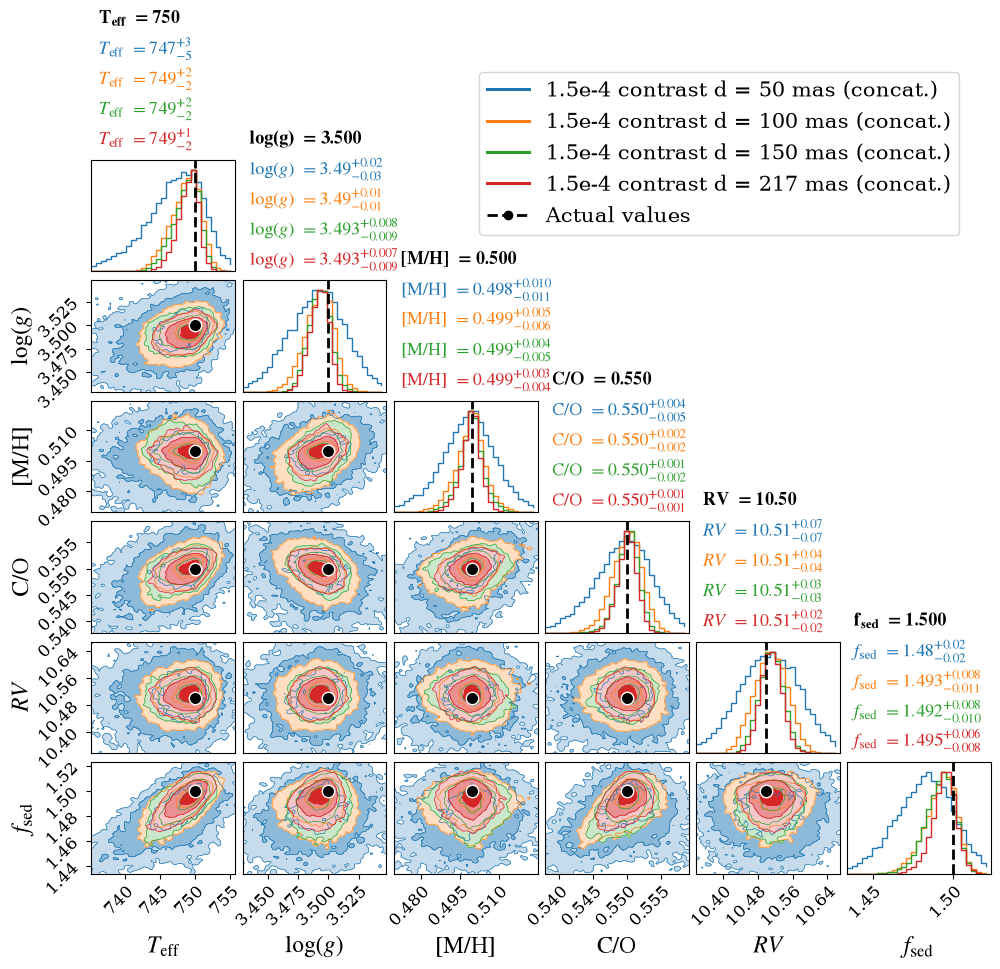}
    \caption{Full posterior distributions across all free parameters for the concatenated sequences at varying angular separations (50, 100, 150, 217, and 300 mas), including stellar speckle contamination at a fixed contrast of $1.5 \times 10^{-4}$. }
    \label{fig:corner_distances_withstar}
\end{figure}

Here we present the full corner plots to complement the results discussed in Section \ref{ssec:yesstar} for all free parameters. For these cases, \formosa was used in the HCI+HDS mode. 
In practice, first we present the corner plot for the full sequence of MICADO exposures for the AF Lep b baseline case with stellar contamination (Figure \ref{fig:corner_aflep_speckles}). 
Next, we compare the concatenated sequences for the cases with and without stellar speckle contamination (Figure \ref{fig:corner_with_without_concat}). 
To isolate the effect of continuum removal from that of stellar speckles, we fit the planet-only simulations with the standard \formosa mode, where the full continuum is modeled, and with the HCI+HDS mode (Eq. \ref{eq:hchr}) to apply the same methodology as for the case with stellar contamination.
Finally, we provide the corner plots for the varying-contrast scenarios at a separation of 217 mas (Figure \ref{fig:corner_contrasts_withstar}), as well as the varying-separation scenarios at a fixed contrast of $1.5 \times 10^{-4}$ (Figure \ref{fig:corner_distances_withstar}).

\subsection{Control cases}\label{sec.a.control}

\begin{figure}[h]
\centering
    \includegraphics[width=\linewidth]{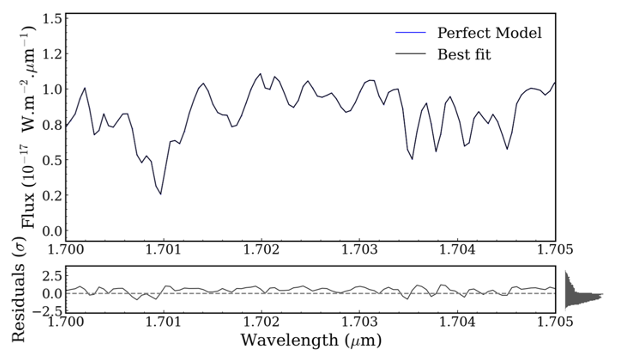}
    \caption{Zoomed-in spectral region of the idealized, noiseless \exor \texttt{k26} AF Lep b model. The input data are shown in blue, with the corresponding best-fit model overlaid in black. The bottom panel displays the residuals scaled by the uncertainties.}
    \label{fig:fit_perf_exorem}
\end{figure}

\begin{figure}[h]
\centering
    \includegraphics[width=\linewidth]{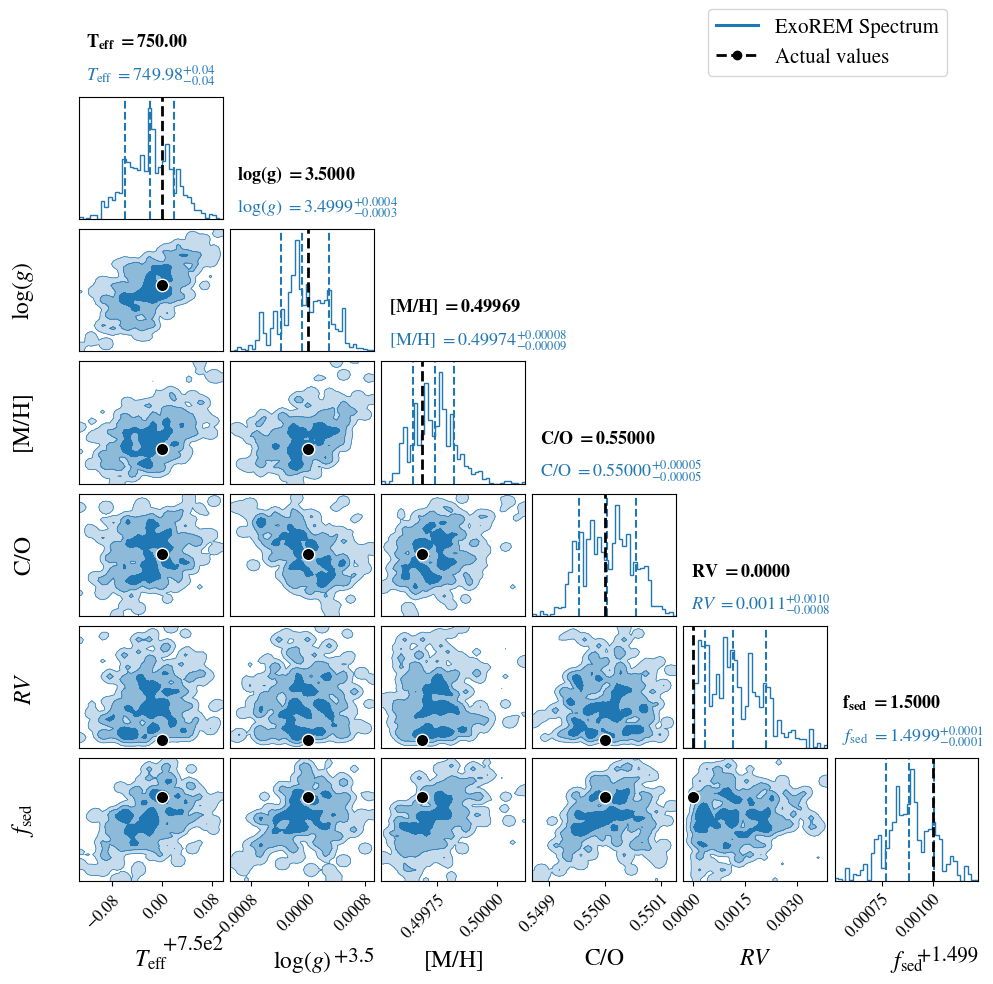}
    \caption{Posterior distributions for the fit of the idealized, noiseless \exor \texttt{k26} model at our selected AF Lep b-scenario values.}
    \label{fig:corner_perf_exorem}
\end{figure}

Here, we present the results for our two extreme control cases. First, we establish the theoretical best-case scenario by evaluating the posterior values and widths for the native \exor \texttt{k26} model before the injection of any MICADO effect. Figure \ref{fig:fit_perf_exorem} presents the same spectral range view as Figure \ref{fig:res_bestfit_single}, but for this idealized, noiseless case. The corresponding posterior distributions are displayed in the corner plot of Figure \ref{fig:corner_perf_exorem}. We observe that the resulting parameter constraints are generally 10 times more precise than those derived from the speckle-free MICADO simulation of AF Lep b (see Figure \ref{fig:corner_aflep_nostar}). 
This indicates that the combination of fundamental photon noise and time-varying atmospheric turbulence in our standard baseline degrades the theoretical parameter precision by an order of magnitude at the contrast of AF Lep b.

\begin{figure}[h]
\centering
    \includegraphics[width=\linewidth]{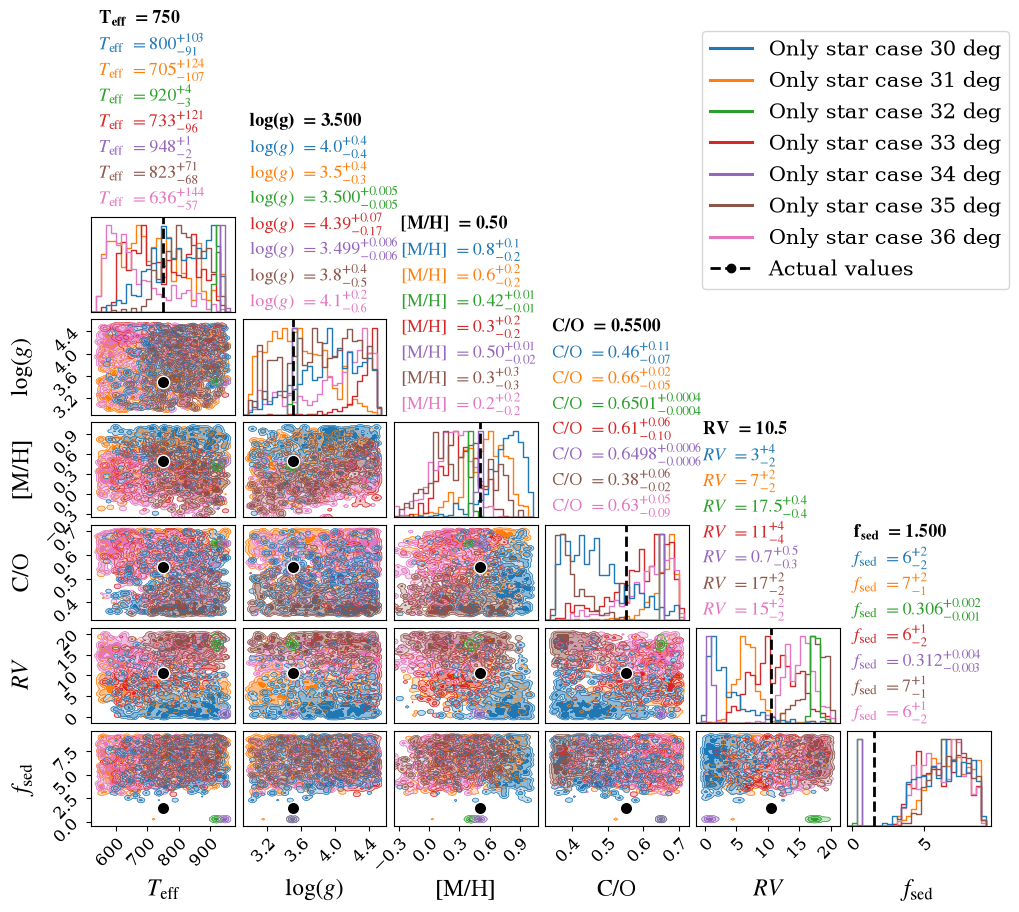}
    \caption{Posterior distributions for the first seven exposures of the pure stellar speckle control case at a separation of 50 mas.}
    \label{fig:corner_onlystar_expos}
\end{figure}

\begin{figure}[h]
\centering
    \includegraphics[width=\linewidth]{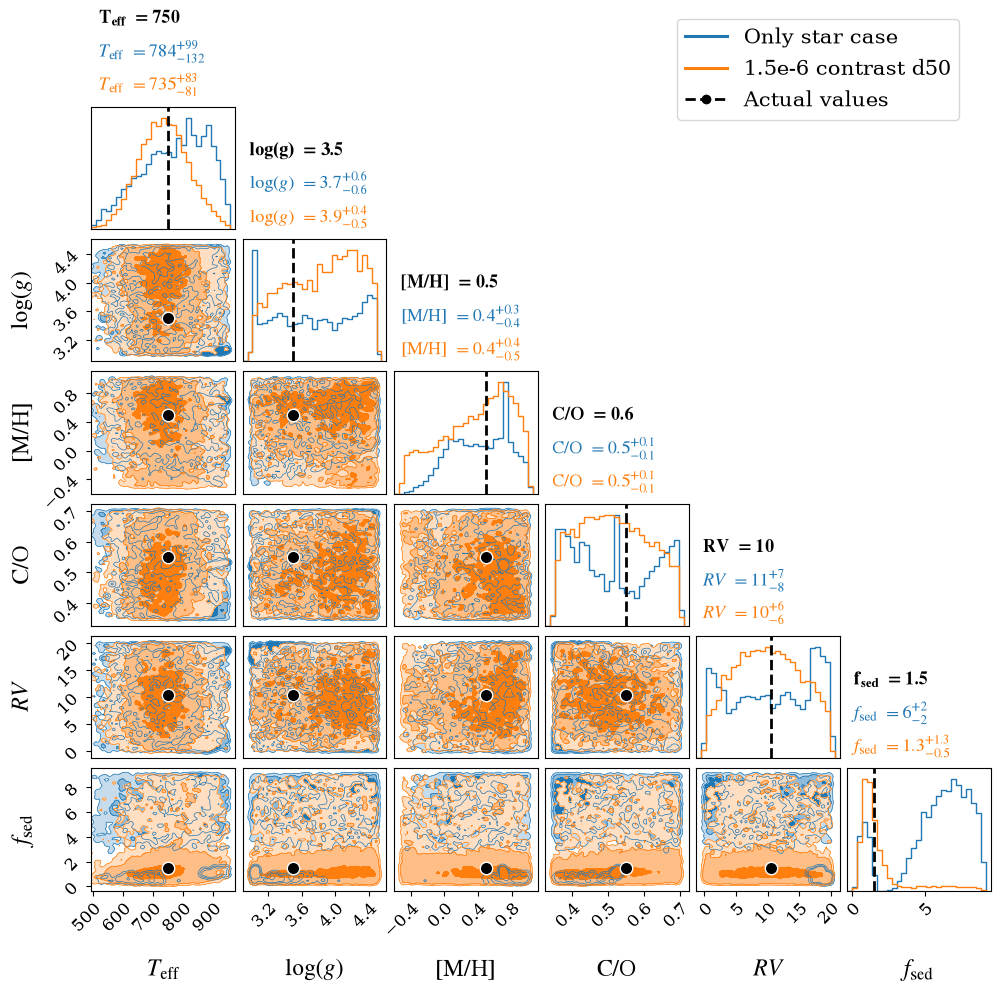}
    \caption{Concatenated posterior distributions (60 exposures) for the pure stellar speckle control case and the scenario containing a planet at contrast of $1.5 \times 10^{-6}$ and separation of 50 mas.}
    \label{fig:corner_onlystar_comp}
\end{figure}

The second control case represents the opposite extreme: pure stellar speckle contamination at the closest separation of 50 mas, with no planetary signal injected. This scenario allows us to establish the absolute noise floor. As shown in Figure \ref{fig:corner_onlystar_expos}, the posterior distributions for seven sequential exposures vary drastically from frame to frame, completely dominated by the turbulent speckle field. However, when we compare the concatenated 60 exposure sequence of this star-only case to a scenario where a faint planet ($1.5 \times 10^{-6}$ contrast) is actually present at 50 mas, a critical difference emerges (Figure \ref{fig:corner_onlystar_comp}). While the posteriors for both cases are extremely broad and cover nearly the entire prior range, the planet-injected solution (orange) exhibits distinct structural localization. This indicates that the retrieval remains weakly sensitive to the planetary signal, even at this extreme contrast limit.

\clearpage
\onecolumn

\section{Extracted parameters and their spectral features}\label{sec.a.comparisons}

\begin{figure*}[ht]
    \centering
    \includegraphics[width=0.9\linewidth]{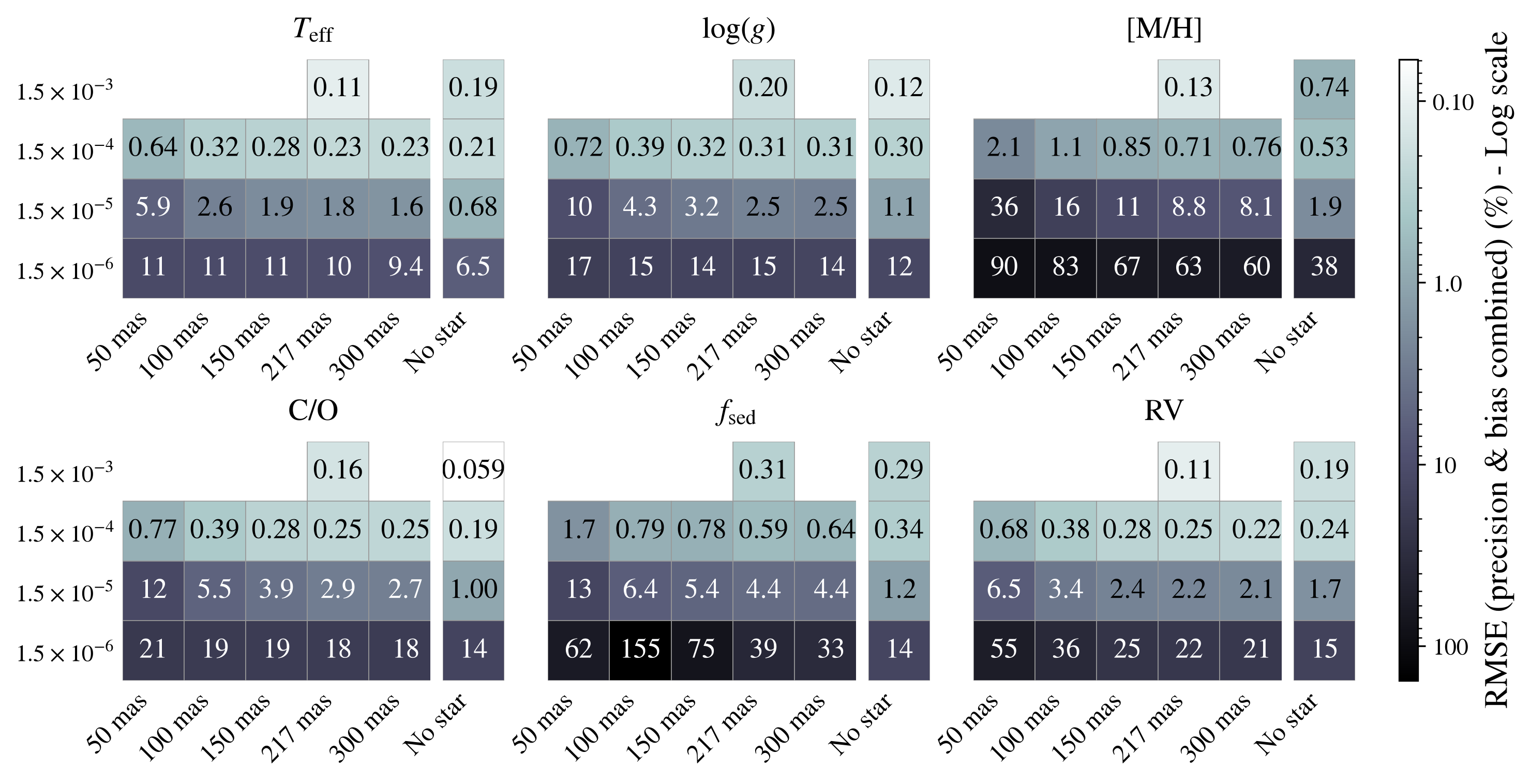}
    \caption{Heatmap representing the RMSE variations for each free parameter. The y-axis represents the contrast ($\mathrm{c}_{p}$) and the x-axis the separation between the planet and the star in mas. Each parameter is displayed as a sub-grid corresponding to the simulation scenarios detailed in Table \ref{tab:exposures_scenarios}.}
    \label{fig:heat_map}
\end{figure*}

To compare results between every scenario detailed in Table \ref{tab:exposures_scenarios}, we calculate the Root Mean Square Error (RMSE) for each combined 60 exposure sequence. By utilizing the Mean Squared Error ($\mathrm{MSE} = \sigma^2 + \Delta\theta^2$), the RMSE encapsulates both accuracy and precision into a single metric. 
The RMSE are presented as a heatmap in Figure \ref{fig:heat_map}, which shows how parameters solutions degrade as we move deeper into the stellar speckle noise and photon noise. Some parameters, such as \Teff, \logg, and \co, exhibit strong stability, whereas \met, \fsed, and RV degrade much more rapidly.

\begin{figure*}[ht]
    \centering
    \includegraphics[width=0.95\linewidth]{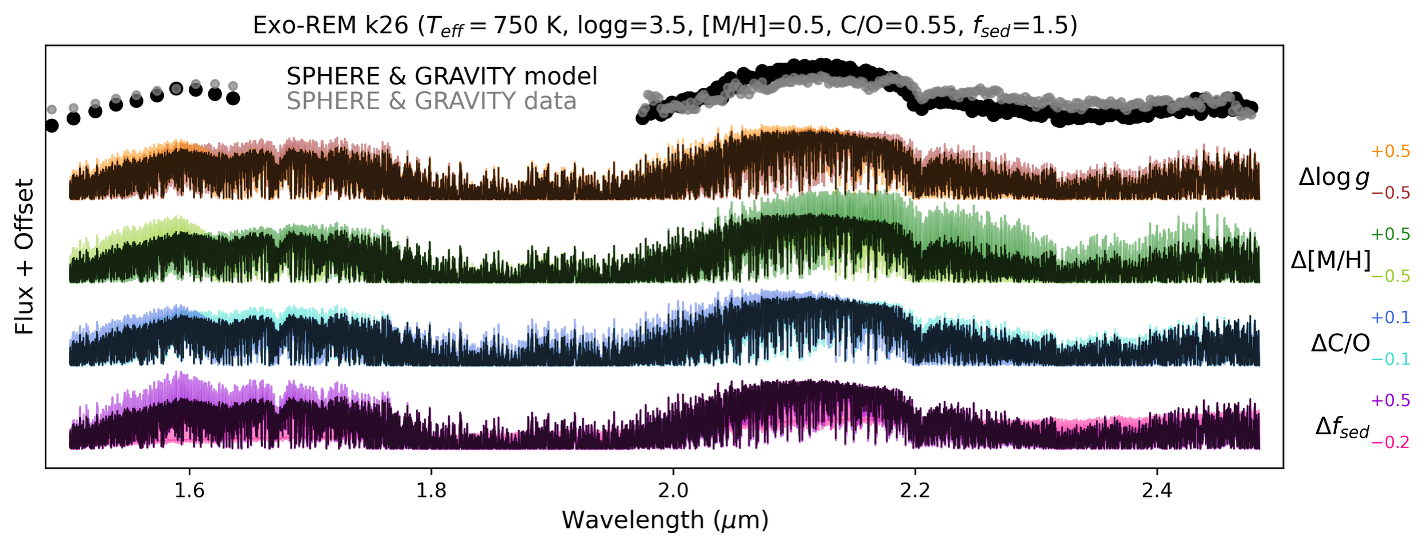}
    \caption{Visualization of the \exor \texttt{k26} grid spectral sensitivity. The baseline AF Lep b-like model is shown in black, plotted four times with arbitrary vertical flux offsets. For each sequence, as indicated on the right, a single parameter is varied by a specific amount while keeping all other underlying parameters fixed; the resulting spectral variations are plotted in color. The uppermost spectra shows the actual SPHERE+GRAVITY observations (gray) compared to the baseline \exor \texttt{k26} model used in this work (black).}
    \label{fig:spectral_sensitivity}
\end{figure*}

In the HK band wavelength range and at the temperature of AF Lep b, we expect to trace the signatures of CH$_4$, CO, H$_2$O, and several minor species. 
To illustrate how these molecules and varying atmospheric properties impact the spectrum, Figure \ref{fig:spectral_sensitivity} shows the spectral response to specific parameters variations. By individually applying offsets to \logg, \met, \co, and \fsed, we highlight the distinct induced spectral changes, as well as the potential degeneracies between them. 
At the top of the figure, we compare the actual SPHERE and GRAVITY observations of AF Lep b with the baseline model used in this work. While the two spectra do not match perfectly, the scope of this study is not to perform a rigorous AF Lep b analysis, but to comprehensively analyze the capabilities of the MICADO LSS mode.

\end{appendix}

\end{document}